\documentclass[fleqn,10pt]{wlscirep}
\usepackage[utf8]{inputenc}
\usepackage[T1]{fontenc}
\usepackage{tikz}
\usetikzlibrary{positioning,arrows.meta,patterns,calc,decorations.markings}
\usepackage{pgfplots}
\usepackage{pgfplotstable}
\usepackage{etex}
\usepgfplotslibrary{statistics,groupplots}
\usepackage{csvsimple}
\usepackage{ifthen}
\usepackage{amssymb}
\usepackage{amsmath}
\usepackage{siunitx}
\usepackage{eucal}
\pgfplotsset{compat=1.18}
\DeclareSIUnit{\inch}{inch}
\DeclareSIUnit\bcm{bcm}
\DeclareSIUnit\year{y}
\definecolor{dkred}{rgb}{0.8,0,0}

\usetikzlibrary{positioning,arrows.meta}
\usepackage{booktabs}
\usepackage{longtable}
\usepackage{multirow}

\usepackage{etoolbox}
\usepackage[percent]{overpic}
\usepackage{graphicx}
\usepackage{geometry}
\usepackage{hyperref}
\usepackage{fancyvrb}
\usepackage{float}

\title{European gas infrastructure data for energy system modeling}

\author[1,2,*]{Thomas Klatzer}
\author[1,2]{Marco Quantschnig}
\author[1,2]{Yannick Werner}
\author[1,2]{Sonja Wogrin}
\affil[1]{Institute of Electricity Economics and Energy Innovation, Graz University of Technology, Austria}
\affil[2]{Research Center for Energy Economics and Energy Analytics, Graz University of Technology, Austria}

\affil[*]{thomas.klatzer@tugraz.at}

\begin{abstract}
This paper presents OpenGasGrid, an open dataset of the European gas infrastructure for energy system modeling. The dataset builds on a detailed representation of the gas transmission network, created through heads-up digitization and georeferencing of the ENTSOG/GIE System Capacity Map. This network is enriched with pipeline data from open sources, including Global Energy Monitor and OpenStreetMap, assigned through graph-based route matching, while missing pipeline diameters and operating pressure limits are approximated using machine learning and rule-based methods. Compressor stations, gas production and storage sites, gas-fired power plants, and LNG terminals are integrated into the network topology. Compared with SciGRID\_gas, the most comprehensive open dataset to date, OpenGasGrid covers 68.3\% instead of 59.6\% of the pipeline length reported by ENTSOG, and its diameter approximation achieves a cross-validated mean absolute error of 36~mm versus 296~mm for the method predominantly used in SciGRID\_gas.
OpenGasGrid and its complete workflow are publicly available, facilitating reproducibility and future updates as more data become available. An interactive map further supports its visualization, modification, and extension.
\end{abstract}
\begin{document}

\flushbottom
\maketitle
%
%
\thispagestyle{empty}

\section*{Background \& Summary}
\label{sec:Background}
To support the decarbonization of Europe's energy system, energy infrastructures, such as power and gas systems, are expected to become increasingly integrated to exploit cross-sectoral synergies and reduce overall energy system costs~\cite{EUEnergySystemIntegration2020}. Energy system optimization models (ESOMs) support the integrated planning and operation of these infrastructures by representing their interactions and interdependencies~\cite{Klatzer2022}. In recent years, several open-source ESOM frameworks have been developed for integrated energy systems, including PyPSA~\cite{Brown2018a}, OSeMOSYS~\cite{Loeffler2017}, Tulipa~\cite{Tulipa2023}, and LEGO~\cite{Wogrin2022-LEGO}. However, data on the underlying energy infrastructure typically remain proprietary to infrastructure operators. The few publicly available data are dispersed across multiple sources and formats, often lack a topologically consistent network representation, are cumbersome to extract from image-based maps, and may be too coarse for direct use in ESOMs.

To close this gap, open energy infrastructure datasets have been developed, e.g., for the European high-voltage grid~\cite{Xiong2024}, based on OpenStreetMap~\cite{OSM2026} (OSM).
For the European gas infrastructure, however, coherent open datasets remain limited. Sources such as Global Energy Monitor~\cite{GEMPipelines2026} (GEM) and OSM provide pipeline geometries and attributes but no consistent network topology, whereas ENTSOG/GIE maps~\cite{SystemCapacityMap2024} depict the network without geospatial referencing or technical attributes. The most comprehensive open dataset to date is IGGIELGN~\cite{IGGIELGN}, developed in the SciGRID\_gas project~\cite{Pluta2022,SciGRID-gas-project}. 
It provides a graph-based representation of Europe's gas transmission network with pipeline lengths, diameters, upper operating pressure limits, and maximum flow capacities, as well as connected infrastructure for gas production, storage, and utilization.
Nevertheless, IGGIELGN has several limitations, including
(i)~the lack of an automated workflow for updating the dataset as additional open data become available,
(ii)~the approximation of missing pipeline diameters and upper operating pressure limits mostly by global medians, and the absence of pipeline size categories, which are not retained from the underlying 2019 ENTSOG Transmission Capacity Map and could otherwise constrain the possible diameters,
(iii)~maximum flow capacities that are likewise mostly approximated by a global median and substantially overestimate the physically feasible gas flow,
(iv)~a network representation in which compressor stations are not integrated into the topology, pipelines with different operating pressure limits are directly connected, and lower operating pressure limits are not provided, limiting its applicability to simplified gas flow modeling, such as transport models, and 
(v)~the use of OSM data solely for topology comparisons, rather than as a source of pipeline attributes.

To address these limitations, this paper presents a novel open dataset of the European gas infrastructure, referred to as \textit{OpenGasGrid}. At its core, OpenGasGrid comprises a georeferenced and topologically consistent graph representation of Europe's gas transmission network based on the heads-up digitized 2024 ENTSOG/GIE System Capacity Map~\cite{SystemCapacityMap2024}, retaining its pipeline size categories. Starting from this representation, a fully automated Python workflow enriches the network with pipeline attributes from public sources, including GEM and OSM, and integrates compressor stations, gas production sites, gas storage sites, gas-fired power plants, and LNG terminals into the topology. Missing pipeline diameters are approximated using an ExtraTrees classifier with feature engineering, while missing upper and lower operating pressure limits are approximated through rule-based assignment. Nodes are distinguished by their pressure levels, and pipelines with different operating pressure limits are connected through control valves. As upper and lower operating pressure limits are provided for all pipelines, maximum gas flows can be derived from the pipeline characteristics rather than approximated independently.

As comprehensive ground-truth data on the European gas transmission network are unavailable, OpenGasGrid is evaluated against ENTSOG pipeline inventory statistics at the country level, by cross-validation on arcs with known diameters, and in comparison with IGGIELGN. OpenGasGrid covers \qty{68.3}{\percent} of the pipeline length reported by ENTSOG, compared to \qty{59.6}{\percent} for IGGIELGN. For missing pipeline diameters, cross-validation yields a mean absolute error of \qty[parse-numbers = false]{36.40\pm4.50}{\milli\metre}, compared to \qty[parse-numbers = false]{296.08\pm0.82}{\milli\metre} for the global median on the same data. The latter is the predominant estimator in IGGIELGN, with a reported mean absolute error of \qty{249.9}{\milli\metre}. The rule-based assignment of operating pressure limits, using country-specific limits complemented by compressor station data, yields a more differentiated representation than in IGGIELGN, although its accuracy cannot be quantified due to the scarcity of reference values. Overall, OpenGasGrid thus supports more realistic gas flow modeling in ESOMs.

The usage notes summarize the physical basis of pipeline gas flow modeling in ESOMs, from dynamic and steady-state models to simplified transport models, including the derivation of maximum gas flows from the pipeline attributes provided in OpenGasGrid. To facilitate access to and interaction with the dataset, OpenGasGrid can be readily visualized, modified, and extended using the interactive gas infrastructure toolkit QGas~\cite{Quantschnig2026QGas}. OpenGasGrid is intended as a living, community-driven project, with regular releases incorporating additional data as they become publicly available.

\begingroup

\newcommand{\sourcecell}[1]{{\raggedright #1\par}}

\begin{table}[!t]
\centering
\scriptsize
\setlength{\tabcolsep}{2pt}
\renewcommand{\arraystretch}{1.15}
    \caption{Overview of input data sources and their respective contributions to the dataset.}
    \label{tab:sources}
\begin{tabular}{
    p{\dimexpr0.22\textwidth-2\tabcolsep\relax}
    p{\dimexpr0.75\textwidth-2\tabcolsep\relax}
}
    \toprule
    \sourcecell{\textbf{Source}} & \sourcecell{\textbf{Description}} \\
    \midrule
    \multirow[t]{3}{=}{\sourcecell{European Network of Transmission System Operators for Gas \& Gas Infrastructure Europe \\ (ENTSOG), (GIE)}} & \sourcecell{\textbf{Elements:} Network topology} \\*
     & \sourcecell{\textbf{Data source:} 2024 ENTSOG/GIE System Capacity Map~\cite{SystemCapacityMap2024}}\\*
     & \sourcecell{\textbf{Data records:} All geometry and pipeline size category records in \textit{pipelines.geojson}} \\*
     & \sourcecell{\textbf{Comment:} Pipeline geometries were heads-up digitized and manually georeferenced from the published map.} \\
    \hline
    \multirow[t]{3}{=}{\sourcecell{Global Energy Monitor \\ (GEM)}} & \sourcecell{\textbf{Elements:} Pipelines, gas production sites, and LNG terminals} \\*
     & \sourcecell{\textbf{Data source (license):} Global Gas Infrastructure Tracker -- Gas Pipelines -- October 2026 release~\cite{GEMPipelines2026} (CC BY 4.0);\\
                                          Global Oil and Gas Extraction Tracker -- March 2026 release~\cite{GEMProductions2026}(CC BY 4.0);\\
                                          Global Gas Infrastructure Tracker -- LNG Terminals -- October 2026 release~\cite{GEMLNGs2026} (CC BY 4.0)}\\*
     & \sourcecell{\textbf{Data records:} Subset of diameter records in \textit{pipelines.geojson}, and all records in \textit{productions.geojson} and \textit{lngs.geojson}} \\
    \hline
    \multirow[t]{3}{=}{\sourcecell{Gas Infrastructure Europe \\ (GIE)}} & \sourcecell{\textbf{Elements:} Gas storage sites} \\*
     & \sourcecell{\textbf{Data source:} GIE Storage Database~\cite{GIEStorage2026}}\\*
     & \sourcecell{\textbf{Data records:} All records in \textit{storages.geojson} except for coordinates, which come from an internet survey} \\*
     & \sourcecell{\textbf{Comment:} Data as of 26 August 2026} \\
    \hline
    \multirow[t]{3}{=}{\sourcecell{OpenStreetMap \\ (OSM)}} & \sourcecell{\textbf{Elements:} Pipelines} \\*
     & \sourcecell{\textbf{Data source (license):} OpenStreetMap contributors~\cite{OSM2026} (ODbL-1.0)}\\*
     & \sourcecell{\textbf{Data records:} Subset of diameter and operating pressure records in \textit{pipelines.geojson}} \\*
     & \sourcecell{\textbf{Comment:} Data queried 24 November 2026} \\
    \hline
    \multirow[t]{3}{=}{\sourcecell{SciGRID\_gas INET \\ (INET)}} & \sourcecell{\textbf{Elements:} Pipelines} \\*
     & \sourcecell{\textbf{Data source (license):} SciGRID\_gas INET\_Raw (Version 1.4)~\cite{INETRaw} (CC BY 4.0)}  \\*
     & \sourcecell{\textbf{Data records:} Subset of diameter and operating pressure records in \textit{pipelines.geojson}} \\*
     & \sourcecell{\textbf{Comment:} Data is collected exclusively through an internet survey} \\
    \hline
    \multirow[t]{3}{=}{\sourcecell{Open Data R\'eseaux-\'Energies \\ (ODRÉ)}} & \sourcecell{\textbf{Elements:} Network topology and pipelines} \\*
     & \sourcecell{\textbf{Data source (license):} Simplified track of the precise NaTran network at about 250 m (2024 update)~\cite{ODRENaTran2025} (LO 2.0);\\
                                          Simplified track of the precise T\'erega network at about 250 m (2023 update)~\cite{ODRETerega2023} (LO 2.0);\\
                                          Annual departmental lengths of pipelines of the French gas transmission system~\cite{ODRE2025} (LO 2.0)} \\*
     & \sourcecell{\textbf{Data records:} Subset of diameter records in \textit{pipelines.geojson}} \\
    \hline
    \multirow[t]{3}{=}{\sourcecell{PyPSA powerplantmatching}} & \sourcecell{\textbf{Elements:} Gas-fired power plants} \\*
     & \sourcecell{\textbf{Data sources:} PyPSA powerplantmatching~\cite{GotzensPerforming2019} (v0.9.1)~\cite{PyPSApowerplantmatchingZenodo} (CC BY 4.0)}\\*
     & \sourcecell{\textbf{Data records:} All records in \textit{powerplants.geojson}} \\
    \hline
    \multirow[t]{3}{=}{\sourcecell{Internet survey}} & \sourcecell{\textbf{Elements:} Pipelines and compressor stations} \\*
     & \sourcecell{\textbf{Data source:}: Webpages of infrastructure operators, municipalities, and compressor manufacturers} \\*
     & \sourcecell{\textbf{Data records:} Subset of diameter and operating pressure records in \textit{pipelines.geojson} and all records in \textit{compressorstations.geojson} } \\
\bottomrule
\end{tabular}
\end{table}

\endgroup

\phantomsection
\section*{Methods}
\label{sec:Methods}
This section details the methodology used to construct the OpenGasGrid dataset. The backbone of the dataset is the topological representation of the gas transmission network and its technical attributes, including pipeline length, diameter, and operating pressure limits. This network provides the basis for integrating infrastructure, including compressor stations, gas production sites, gas storage sites, gas-fired power plants, and LNG terminals. The input data sources are summarized in Table~\ref{tab:sources}. 
The methodology follows the workflow depicted in Figure~\ref{fig:workflow}, comprising the construction and georeferencing of the network topology, the automated matching of pipeline topologies from open sources for attribute transfer, the matching of gas infrastructure to the network, and the approximation of missing data using machine learning and rule-based methods. Manual data inputs and corrections can optionally be applied at two stages of the workflow: before data assignment and before approximating missing data, e.g., after editing in QGas~\cite{Quantschnig2026QGas}. In the following, each step of the workflow is described in detail.
The code used to construct the OpenGasGrid dataset is available in a GitHub repository (\href{https://github.com/IEE-TUGraz/OpenGasGrid/tree/v0.1}{github.com/IEE-TUGraz/OpenGasGrid/tree/v0.1}), supporting reproducibility and facilitating future updates as additional data become publicly available.

\ifdefined\workflowstandalone
\else
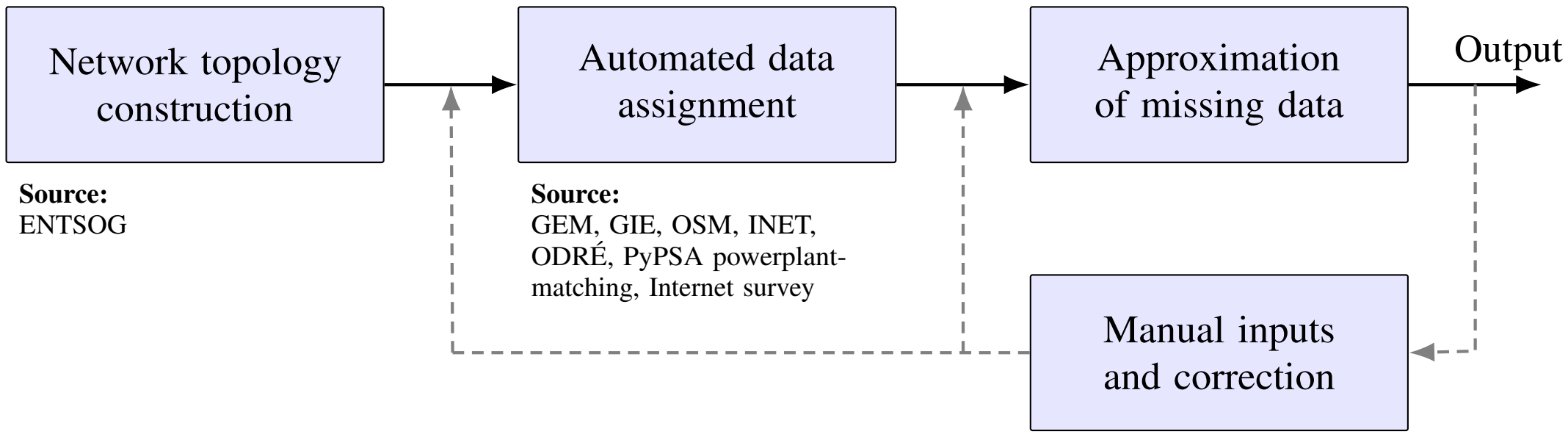
\begin{figure}[!t]
    \centering
\fi
    \begin{tikzpicture}[
        node distance=1.2cm,
        >=Latex,
        workflow/.style={
            draw,
            rounded corners=0.5pt,
            align=center,
            text width=0.18\textwidth,
            minimum width=0.18\textwidth,
            minimum height=1.4cm,
            fill=blue!10
        },
        datasource/.style={align=left, text width=0.18\textwidth, font=\scriptsize},
        flowarrow/.style={->, thick},
        dashedarrow/.style={->, thick, densely dashed}
    ]
        \node[workflow                ] (step1) {Network topology construction};
        \node[workflow, right=of step1] (step2) {Automated data assignment};
        \node[workflow, right=of step2] (step3) {Approximation of missing data};
        \node[workflow, below= 1.0cm of step3] (step4) {Manual inputs\\and correction};
        \coordinate (output1) at ([xshift=0.6cm]step3.east);
        \coordinate (output2) at ([xshift=0.6cm]output1);
        \coordinate (loop1) at ([xshift=0.6cm]step1.east);
        \coordinate (loop2) at ([xshift=0.6cm]step2.east);

        \node[datasource, below=0.06cm of step1] (source1) {\textbf{Source:}\\ ENTSOG};
        \node[datasource, below=0.06cm of step2] (source2) {\textbf{Source:}\\ GEM, GIE, OSM, INET, ODRÉ, PyPSA powerplantmatching,  Internet survey};
        \node[datasource, below=0.06cm of step4] (source4) {};

        \draw[flowarrow  ] (step1) -- node[above, align=center] {} (step2);
        \draw[flowarrow  ] (step2) -- node[above, align=center] {} (step3);
        \draw[-,thick    ] (step3) -- node[above, align=center] {} (output1.east);
        \draw[flowarrow  ] (output1) -- node[above, align=center] {Output} (output2.east);

        \coordinate (feedbackcorner1) at ([yshift=-2.4cm]output1);
        \draw[->,  thick, color=gray, densely dashed] (output1) -- (feedbackcorner1) -- (step4.east);

        \coordinate (feedbackcorner2) at ([xshift=-0.6cm]step4.west);
        \coordinate (feedbackcorner3) at ([xshift=-4.6cm]feedbackcorner2);
        \draw[-,  thick, color=gray, densely dashed] (step4.west) -- (feedbackcorner2) -- (feedbackcorner3);
        \draw[->, thick, color=gray, densely dashed] (feedbackcorner2) -- (loop2);
        \draw[->, thick, color=gray, densely dashed] (feedbackcorner3) -- (loop1);

    \end{tikzpicture}
\ifdefined\workflowstandalone
\else
    \caption{Workflow for constructing the OpenGasGrid dataset.}
    \label{fig:workflow}
\end{figure}
\fi

\subsection*{Network topology construction}
\label{sec:NetworkTopo}
The OpenGasGrid network topology is based on the 2024 ENTSOG/GIE System Capacity Map~\cite{SystemCapacityMap2024}, which covers Europe as well as parts of Northern Africa, Russia, the Caucasus, and the Middle East. The map is provided as a PDF without an explicit graph representation (i.e., nodes and pipeline arcs), geospatial referencing, or the network attributes required for energy system modeling such as pipeline length, diameter, and operating pressure limits. However, it comprises multiple layers representing geographic features, including country borders, shorelines, landmass, and pipeline routes. The pipeline routes are compiled in several layers that group pipelines into three size categories by nominal diameter ($\mathrm{DN}$):
small (S) for $\mathrm{DN} < 600$, medium (M) for $600 \leq \mathrm{DN} < 900$, and large (L) for $\mathrm{DN} \geq 900$.

The first step in constructing the network topology is the georeferencing of the map. Relevant layers, listed in Table~\ref{tab:PDF_Layers}, are extracted and stored individually. Georeferencing to WGS~84 (EPSG:4326) is performed in QGIS~\cite{QGIS2026}, with an OSM basemap~\cite{OSM2026} as spatial reference. A total of 185 ground control points at clearly identifiable landmarks (e.g., tri-border points, coastlines, lakes, and islands) are manually selected. The transformation uses a thin plate spline~\cite{Bookstein1989} with nearest-neighbour resampling, and the same ground control points are applied to all extracted layers.

Next, pipeline routes are heads-up digitized from the georeferenced layers in QGIS, creating one shapefile per size category and storing the category as an attribute of each route. The shapefiles are merged, and each route is assigned a unique identifier for traceability. The line representation is then converted into a network graph: a node is introduced at each location where routes intersect, and the routes are split into pipeline arcs connected to that node. All route intersections are thus treated as nodes, regardless of whether they represent physical junctions or crossings. This design choice ensures topological connectivity but may overestimate the number of physical network interconnections.

Finally, the digitized topology is visually compared with pipeline routes from OSM, which are assumed to provide the most spatially accurate, although highly fragmented, network representation available to us. OSM data are retrieved via Overpass Turbo (see Figure~\ref{fig:OSMQuery}) by querying elements tagged man\_made = pipeline and substance = gas within a bounding box of \ang{27}--\ang{72}~N and \ang{11}~W--\ang{59}~E, which encloses the area covered by the ENTSOG/GIE map. The comparison reveals a spatial misalignment that impedes graph-based route matching (see~\hyperref[sec:DataAssignment]{Automated data assignment}). The topology is therefore aligned with OSM using the QGIS Vector Bender~\cite{VectorBender2019} plugin and approximately \num{3000} control points, yielding the final network topology.

\phantomsection
\subsection*{Automated data assignment}
\label{sec:DataAssignment}
The constructed network topology is enriched with open data through automated data assignment procedures. Data sources (Table~\ref{tab:sources}) include GEM~\cite{GEMPipelines2026,GEMProductions2026,GEMLNGs2026},
Gas Infrastructure Europe~(GIE)~\cite{GIEStorage2026}, OSM~\cite{OSM2026}, SciGRID\_gas INET~(INET)~\cite{INETRaw},
Open Data Réseaux-Énergies~(ODRÉ)~\cite{ODRENaTran2025,ODRETerega2023,ODRE2025}, PyPSA powerplantmatching~\cite{PyPSApowerplantmatchingZenodo}, and an internet survey. 
GEM provides pipeline, gas production site, and LNG terminal data, while GIE provides gas storage site data. OSM and INET provide pipeline data only, whereas ODRÉ provides detailed pipeline geometries for France without pipeline-level attributes, but with separate maximum diameter--length distributions at the department level. 

PyPSA powerplantmatching provides data for gas-fired power plants, and an internet survey supplies pipeline data, compressor station data, and country-level pipeline operating pressure limits. Data from the internet survey are entered manually: pipeline attributes are assigned to the corresponding pipeline arcs by their ID, and compressor stations are assigned their station type and connected pipeline arcs. For pipeline data, attribute assignment follows a hierarchical approach in which manually assigned data receive the highest priority and are never overwritten, followed by GEM, OSM, INET, and ODRÉ data. Consistent with the georeferenced network topology, all data sources are represented in WGS 84 (EPSG:4326). Distances used in the matching procedures are computed as great-circle (haversine) distances, and pipeline lengths are computed as geodesic lengths on the WGS~84 reference ellipsoid (EPSG:7030).

\setlength{\fboxsep}{0pt}

\providecommand{\matchingprinciplepicturefolder}{pictures}

\newsavebox{\imagegrid}
\newlength{\panelwidth}
\newlength{\gridwidth}
\newlength{\mapborderwidth}
\newlength{\paneltitlexshift}
\newlength{\paneltitleyshift}

\setlength{\panelwidth}{0.48\textwidth}
\setlength{\mapborderwidth}{0.5pt} 
\setlength{\gridwidth}{\dimexpr\panelwidth-2\mapborderwidth\relax}
\setlength{\paneltitlexshift}{0pt} 
\setlength{\paneltitleyshift}{4pt} 
\newcommand{\figurewidth}{\textwidth} 
\newcommand{\leftpaneltitle}{}
\newcommand{\middlepaneltitle}{}
\newcommand{\rightpaneltitle}{}
\newcommand{\paneltitlefontsize}{\normalsize} 
\newcommand{\paneltitleweight}{\mdseries}     
\newcommand{\routenodex}{30}                  
\newcommand{\routenodey}{70}                  
\newcommand{\routenodefontsize}{\scriptsize}
\newcommand{\routenodeweight}{\mdseries}
\definecolor{matchingtopologycolor}{HTML}{222222}
\definecolor{matchingprojectioncolor}{HTML}{E87516}
\definecolor{matchinggemcolor}{HTML}{006DFF}
\definecolor{matchingrejectedcolor}{HTML}{DF145B}
\definecolor{matchingacceptedcolor}{HTML}{008B1C}
\newcommand{\matchingprincipleosmcredittext}{OpenStreetMap Contributors}
\newcommand{\matchingprincipleosmcreditcolor}{83CBEB}
\newcommand{\matchingprincipleosmcreditfontsize}{\scriptsize}
\newcommand{\matchingprincipleosmcreditxshift}{-1pt}
\newcommand{\matchingprincipleosmcredityshift}{1pt}
\newcommand{\matchingprincipleosmcreditinnersep}{1pt}
\definecolor{matchingprincipleosmcreditlink}{HTML}{\matchingprincipleosmcreditcolor}

\newcommand{\matchingprincipleosmcreditnode}{%
  \node[
    anchor=south east,
    fill=white,
    fill opacity=1.0,
    text opacity=1,
    draw=none,
    rounded corners=1pt,
    inner sep=\matchingprincipleosmcreditinnersep,
    font=\matchingprincipleosmcreditfontsize,
    xshift=\matchingprincipleosmcreditxshift,
    yshift=\matchingprincipleosmcredityshift
  ] at (matchingprinciplepanelimage.south east) {%
    \hypersetup{urlcolor=matchingprincipleosmcreditlink}%
    \textcopyright\ \href{https://www.openstreetmap.org/copyright}{\matchingprincipleosmcredittext}%
  };
}

\newcommand{\matchingprinciplelegendline}[2]{%
  \tikz[baseline=-0.5ex]{%
    \draw[color=#1, line width=1pt, #2] (0,0) -- (10pt,0);%
  }%
}
\newcommand{\matchingprinciplelegendcircleline}[2]{%
  \tikz[baseline=-0.5ex]{%
    \draw[color=#1, line width=1pt, #2] (0,0) -- (10pt,0);%
    \filldraw[color=#1, line width=0.5pt, fill=#1] (0,0) circle[radius=1.75pt];%
  }%
}
\newcommand{\matchingprinciplelegend}{%
  {\scriptsize
    \begin{tabular}{@{}c@{\hspace{8pt}}c@{\hspace{8pt}}c@{\hspace{8pt}}c@{\hspace{8pt}}c@{}}
      \matchingprinciplelegendcircleline{matchingtopologycolor}{solid}\hspace{3pt}Network topology &
      \matchingprinciplelegendcircleline{matchingprojectioncolor}{densely dotted}\hspace{3pt}Endpoint projection &
      \matchingprinciplelegendline{matchinggemcolor}{densely dashed}\hspace{3pt}GEM segment &
      \matchingprinciplelegendline{matchingrejectedcolor}{solid}\hspace{3pt}Rejected route &
      \matchingprinciplelegendline{matchingacceptedcolor}{solid}\hspace{3pt}Accepted route
    \end{tabular}%
  }%
}

\newcommand{\routeimage}[2]{%
  \begin{overpic}[width=0.285\linewidth]{\matchingprinciplepicturefolder/matching_cand_#1.png}%
    \put(\routenodex,\routenodey){%
      \makebox(0,0)[t]{{\routenodefontsize\routenodeweight #2}}%
    }%
  \end{overpic}%
}

\newcommand{\paneltitle}[1]{%
  \makebox[\linewidth][c]{%
    \kern\paneltitlexshift
    \raisebox{\paneltitleyshift}{%
      {\paneltitlefontsize\paneltitleweight #1}%
    }%
    \kern-\paneltitlexshift
  }\par\smallskip
}

\newcommand{\largeimagepanel}[3]{%
  \begin{minipage}[t]{\panelwidth}
    \centering
    \paneltitle{#1}
    {%
      \setlength{\fboxrule}{\mapborderwidth}%
      \fbox{%
        \begin{tikzpicture}[baseline=(matchingprinciplepanelimage.base)]
          \node[inner sep=0pt, outer sep=0pt] (matchingprinciplepanelimage) {%
            \includegraphics[
              width=\dimexpr\linewidth-2\fboxsep-2\fboxrule\relax,
              height=\dimexpr\ht\imagegrid+\dp\imagegrid\relax,
              keepaspectratio
            ]{\matchingprinciplepicturefolder/#2}%
          };
          #3
        \end{tikzpicture}%
      }%
    }
  \end{minipage}%
}

\ifdefined\matchingprinciplestandalone
\noindent\begin{minipage}{\textwidth}
\else
\begin{figure}[!t]
\fi
\centering
\noindent\makebox[\figurewidth][c]{%
  \raisebox{-8pt}[\height][\depth]{\matchingprinciplelegend}%
}\par
\vspace{0.5\baselineskip}

\sbox{\imagegrid}{%
  \begin{minipage}{\gridwidth}
    \centering
    \routeimage{1}{$S_{r_1}=0.607$}\hfill
    \routeimage{2}{$S_{r_2}=0.483$}\hfill
    \routeimage{3}{$S_{r_3}=0.544$}

    \vspace{0.02\linewidth}

    \routeimage{4}{$S_{r_4}=0.715$}\hfill
    \routeimage{5}{$S_{r_5}=0.593$}\hfill
    \routeimage{6}{$S_{r_6}=0.498$}

    \vspace{0.02\linewidth}

    \routeimage{7}{$S_{r_7}=0.568$}\hfill
    \routeimage{8}{$S_{r_8}=0.660$}\hfill
    \routeimage{9}{$S_{r_9}=0.480$}
  \end{minipage}%
}

\resizebox{\figurewidth}{!}{%
  \begin{minipage}{1.45\textwidth}
    \largeimagepanel{\leftpaneltitle}{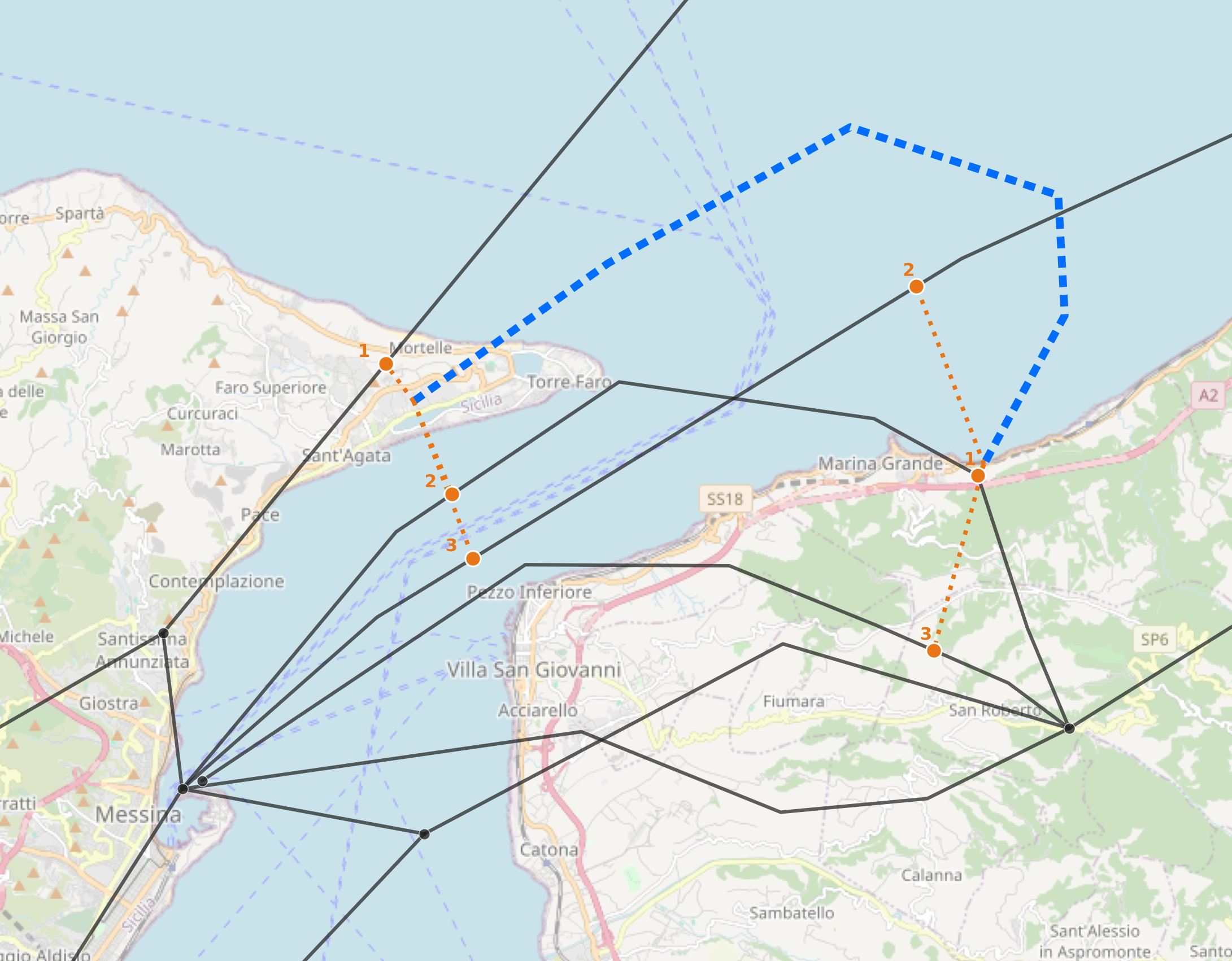}{\matchingprincipleosmcreditnode}
    \hfill
    \begin{minipage}[t]{\panelwidth}
      \centering
      \paneltitle{\middlepaneltitle}
      {\setlength{\fboxrule}{\mapborderwidth}\fbox{\usebox{\imagegrid}}}
    \end{minipage}
    \hfill
    \largeimagepanel{\rightpaneltitle}{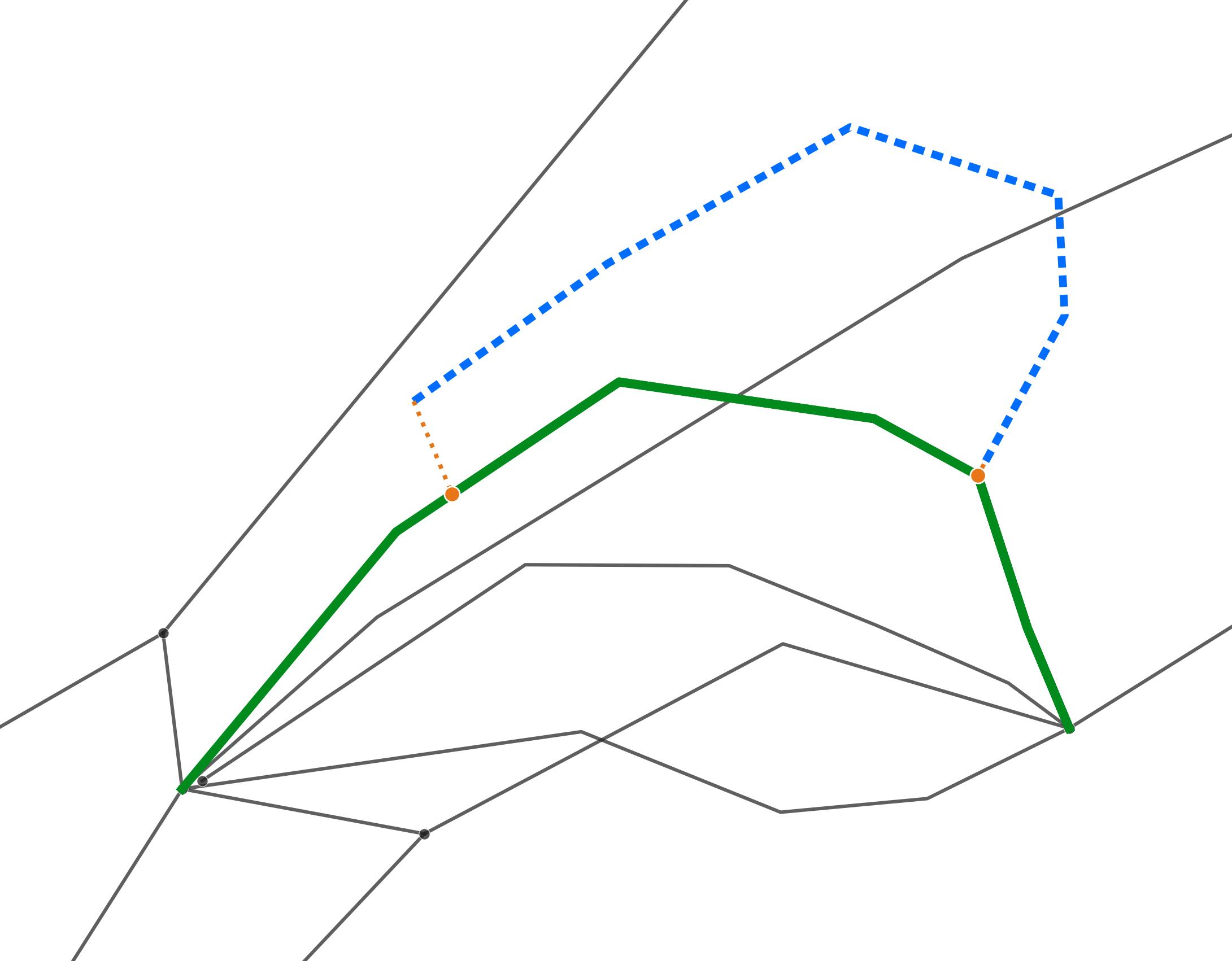}{}
  \end{minipage}%
}

\ifdefined\matchingprinciplestandalone
\end{minipage}
\else
\caption{Graph-based route-matching procedure. Projection of source pipeline geometries onto the network topology (left), candidate routes with similarity scores (middle), and attribute transfer to pipeline arc (right).}
\label{fig:Matching}

\end{figure}
\fi

\subsubsection*{Pipelines}
Pipeline geometries from openly available sources (GEM, OSM, and INET) are matched to routes in the network topology to transfer their attributes to the corresponding pipeline arcs, using graph-based route matching with similarity-based acceptance. For data sources without pipeline-level attributes (ODRÉ for France), the procedure is adapted as described at the end of this section.

The network topology is represented as a directed graph to identify pipeline arcs corresponding to the source pipeline geometries. Let $\mathcal{G}=(\mathcal{V},\mathcal{A},\psi)$ be a directed graph, where $\mathcal{V}$ and $\mathcal{A}$ denote the sets of network nodes and pipeline arcs, indexed by $v$ and $a$, respectively, and the function $\psi:\mathcal{A}\rightarrow\mathcal{V}\times\mathcal{V}$ maps each arc to its endpoints.

For the graph-based route matching, the endpoints of each source pipeline geometry are projected onto the five closest arcs (three for OSM). For each pair of projected start and end points, a $k$-shortest-path algorithm~\cite{Yen1971} identifies the $k=4$ lowest-cost routes, which together form the set of candidate routes $\mathcal{R}$, indexed by $r$. Each $r$ comprises a subset of candidate arcs $\mathcal{A}_r\subseteq\mathcal{A}$, and the cost of route $r$ is given by $C_{r}=\sum_{a\in\mathcal{A}_r} C_a$. The routing cost of each arc is defined as $C_a := f_a^\mathrm{size} L_a + P_a^\mathrm{lateral} + P_a^\mathrm{angle} + P_a^\mathrm{prog}$, where $L_a$ denotes the arc length and $f_a^\mathrm{size}\geq1$ is a factor that increases with the deviation between the arc size category (S, M, or L) and the size category implied by the diameter of the evaluated pipeline geometry. The penalty terms $P_a^\mathrm{lateral}$, $P_a^\mathrm{angle}$, and $P_a^\mathrm{prog}$ quantify deviations between the arc and the evaluated pipeline geometry in lateral position, alignment angle, and route progression, respectively. Routes whose length exceeds a multiple of the source geometry length are discarded.

Subsequently, the best-matching route $r^*=\arg\max_{r\in\mathcal{R}} S_{r}$, is selected based on its similarity score. The score is defined as $S_{r} := \alpha S_{r}^{\mathrm{shape}} + \beta S_{r}^{\mathrm{bearing}} + \gamma S_{r}^{\mathrm{length}} + \delta S_{r}^{\mathrm{snap}}$, where $S_{r}^{\mathrm{shape}}$ quantifies the geometric similarity between the candidate route and the evaluated pipeline geometry, $S_{r}^{\mathrm{bearing}}$ measures the agreement of their overall directions, $S_{r}^{\mathrm{length}}$ compares their total lengths, and $S_{r}^{\mathrm{snap}}$ measures the displacement required to snap the geometry endpoints to the candidate route. The selected weights are $\alpha=0.50$, $\beta=0.20$, $\gamma=0.15$, and $\delta=0.15$. The definitions and mathematical formulations of these similarity measures are summarized in Table~\ref{tab:similarity_metrics}. The best-matching route is accepted only if $S_{r^*}\geq0.70$ and if $D_{r^*}^{\mathrm{shape}}$ and $D_{r^*}^{\mathrm{snap}}$ do not exceed length-dependent limits, capped at \qty{35}{\kilo\meter}. Finally, the attributes of the source pipeline geometry are transferred to the pipeline arcs comprising the accepted route.

Figure~\ref{fig:Matching} illustrates the graph-based route matching with similarity-based acceptance for data sources that provide pipeline geometries and associated attributes (GEM, OSM, and INET). The left panel shows the projection of the source pipeline geometry endpoints onto the pipeline arcs. The middle panel shows the identified candidate routes and their similarity scores, while the right panel illustrates the transfer of attributes from the source pipeline geometry to the pipeline arcs comprising the best-matching route.

For ODRÉ, the matching procedure is reversed: pipeline segments in the network topology are matched to routes in the ODRÉ geometries, and their size categories are transferred to the matched geometries. The matching uses a similarity score of the same form as defined above.
The ODRÉ geometries are then grouped by department and size category to reconstruct pipeline diameters from the reported diameter--length distributions. The distributions are mapped to the permitted nominal diameters and rescaled to the total geometric pipeline length of each department and size category. The resulting diameter-specific length shares define cumulative quotas for assigning diameters to individual pipeline geometries. Finally, the reconstructed diameters are transferred back to the corresponding pipeline arcs in the network topology, filling only missing diameter values.

\begingroup

\providecommand{\topologypicturefolder}{pictures}

\newsavebox{\compressorstationimage}
\newsavebox{\compressorsecondstationimage}
\newlength{\compressorleftpanelwidth}
\newlength{\compressorrightpanelwidth}
\newlength{\compressorborderwidth}
\newlength{\compressortitlexshift}
\newlength{\compressortitleyshift}
\newlength{\compressorrowgap}
\newlength{\compressorlegendgap}

\setlength{\compressorleftpanelwidth}{0.30\textwidth}
\setlength{\compressorrightpanelwidth}{0.68\textwidth}
\setlength{\compressorborderwidth}{0.2pt}
\setlength{\compressortitlexshift}{0pt}
\setlength{\compressortitleyshift}{4pt}
\setlength{\compressorrowgap}{0.5cm}
\setlength{\compressorlegendgap}{2pt}

\newcommand{\compressorleftpaneltitle}{}
\newcommand{\compressorrightpaneltitle}{}
\newcommand{\compressortitlefontsize}{\scriptsize}
\newcommand{\compressortitleweight}{\mdseries}

\newcommand{\compressorlegendpipelinecolor}{0070F3}
\newcommand{\compressorlegendcompressorlinecolor}{F9F871}
\newcommand{\compressorlegendcontrolvalvecolor}{FF00FF}
\newcommand{\compressorlegendshortpipecolor}{FF8800}
\newcommand{\compressorlegendnodecolor}{FF6B6B}
\newcommand{\compressorlegendcompressorcolor}{F9F871}
\newcommand{\compressorlegendstoragecolor}{1BC47D}
\newcommand{\compressorlegendpowerplantcolor}{B180DA}
\newcommand{\compressorlegendpipelinewidth}{1pt}
\newcommand{\compressorlegendcompressorlinewidth}{1pt}
\newcommand{\compressorlegendcontrolvalvewidth}{1pt}
\newcommand{\compressorlegendshortpipewidth}{1pt}
\newcommand{\compressorlegendpipelineoutlinewidth}{1.4pt}
\newcommand{\compressorlegendcompressorlineoutlinewidth}{1.4pt}
\newcommand{\compressorlegendcontrolvalveoutlinewidth}{1.4pt}
\newcommand{\compressorlegendshortpipeoutlinewidth}{1.4pt}
\newcommand{\compressorlegendlinelength}{6pt}
\newcommand{\compressorlegendcircleradius}{2pt}
\newcommand{\compressorlegendoutlinewidth}{0.2pt}
\newcommand{\compressorlegendentrygap}{8pt}
\newcommand{\compressorlegendfontsize}{\scriptsize}
\newcommand{\compressorimagelegendfontsize}{\tiny}
\newcommand{\compressorimagelegendxshift}{1pt}
\newcommand{\compressorimagelegendyshift}{-1pt}
\newcommand{\compressorimagelegendinnersep}{1pt}
\newcommand{\compressorosmcreditcolor}{83CBEB}
\newcommand{\compressorosmcreditfontsize}{\tiny}
\newcommand{\compressorosmcreditxshift}{-1pt}
\newcommand{\compressorosmcredityshift}{1pt}
\newcommand{\compressorosmcreditinnersep}{1pt}
\newcommand{\compressorosmcredittext}{OpenStreetMap Contributors}
\definecolor{compressorosmcreditlink}{HTML}{\compressorosmcreditcolor}
\newcommand{\compressorlegendpipelinetext}{Pipelines}
\newcommand{\compressorlegendcompressorlinetext}{Compressor lines (CL)}
\newcommand{\compressorlegendcontrolvalvetext}{Control valves (CV)}
\newcommand{\compressorlegendshortpipetext}{Short pipes (SP)}
\newcommand{\compressorlegendnodetext}{Nodes (N)}
\newcommand{\compressorlegendcompressortext}{Compressor stations (CS)}
\newcommand{\compressorlegendstoragetext}{Gas storage sites (ST)}
\newcommand{\compressorlegendpowerplanttext}{Gas-fired power plants (PP)}

\newcommand{\compressorlegendline}[3]{%
  \tikz[baseline=-0.5ex]{%
    \definecolor{compressorlegendlinecolor}{HTML}{#1}%
    \draw[black, line cap=butt, line width=#3]
      (0,0) -- (\compressorlegendlinelength,0);%
    \draw[color=compressorlegendlinecolor, line cap=butt, line width=#2]
      (0,0) -- (\compressorlegendlinelength,0);%
  }%
}

\newcommand{\compressorlegendcircle}[1]{%
  \tikz[baseline=-0.5ex]{%
    \definecolor{compressorlegendcirclecolor}{HTML}{#1}%
    \filldraw[
      fill=compressorlegendcirclecolor,
      draw=black,
      line width=\compressorlegendoutlinewidth
    ] (0,0) circle[radius=\compressorlegendcircleradius];%
  }%
}

\newcommand{\compressortopologylegend}{%
  \begin{tikzpicture}
    \node[
      fill=white,
      draw=none,
      rounded corners=1pt,
      inner sep=3pt,
      font=\compressorlegendfontsize
    ] {%
      \compressorlegendline
        {\compressorlegendpipelinecolor}
        {\compressorlegendpipelinewidth}
        {\compressorlegendpipelineoutlinewidth}%
      \hspace{4pt}\compressorlegendpipelinetext
      \hspace{\compressorlegendentrygap}%
      \compressorlegendline
        {\compressorlegendcompressorlinecolor}
        {\compressorlegendcompressorlinewidth}
        {\compressorlegendcompressorlineoutlinewidth}%
      \hspace{4pt}\compressorlegendcompressorlinetext
      \hspace{\compressorlegendentrygap}%
      \compressorlegendcircle{\compressorlegendnodecolor}%
      \hspace{4pt}\compressorlegendnodetext
      \hspace{\compressorlegendentrygap}%
      \compressorlegendcircle{\compressorlegendcompressorcolor}%
      \hspace{4pt}\compressorlegendcompressortext
    };
  \end{tikzpicture}%
}

\newcommand{\compressorimagelegend}{%
  \begin{tabular}{@{}l@{\hspace{3pt}}l@{}}
    \compressorlegendline
      {\compressorlegendpipelinecolor}
      {\compressorlegendpipelinewidth}
      {\compressorlegendpipelineoutlinewidth}
    & \compressorlegendpipelinetext \\
    \compressorlegendline
      {\compressorlegendcompressorlinecolor}
      {\compressorlegendcompressorlinewidth}
      {\compressorlegendcompressorlineoutlinewidth}
    & \compressorlegendcompressorlinetext \\
    \compressorlegendcircle{\compressorlegendnodecolor}
    & \compressorlegendnodetext \\
    \compressorlegendcircle{\compressorlegendcompressorcolor}
    & \compressorlegendcompressortext \\
    \compressorlegendcircle{\compressorlegendstoragecolor}
    & \compressorlegendstoragetext
  \end{tabular}%
}

\newcommand{\compressorsecondimagelegend}{%
  \begin{tabular}{@{}l@{\hspace{3pt}}l@{}}
    \compressorlegendline
      {\compressorlegendpipelinecolor}
      {\compressorlegendpipelinewidth}
      {\compressorlegendpipelineoutlinewidth}
    & \compressorlegendpipelinetext \\
    \compressorlegendline
      {\compressorlegendcompressorlinecolor}
      {\compressorlegendcompressorlinewidth}
      {\compressorlegendcompressorlineoutlinewidth}
    & \compressorlegendcompressorlinetext \\
    \compressorlegendline
      {\compressorlegendcontrolvalvecolor}
      {\compressorlegendcontrolvalvewidth}
      {\compressorlegendcontrolvalveoutlinewidth}
    & \compressorlegendcontrolvalvetext \\
    \compressorlegendline
      {\compressorlegendshortpipecolor}
      {\compressorlegendshortpipewidth}
      {\compressorlegendshortpipeoutlinewidth}
    & \compressorlegendshortpipetext \\
    \compressorlegendcircle{\compressorlegendnodecolor}
    & \compressorlegendnodetext \\
    \compressorlegendcircle{\compressorlegendcompressorcolor}
    & \compressorlegendcompressortext \\
    \compressorlegendcircle{\compressorlegendpowerplantcolor}
    & \compressorlegendpowerplanttext
  \end{tabular}%
}

\newcommand{\compressorimagewithcustomlegend}[2]{%
  \fbox{%
    \begin{tikzpicture}[baseline=(compressorimage.base)]
      \node[inner sep=0pt, outer sep=0pt] (compressorimage) {\usebox{#1}};
      \node[
        anchor=north west,
        fill=white,
        draw=none,
        rounded corners=1pt,
        inner sep=\compressorimagelegendinnersep,
        font=\compressorimagelegendfontsize,
        xshift=\compressorimagelegendxshift,
        yshift=\compressorimagelegendyshift
      ] at (compressorimage.north west) {#2};
      \node[
        anchor=south east,
        fill=white,
        text opacity=1,
        draw=none,
        rounded corners=1pt,
        inner sep=\compressorosmcreditinnersep,
        font=\compressorosmcreditfontsize,
        xshift=\compressorosmcreditxshift,
        yshift=\compressorosmcredityshift
      ] at (compressorimage.south east) {%
        \hypersetup{colorlinks=true,urlcolor=compressorosmcreditlink}%
        \textcopyright\ \href{https://www.openstreetmap.org/copyright}{\compressorosmcredittext}%
      };
    \end{tikzpicture}%
  }%
}

\newcommand{\compressorimagewithlegend}[1]{%
  \compressorimagewithcustomlegend{#1}{\compressorimagelegend}%
}

\newcommand{\compressorimagewithsecondlegend}[1]{%
  \compressorimagewithcustomlegend{#1}{\compressorsecondimagelegend}%
}

\newcommand{\compressorpaneltitle}[1]{%
  \makebox[\linewidth][c]{%
    \kern\compressortitlexshift
    \raisebox{\compressortitleyshift}{%
      {\compressortitlefontsize\compressortitleweight #1}%
    }%
    \kern-\compressortitlexshift
  }\par\smallskip
}

\newcommand{\compressornetworktopology}{%
  \begin{tikzpicture}[
    pipeline/.style={draw=black, line width=0.25pt},
    pipe/.style={draw=gray, densely dashed, line width=0.1pt},
    continuation/.style={pipeline, densely dashed},
    junction/.style={circle, draw=black, fill=green!30, line width=0.25pt, inner sep=1.3pt, outer sep=0pt},
    powerplant/.style={rectangle, draw=none, fill=black, line width=0.25pt, minimum width=1.5mm, minimum height=1.5mm, inner sep=0pt},
    label text/.style={font=\fontsize{4}{5}\selectfont\bfseries, text=black},
  ]
    \path[use as bounding box] (-5.2,-2.05) rectangle (5.2,2.05);

    \foreach \y in {0.80,0,-0.80}{%
      \draw[continuation] (-4.5,\y) -- (-3.65,\y);
      \draw[pipeline] (-3.65,\y) -- (-3.00,\y);
      \draw[pipeline] (-1.50,\y) -- (3.65,\y);
      \draw[continuation] (3.65,\y) -- (4.5,\y);
    }

    \draw[continuation] (0,-1.8) -- (0,-1.3);
    \draw[pipeline]     (0,-1.3) -- (0,-0.8);
    \draw[pipeline]     (0,-0.8) .. controls (0.15,-0.53) and (0.15,-0.27) .. (0, 0.0);
    \draw[pipeline]     (0, 0.0) .. controls (0.15, 0.27) and (0.15, 0.53) .. (0, 0.8);
    \draw[pipeline]     (0, 0.8) -- (0, 1.0);
    \draw[pipeline]     (0, 1.0) -- (0, 1.4);
    \draw[continuation] (0, 1.4) -- (0, 1.8);

    \node[junction] at (0, 1.8) {};
    \node[label text, anchor=south east] at (0.05, 1.75) {$\mathrm{N_{1}}$};
    \node[junction] at (0,-1.8) {};
    \node[label text, anchor=south east] at (0.05,-1.85) {$\mathrm{N_{11}}$};

    \draw[pipeline]     (-2.25,0.0) -- (-3.00, 0.8);
    \node[label text, anchor=west] at (-2.85, 0.60) {$\mathbf{CL_{1}}$};
    \draw[pipeline]     (-2.25,0.0) -- (-3.00, 0.00);
    \node[label text, anchor=south] at (-2.65,-0.05) {$\mathbf{CL_{3}}$};
    \draw[pipeline]     (-2.25,0.0) -- (-3.00,-0.8);
    \node[label text, anchor=west] at (-2.85,-0.60) {$\mathbf{CL_{5}}$};

    \draw[pipeline]     (-2.25,0.0) -- (-1.50, 0.8);
    \node[label text, anchor=west] at (-2.20, 0.60) {$\mathbf{CL_{2}}$};
    \draw[pipeline]     (-2.25,0.0) -- (-1.50, 0.00);
    \node[label text, anchor=south] at (-1.80,-0.05) {$\mathbf{CL_{4}}$};
    \draw[pipeline]     (-2.25,0.0) -- (-1.50,-0.8);
    \node[label text, anchor=west] at (-2.20,-0.60) {$\mathbf{CL_{6}}$};

    \node[junction] at (-4.50,0.80) {};
    \node[label text, anchor=south east] at (-4.45,0.75) {$\mathrm{N_{3}}$};
    \node[junction] at (-3.00,0.80) {};
    \node[label text, anchor=south east] at (-2.95,0.75) {$\mathrm{C_{1,A}}$};
    \node[junction] at (-1.50,0.80) {};
    \node[label text, anchor=south west] at (-1.55,0.75) {$\mathrm{C_{1,B}}$};
    \node[junction] at ( 0.00,0.80) {};
    \node[label text, anchor=south east] at ( 0.05,0.75) {$\mathrm{N_{4}}$};
    \node[junction] at ( 4.50,0.80) {};
    \node[label text, anchor=south east] at ( 4.55,0.75) {$\mathrm{N_{5}}$};

    \node[junction] at (-4.50,0.00) {};
    \node[label text, anchor=south east] at (-4.45,-0.05) {$\mathrm{N_{6}}$};
    \node[junction] at (-3.00,0.00) {};
    \node[label text, anchor=south east] at (-2.95,-0.05) {$\mathrm{C_{1,C}}$};
    \node[junction] at (-2.25,0.00) {};
    \node[label text, anchor=south] at (-2.25, 0.05) {$\mathrm{C_{1}}$};    
    \node[junction] at (-1.50,0.00) {};
    \node[label text, anchor=south west] at (-1.55,-0.05) {$\mathrm{C_{1,D}}$};
    \node[junction] at ( 0.00,0.00) {};
    \node[label text, anchor=south east] at ( 0.05,-0.05) {$\mathrm{N_{7}}$};
    \node[junction] at ( 4.50,0.00) {};
    \node[label text, anchor=south east] at ( 4.55,-0.05) {$\mathrm{N_{8}}$};

    \node[junction] at (-4.50,-0.80) {};
    \node[label text, anchor=south east] at (-4.45,-0.85) {$\mathrm{N_{9}}$};
    \node[junction] at (-3.00,-0.80) {};
    \node[label text, anchor=south east] at (-2.95,-0.85) {$\mathrm{C_{1,E}}$};
    \node[junction] at (-1.50,-0.80) {};
    \node[label text, anchor=south west] at (-1.55,-0.85) {$\mathrm{C_{1,F}}$};
    \node[junction] at ( 0.00,-0.80) {};
    \node[label text, anchor=south east] at ( 0.05,-0.85) {$\mathrm{N_{10}}$};
    \node[junction] at ( 4.50,-0.80) {};
    \node[label text, anchor=south east] at ( 4.55,-0.85) {$\mathrm{N_{12}}$};

    \node[label text, anchor=west] at ( 0.05, 0.50) {$\mathbf{SP_{1}}$};
    \node[label text, anchor=west] at ( 0.05,-0.30) {$\mathbf{SP_{2}}$};

    \node[junction] (valve) at (0,1.20) {};
    \node[label text, anchor=south east] at (0.05,1.15) {$\mathrm{N_{2}}$};
    \node[label text, anchor=west] at (0.05,1.00) {$\mathbf{CV_{1}}$};

    \node[powerplant] (powerplant) at (0.80,1.40) {};
    \draw[pipe] (valve) -- (powerplant.west);
    \node[label text, anchor=west] at (powerplant.east) {$\mathbf{PP_{1}}$};
  \end{tikzpicture}%
}

\newcommand{\compressorsecondnetworktopology}{%
  \begin{tikzpicture}[
    pipeline/.style={draw=black, line width=0.25pt},
    pipe/.style={draw=gray, densely dashed, line width=0.1pt},
    continuation/.style={pipeline, densely dashed},
    junction/.style={circle, draw=black, fill=green!30, line width=0.25pt, inner sep=1.3pt, outer sep=0pt},
    storage/.style={rectangle, draw=none, fill=black, line width=0.25pt, minimum width=1.5mm, minimum height=1.5mm, inner sep=0pt},
    label text/.style={font=\fontsize{4}{5}\selectfont\bfseries, text=black},
  ]
    \path[use as bounding box] (-5.2,-2.05) rectangle (5.2,2.05);

    \foreach \y in {1.5,0.9,0.3,-0.3,-0.9,-1.5}{%
      \draw[continuation] (-4.5,\y) -- (-3.65,\y);
      \draw[pipeline] (-3.65,\y) -- (-3.00,\y);
    }

    \foreach \y in {0.30,-0.30}{%
      \draw[pipeline] (-1.50,\y) -- (0.00,\y);
    }

    \foreach \y in {0.0,-0.6}{%
      \draw[pipeline] (0.75,\y) -- (3.65,\y);
      \draw[continuation] (3.65,\y) -- (4.50,\y);
    }

    \draw[pipeline]     (-2.25,0.0) -- (-3.00, 1.5);
    \node[label text, anchor=west] at (-2.90, 1.20) {$\mathbf{CL_{1}}$};
    \draw[pipeline]     (-2.25,0.0) -- (-3.00, 0.90);
    \node[label text, anchor=south] at (-2.60, 0.50) {$\mathbf{CL_{2}}$};
    \draw[pipeline]     (-2.25,0.0) -- (-3.00,0.30);
    \node[label text, anchor=west] at (-2.85, 0.25) {$\mathbf{CL_{3}}$};
    \draw[pipeline]     (-2.25,0.0) -- (-3.00,-0.30);
    \node[label text, anchor=west] at (-2.85,-0.30) {$\mathbf{CL_{4}}$};
    \draw[pipeline]     (-2.25,0.0) -- (-3.00,-0.90);
    \node[label text, anchor=south] at (-2.60,-0.95) {$\mathbf{CL_{5}}$};
    \draw[pipeline]     (-2.25,0.0) -- (-3.00,-1.50);
    \node[label text, anchor=west] at (-2.90,-1.25) {$\mathbf{CL_{6}}$};

    \draw[pipeline]     (-2.25,0.0) -- (-1.50, 0.3);
    \node[label text, anchor=west] at (-2.20, 0.25) {$\mathbf{CL_{7}}$};
      \draw[pipeline]     (-2.25,0.0) -- (-1.50,-0.3);
    \node[label text, anchor=west] at (-2.20,-0.30) {$\mathbf{CL_{8}}$};

    \node[junction] at (-4.50,1.50) {};
    \node[label text, anchor=south east] at (-4.45,1.45) {$\mathrm{N_{1}}$};
    \node[junction] at (-4.50,0.90) {};
    \node[label text, anchor=south east] at (-4.45,0.85) {$\mathrm{N_{2}}$};
    \node[junction] at (-4.50,0.30) {};
    \node[label text, anchor=south east] at (-4.45,0.25) {$\mathrm{N_{3}}$};
    \node[junction] at (-4.50,-0.30) {};
    \node[label text, anchor=south east] at (-4.45,-0.35) {$\mathrm{N_{4}}$};
    \node[junction] at (-4.50,-0.90) {};
    \node[label text, anchor=south east] at (-4.45,-0.95) {$\mathrm{N_{5}}$};
    \node[junction] at (-4.50,-1.50) {};
    \node[label text, anchor=south east] at (-4.45,-1.55) {$\mathrm{N_{6}}$};

    \node[junction] at (-3.00,1.50) {};
    \node[label text, anchor=south east] at (-2.95,1.45) {$\mathrm{C_{1,A}}$};
    \node[junction] at (-3.00,0.90) {};
    \node[label text, anchor=south east] at (-2.95,0.85) {$\mathrm{C_{1,B}}$};
    \node[junction] at (-3.00,0.30) {};
    \node[label text, anchor=south east] at (-2.95,0.25) {$\mathrm{C_{1,C}}$};
    \node[junction] at (-3.00,-0.30) {};
    \node[label text, anchor=south east] at (-2.95,-0.35) {$\mathrm{C_{1,D}}$};
    \node[junction] at (-3.00,-0.90) {};
    \node[label text, anchor=south east] at (-2.95,-0.95) {$\mathrm{C_{1,E}}$};
    \node[junction] at (-3.00,-1.50) {};
    \node[label text, anchor=south east] at (-2.95,-1.55) {$\mathrm{C_{1,F}}$};

    \node[junction] at (-1.50,0.30) {};
    \node[label text, anchor=south west] at (-1.55,0.25) {$\mathrm{C_{1,G}}$};
    \node[junction] at (-1.50,-0.30) {};
    \node[label text, anchor=south west] at (-1.55,-0.35) {$\mathrm{C_{1,H}}$};

    \draw[pipeline]     (0.75, 0.00) -- (0.00,-0.30);
    \draw[pipeline]     (0.75,-0.60) -- (0.00,-0.30);

    \node[junction](storageconnection) at ( 0.00,0.30) {};
    \node[label text, anchor=south east] at ( 0.05,0.25) {$\mathrm{N_{7}}$};
    \node[junction] at ( 0.00,-0.30) {};
    \node[label text, anchor=south east] at ( 0.05,-0.35) {$\mathrm{N_{8}}$};

    \node[junction] at ( 4.50,0.00) {};
    \node[label text, anchor=south east] at ( 4.50, 0.00) {$\mathrm{N_{9}}$};
    \node[junction] at ( 4.50,-0.60) {};
    \node[label text, anchor=south east] at ( 4.50,-0.65) {$\mathrm{N_{10}}$};

    \node[junction] at (-2.25,0.00) {};
    \node[label text, anchor=south] at (-2.20, 0.05) {$\mathrm{C_{1}}$};

    \node[storage] (storage) at (0.80,0.80) {};
    \draw[pipe] (storageconnection) -- (storage.west);
    \node[label text, anchor=west] at (storage.east) {$\mathbf{ST_{1}}$};
  \end{tikzpicture}%
}

\setlength{\fboxsep}{0pt}
\setlength{\fboxrule}{\compressorborderwidth}

\sbox{\compressorstationimage}{%
  \includegraphics[
    width=\dimexpr\compressorleftpanelwidth-2\fboxrule\relax
  ]{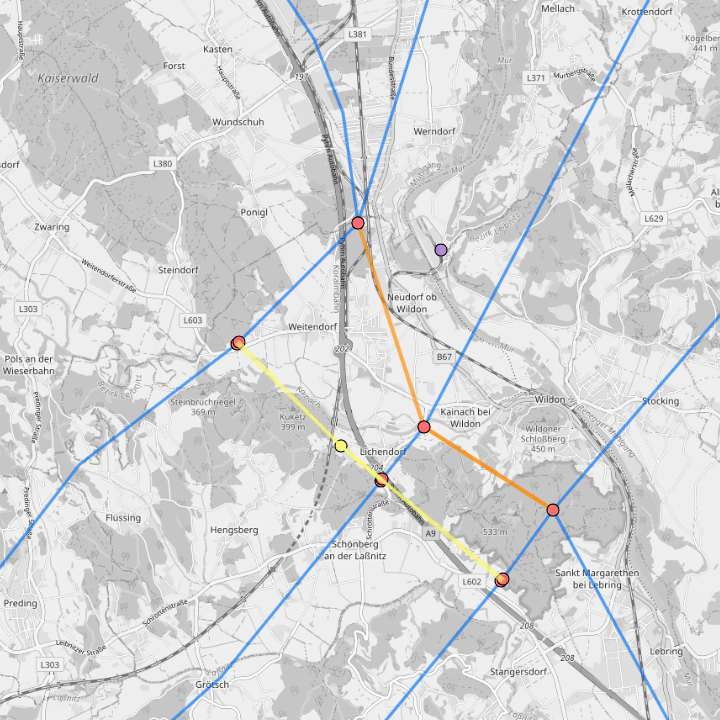}%
}

\sbox{\compressorsecondstationimage}{%
  \includegraphics[
    width=\dimexpr\compressorleftpanelwidth-2\fboxrule\relax
  ]{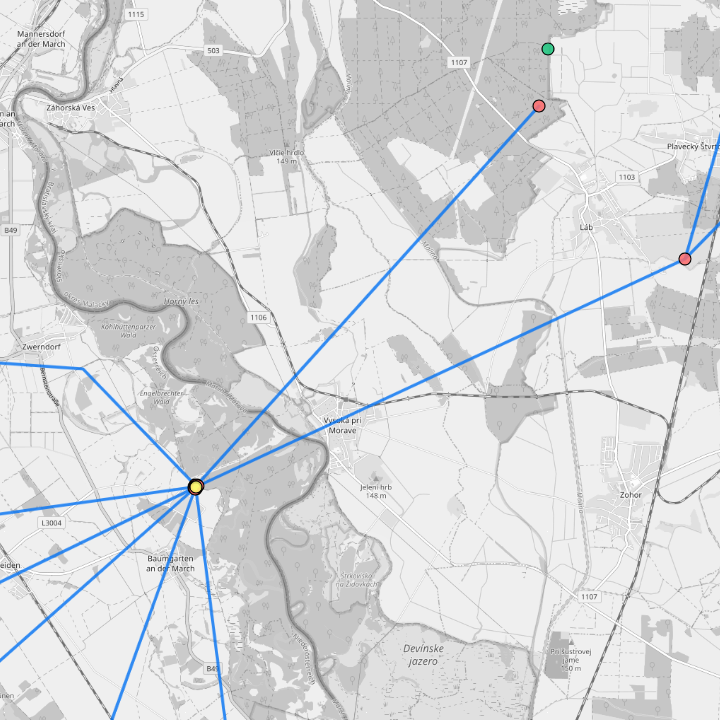}%
}

\ifdefined\topologystandalone
\noindent\begin{minipage}{\textwidth}
\else
\begin{figure}[!t]
\fi
\centering

\begin{minipage}[t]{\compressorleftpanelwidth}
  \centering
  \compressorpaneltitle{\compressorleftpaneltitle}
  \compressorimagewithlegend{\compressorsecondstationimage}
\end{minipage}%
\hfill
\begin{minipage}[t]{\compressorrightpanelwidth}
  \centering
  \compressorpaneltitle{\compressorrightpaneltitle}
    \resizebox{
      \dimexpr\linewidth-2\fboxrule\relax
    }{
      \dimexpr\ht\compressorsecondstationimage+\dp\compressorsecondstationimage\relax
    }{\compressorsecondnetworktopology}%
\end{minipage}

\par\vspace{\compressorrowgap}

\begin{minipage}[t]{\compressorleftpanelwidth}
  \centering
  \compressorimagewithsecondlegend{\compressorstationimage}
\end{minipage}%
\hfill
\begin{minipage}[t]{\compressorrightpanelwidth}
  \centering
  \resizebox{
    \dimexpr\linewidth-2\fboxrule\relax
  }{
    \dimexpr\ht\compressorstationimage+\dp\compressorstationimage\relax
  }{\compressornetworktopology}%
\end{minipage}

\ifdefined\topologystandalone
\end{minipage}
\else
\caption{Georeferenced network topology (left) and corresponding network graph (right).}
\label{fig:compressor_station}

\end{figure}
\fi

\endgroup

\subsubsection*{Compressor stations}
Data for compressor stations (i.e., location and technical attributes) are obtained through an internet survey. Compressor stations are gas transmission hubs that may connect multiple pipelines, involve complex internal pipeline routing, and may house multiple compressors, including backup compressors. Information on internal station design, and specifically pipeline routing, is typically not publicly available. Because of this information gap, we assume that pipelines topologically associated with a compressor station are internally connected and define three station types: node, line, and loop compressor stations.
Depending on these types, compressor stations are mapped to their corresponding positions in the network. 
Node-type compressor stations are mapped to the closest network node and replace it. Each pipeline arc connected to that node receives an individual end node, referred to as a compressor node, which is connected to the compressor station via a compressor line, i.e., a zero-length pipe that does not induce any pressure loss~\cite{GasLib2017}.
Line-type compressor stations are projected onto the nearest point of the closest pipeline arc, where the arc is split and two new compressor nodes are introduced at its ends. The resulting arcs are then connected to the compressor station via compressor lines.
Finally, loop-type compressor stations follow the same principle as line-type stations but are mapped to multiple parallel pipeline loops.
Where available, the surveyed maximum operating pressure of a compressor station is assigned as the upper operating pressure limit of all directly connected pipeline arcs of size categories M and L that lack a pressure value from the matched pipeline data sources.

\subsubsection*{Short pipes and control valves}
Similar to compressor lines, short pipes represent zero-length pipes that do not induce any pressure loss~\cite{GasLib2017}. Short pipes are used to connect nodes of looped pipelines to enable gas flow between loops. Control valves are active elements for pressure reduction and are used to connect pipelines operating at different pressure levels.

\subsubsection*{Other gas infrastructure}
Other gas infrastructure, including gas production sites, gas storage sites, gas-fired power plants, and LNG terminals, is connected to the nearest network node based on great-circle distance. The resulting link represents a virtual connection between the infrastructure element and the network node.\\

Figure~\ref{fig:compressor_station} illustrates network topology components in the OpenGasGrid dataset using two excerpts of the Austrian network. The left panel shows the georeferenced network topology, while the right panel shows the corresponding network graph.
The top example shows a node-type compressor station (CS) connecting eight pipelines via compressor lines (CL), as well as a gas storage site (ST) connected to the network via its virtual connection. The bottom example comprises a triple-loop pipeline in the west--east direction and two single pipelines in the north--south direction. The loop-type compressor station is connected to each of the west--east pipeline loops, with the internal pipeline routing represented by compressor lines. At the junctions between the north--south and looped pipelines, two short pipes (SP) are assumed to connect the loops, while a control valve (CV) connects the northern pipeline due to its lower operating pressure. Finally, the gas-fired power plant (PP) and its virtual connection to the network are shown.

\subsection*{Approximation of missing data}
\label{sec:Approximation}
After automated data assignment, length information is available for all pipeline arcs, while diameters, upper operating pressure limits, and lower operating pressure limits are available for \num{4274} (\qty{38.6}{\percent}), \num{1636} (\qty{14.8}{\percent}), and \num{53} (\qty{0.5}{\percent}) of all \num{11059} arcs, respectively. To make the dataset applicable to gas flow modeling in ESOMs (see~\hyperref[sec:Usage]{Usage Notes}), missing diameters and operating pressure limits are approximated. Specifically, diameters are approximated using a machine-learning (ML) model based on an ExtraTrees classifier with feature engineering, which is evaluated against statistical estimators, while missing operating pressure limits are approximated through rule-based assignment using country-specific pressure limits. The following subsections describe both approaches and their evaluation.

\subsubsection*{Pipeline diameter}
Missing pipeline diameters are approximated using statistical estimators and ML models, which are compared to identify the most suitable approach. The statistical estimators comprise the global mean and median, as well as the mean and median within each pipeline size category (S, M, and L). The global median is the predominant estimator used in IGGIELGN~\cite{IGGIELGN}, accounting for over \qty{99}{\percent} of its approximated diameters. Since IGGIELGN does not include pipeline size categories, the size-specific estimators cannot be applied to it. The ML models in the baseline comparison, implemented using scikit-learn~\cite{scikit-learn}, include Random Forest, Gradient Boosting, Ridge Regression, XGBoost, LightGBM, and ExtraTrees. ExtraTrees achieved the best performance and was therefore selected.

Since pipelines are commercially available in discrete nominal diameters, ExtraTrees is implemented as a classifier that predicts nominal diameters from DN\num{100} to DN\num{1200} in increments of \num{50}, as well as DN\num{1400}. Moreover, since the pipeline size category is available for all arcs and strongly correlated with the nominal diameter, predictions are restricted to the diameter range of each arc's size category.

All methods are evaluated using ten-fold cross-validation, in which each fold uses \qty{90}{\percent} of the arcs with known diameters for training and the remaining \qty{10}{\percent} for testing, such that every arc with known diameter is tested exactly once. Folds are stratified by nominal diameter class to account for class imbalance, which also preserves the distribution of size categories. The ExtraTrees classifier uses fixed hyperparameters: \num{1000} trees, a random subset of $\sqrt{p}$ of the $p$ features considered at each split, and a minimum of one sample per leaf.

The ExtraTrees classifier is trained once with base features only and once with base and engineered features. Base features, listed in Table~\ref{tab:base_features}, comprise only attributes directly available for all arcs. Engineered features describe arc geometry and location, network connectivity and centrality, spatial context at the country and NUTS-3 levels, and characteristics of neighboring, parallel, and sequentially connected arcs. For these feature groups, additional diameter statistics, such as local means, medians, and standard deviations, are derived from arcs with known diameters. All diameter-based features are calculated using training data only to prevent information leakage. The network-based features are derived from the complete network topology, including arcs with missing diameters. As discussed below, arcs with known diameters are mostly connected to further arcs with known diameters, whereas many arcs with missing diameters are not. To account for this, the model with feature engineering is trained on all training arcs and on an additional copy of them in which the diameter information of neighboring arcs is removed. The impact of missing neighboring diameter information on prediction quality is assessed in a sensitivity analysis below.

Table~\ref{tab:perf_metrics} shows the performance of all methods on the test arcs, assessed using the mean absolute error (MAE), mean absolute percentage error (MAPE), coefficient of determination ($\mathrm{R}^2$), and, for the classifiers, accuracy. All metrics are reported as mean $\pm$ standard deviation across the ten folds.
Incorporating pipeline size categories reduces the MAE from \qty[parse-numbers = false]{296.08\pm0.82}{\milli\metre} using the global median to \qty[parse-numbers = false]{104.89\pm0.48}{\milli\metre} using the median per size category.
The ExtraTrees classifier with base features only does not improve on this estimator, whereas feature engineering substantially improves performance: the model with feature engineering achieves an MAE of \qty[parse-numbers = false]{36.40\pm4.50}{\milli\metre}, a MAPE of \qty[parse-numbers = false]{10.21\pm1.65}{\percent}, and an $\mathrm{R}^2$ of \qty[parse-numbers = false]{0.93\pm0.01}{}. Figure~\ref{fig:cl_mosaic} provides a more detailed assessment of this model, showing the agreement between true and predicted nominal diameters and the MAE, MAPE, $\mathrm{R}^2$, and accuracy for each pipeline size category across the ten folds. The model achieves accuracies above \qty{70}{\percent} for every size category, with an overall accuracy of \qty[parse-numbers = false]{78.40\pm1.61}{\percent}.

\begin{table}[!t]
\centering
\footnotesize
\renewcommand{\arraystretch}{1.15}
\caption{Base features for machine learning model training.}
\begin{tabular}{ll}
\hline
\textbf{Feature} & \textbf{Description} \\
\hline
length          & Geodesic length of pipeline arc (\unit{\kilo\meter}). \\
size\_category  & One-hot-encoded size category (i.e., $\mathrm{S}\rightarrow 1$ or $\mathrm{M}\rightarrow 1$ or $\mathrm{L}\rightarrow 1$). \\
country\_start  & Label-encoded country code at pipeline start. \\
country\_end    & Label-encoded country code at pipeline end. \\
                & (Pipelines without a formal country code (e.g., in the North Sea) are assigned a stylized region code.)\\
\hline
\end{tabular}
\label{tab:base_features}
\end{table}

\newcommand{\PerfModelName}{%
  \edef\PerfMethodExpanded{\Method}%
  \def\PerfResult{\PerfMethodExpanded}%
  \ifdefstring{\PerfMethodExpanded}{Mean Global}{\def\PerfResult{Global mean}}{}%
  \ifdefstring{\PerfMethodExpanded}{Median Global}{\def\PerfResult{Global median}}{}%
  \ifdefstring{\PerfMethodExpanded}{Mean Per Size Class}{\def\PerfResult{Mean per size category}}{}%
  \ifdefstring{\PerfMethodExpanded}{Median Per Size Class}{\def\PerfResult{Median per size category}}{}%
  \ifdefstring{\PerfMethodExpanded}{ExtraTrees Classifier No FE}{\def\PerfResult{ExtraTrees classifier}}{}%
  \ifdefstring{\PerfMethodExpanded}{ExtraTrees Classifier + FE}{\def\PerfResult{\textbf{ExtraTrees classifier with feature engineering}}}{}%
  \PerfResult
}

\newcommand{\PerfAlignedPair}[3]{%
  \makebox[3em][r]{\num[#1]{#2}}\,\ensuremath{\pm}\,\num[#1]{#3}%
}
\newcommand{\PerfAccuracyValue}{%
  \PerfAlignedPair{round-mode=places,round-precision=2}{\AccuracyMean}{\AccuracyStd}%
}

\newcommand{\PerfAccuracy}{%
  \edef\PerfMethodExpanded{\Method}%
  \ifdefstring{\PerfMethodExpanded}{ExtraTrees Classifier No FE}
    {\PerfAccuracyValue}
    {%
      \ifdefstring{\PerfMethodExpanded}{ExtraTrees Classifier + FE}
        {\PerfAccuracyValue}
        {--}%
    }%
}

\newcommand{\PerfTableRow}{%
  \PerfModelName
  & \PerfAlignedPair{round-mode=places,round-precision=2}{\MAEMean}{\MAEStd}
  & \PerfAlignedPair{round-mode=places,round-precision=2}{\MAPEMean}{\MAPEStd}
  & \PerfAlignedPair{round-mode=places,round-precision=2,scientific-notation=fixed,round-zero-positive=false}{\RtwoMean}{\RtwoStd}
  & \PerfAccuracy
}
\newcommand{\PerfTableFilter}[2]{%
  \ifcsvstrcmp{\SplitMode}{Stratified K-Fold}{%
    \ifcsvnotstrcmp{\Method}{Lasso CV Basic}{#1}{#2}%
  }{#2}%
}
\begin{table}[!t]
\centering
\footnotesize
\renewcommand{\arraystretch}{1.15}
\caption{Cross-validation results for diameter approximation (mean $\pm$ standard deviation over ten folds).}
\label{tab:perf_metrics}

\begin{tabular}{lcccc}
\hline
\textbf{Model} & \textbf{MAE (\qty{}{mm})} & \textbf{MAPE (\qty{}{\percent})} & \textbf{R\textsuperscript{2}} & \textbf{Accuracy (\qty{}{\percent})} \\
\hline

\begin{filecontents*}{data/method_comparison.csv}
Split_Mode,Method,N_splits,MAE_mm_mean,MAE_mm_std,MAE_mm_min,MAE_mm_max,MAPE_percent_mean,MAPE_percent_std,MAPE_percent_min,MAPE_percent_max,R2_mean,R2_std,R2_min,R2_max,Accuracy_percent_mean,Accuracy_percent_std,Accuracy_percent_min,Accuracy_percent_max
Stratified K-Fold,Mean Global,10,297.086,0.65529,295.98,298.4,73.672,0.611316,72.75,74.21,-1e-05,3.2e-05,-0.0001,-0.0,,,,
Stratified K-Fold,Median Global,10,296.081,0.815904,294.51,297.78,64.341,0.48301,63.61,64.84,-0.0605,0.00229,-0.0632,-0.057,,,,
Stratified K-Fold,Mean Per Size Class,10,109.809,0.420514,109.23,110.53,26.725,0.297667,26.28,27.0,0.85877,0.000696,0.8579,0.8598,,,,
Stratified K-Fold,Median Per Size Class,10,104.891,0.478201,104.22,105.85,27.767,0.342087,27.24,28.1,0.8456,0.000833,0.8443,0.8468,,,,
Stratified K-Fold,ExtraTrees Classifier No FE,10,117.748,6.535958,106.19,126.29,28.954,1.38141,27.16,31.03,0.76772,0.016494,0.7522,0.8001,34.886,3.425915,29.21,40.65
Stratified K-Fold,ExtraTrees Classifier + FE,10,36.396,4.50083,29.98,45.43,10.214,1.649809,8.61,14.51,0.92963,0.013252,0.9025,0.9485,78.404,1.611253,75.41,80.8
\end{filecontents*}
\csvreader[
  head to column names,
  filter test=\PerfTableFilter,
  late after line=\\
]{data/method_comparison.csv}{%
  Split_Mode=\SplitMode,
  Method=\Method,
  MAE_mm_mean=\MAEMean,
  MAE_mm_std=\MAEStd,
  MAPE_percent_mean=\MAPEMean,
  MAPE_percent_std=\MAPEStd,
  R2_mean=\RtwoMean,
  R2_std=\RtwoStd,
  Accuracy_percent_mean=\AccuracyMean,
  Accuracy_percent_std=\AccuracyStd
}{\PerfTableRow}

%

\hline
\end{tabular}
\end{table}


\begingroup
\providecommand{\datafileCLMosaic}
{data/cl_true_vs_predicted_density.csv}
\providecommand{\boxdatafileCLMosaic}
{data/cl_mae_mape_accuracy_per_size.csv}

\pgfplotstableread[col sep=comma]{\datafileCLMosaic}\datatableCLMosaic
\pgfplotstablegetelem{0}{plot_mae_mm}\of{\datatableCLMosaic}\let\MAECLMosaic\pgfplotsretval
\pgfplotstablegetelem{0}{plot_mape_percent}\of{\datatableCLMosaic}\let\MAPECLMosaic\pgfplotsretval
\pgfplotstablegetelem{0}{plot_r2_density}\of{\datatableCLMosaic}\let\RsqCLMosaic\pgfplotsretval
\pgfplotstablegetelem{0}{plot_accuracy_percent}\of{\datatableCLMosaic}\let\AccCLMosaic\pgfplotsretval
\providecommand{\statsfileCLMosaic}{data/method_comparison.csv}
\newcommand{\CLMosaicStatsFilter}[2]{\ifcsvstrcmp{\CLMosaicSplitMode}{Stratified K-Fold}{\ifcsvstrcmp{\CLMosaicMethod}{ExtraTrees Classifier + FE}{#1}{#2}}{#2}}
\newcommand{\MAECLMosaicStd}{}
\newcommand{\MAPECLMosaicStd}{}
\newcommand{\RsqCLMosaicStd}{}
\newcommand{\AccCLMosaicStd}{}
\csvreader[
  head to column names,
  filter test=\CLMosaicStatsFilter
]{\statsfileCLMosaic}{%
  Split_Mode=\CLMosaicSplitMode, Method=\CLMosaicMethod,
  MAE_mm_std=\CLMosaicMAEStd, MAPE_percent_std=\CLMosaicMAPEStd,
  R2_std=\CLMosaicRtwoStd, Accuracy_percent_std=\CLMosaicAccuracyStd
}{\xdef\MAECLMosaicStd{\CLMosaicMAEStd}\xdef\MAPECLMosaicStd{\CLMosaicMAPEStd}\xdef\RsqCLMosaicStd{\CLMosaicRtwoStd}\xdef\AccCLMosaicStd{\CLMosaicAccuracyStd}}

\providecolor{colAllCLMosaic}{RGB}{204, 122, 0}
\providecolor{colSCLMosaic}{RGB}{0, 0, 204}
\providecolor{colMCLMosaic}{RGB}{0, 0, 204}
\providecolor{colLCLMosaic}{RGB}{0, 0, 204}

\newcommand{\MAEAllCLMosaic}{}\newcommand{\MAESCLMosaic}{}\newcommand{\MAEMCLMosaic}{}\newcommand{\MAELCLMosaic}{}
\newcommand{\MAPEAllCLMosaic}{}\newcommand{\MAPESCLMosaic}{}\newcommand{\MAPEMCLMosaic}{}\newcommand{\MAPELCLMosaic}{}
\newcommand{\ACCAllCLMosaic}{}\newcommand{\ACCSCLMosaic}{}\newcommand{\ACCMCLMosaic}{}\newcommand{\ACCLCLMosaic}{}
\newcommand{\RIIAllCLMosaic}
{}\newcommand{\RIISCLMosaic}
{}\newcommand{\RIIMCLMosaic}
{}\newcommand{\RIILCLMosaic}{}
\newcommand{\addcoordCLMosaic}[2]{\expandafter\xdef\csname #1\endcsname{\csname #1\endcsname (0,#2)}}

\csvreader[head to column names, head to column names prefix=CSV]{\boxdatafileCLMosaic}{}{%
  \ifthenelse{\equal{\CSVmetric}{MAE_mm}}{%
    \ifthenelse{\equal{\CSVgroup}{All}}{\addcoordCLMosaic{MAEAllCLMosaic}{\CSVvalue}}{}%
    \ifthenelse{\equal{\CSVgroup}{Size S}}{\addcoordCLMosaic{MAESCLMosaic}{\CSVvalue}}{}%
    \ifthenelse{\equal{\CSVgroup}{Size M}}{\addcoordCLMosaic{MAEMCLMosaic}{\CSVvalue}}{}%
    \ifthenelse{\equal{\CSVgroup}{Size L}}{\addcoordCLMosaic{MAELCLMosaic}{\CSVvalue}}{}%
  }{}%
  \ifthenelse{\equal{\CSVmetric}{MAPE_percent}}{%
    \ifthenelse{\equal{\CSVgroup}{All}}{\addcoordCLMosaic{MAPEAllCLMosaic}{\CSVvalue}}{}%
    \ifthenelse{\equal{\CSVgroup}{Size S}}{\addcoordCLMosaic{MAPESCLMosaic}{\CSVvalue}}{}%
    \ifthenelse{\equal{\CSVgroup}{Size M}}{\addcoordCLMosaic{MAPEMCLMosaic}{\CSVvalue}}{}%
    \ifthenelse{\equal{\CSVgroup}{Size L}}{\addcoordCLMosaic{MAPELCLMosaic}{\CSVvalue}}{}%
  }{}%
  \ifthenelse{\equal{\CSVmetric}
  {R2_score}}{%
    \ifthenelse{\equal{\CSVgroup}{All}}{\addcoordCLMosaic{RIIAllCLMosaic}{\CSVvalue}}{}%
    \ifthenelse{\equal{\CSVgroup}{Size S}}{\addcoordCLMosaic{RIISCLMosaic}{\CSVvalue}}{}%
    \ifthenelse{\equal{\CSVgroup}{Size M}}{\addcoordCLMosaic{RIIMCLMosaic}{\CSVvalue}}{}%
    \ifthenelse{\equal{\CSVgroup}{Size L}}{\addcoordCLMosaic{RIILCLMosaic}{\CSVvalue}}{}%
  }{}%
  \ifthenelse{\equal{\CSVmetric}{Accuracy_percent}}{%
    \ifthenelse{\equal{\CSVgroup}{All}}{\addcoordCLMosaic{ACCAllCLMosaic}{\CSVvalue}}{}%
    \ifthenelse{\equal{\CSVgroup}{Size S}}{\addcoordCLMosaic{ACCSCLMosaic}{\CSVvalue}}{}%
    \ifthenelse{\equal{\CSVgroup}{Size M}}{\addcoordCLMosaic{ACCMCLMosaic}{\CSVvalue}}{}%
    \ifthenelse{\equal{\CSVgroup}{Size L}}{\addcoordCLMosaic{ACCLCLMosaic}{\CSVvalue}}{}%
  }{}%
}

\pgfplotsset{
  colormap={viridisCLMosaic}{
    rgb255=(255,255,255)
    rgb255=(220,254,84)
    rgb255=(109,205,89)
    rgb255=(53,183,121)
    rgb255=(31,158,137)
    rgb255=(38,130,142)
    rgb255=(49,104,142)
    rgb255=(62,73,137)
    rgb255=(72,40,120)
    rgb255=(68,1,84)
  },
  cl mosaic box axis/.style={
    width=4cm,
    height=4.4cm,
    xmin=0.5,xmax=4.5,
    xtick={1,2,3,4},
    xticklabels={S, M, L, All},
    ymajorgrids=false,
    grid style={dashed,gray!25},
    axis lines*=box,
    xtick pos=both,
    ytick pos=both,
    tick align=outside,
    tick style={black},
    major tick length=3pt,
    axis line style={black},
    tick label style={font=\scriptsize},
    label style={font=\scriptsize},
    title style={font=\scriptsize,yshift=-2mm},
    boxplot/draw direction=y,
    every axis plot/.append style={
      boxplot,
      thick,
      mark=o,
      mark options={draw=black,fill=white,scale=0.8},
      boxplot/box extend=0.75,
      draw=black,
    }
  },
  box all cl mosaic/.style={fill=colAllCLMosaic!30,draw=colAllCLMosaic!70!black},
  box s cl mosaic/.style={fill=colSCLMosaic!30,draw=colSCLMosaic!70!black},
  box m cl mosaic/.style={fill=colMCLMosaic!30,draw=colMCLMosaic!75!black},
  box l cl mosaic/.style={fill=colLCLMosaic!30,draw=colLCLMosaic!75!black},
}

\ifdefined\clmosaicstandalone
\noindent\begin{minipage}{\textwidth}
\else
\begin{figure}[!t]
\fi
\centering
\begin{minipage}[t]{0.48\textwidth}
\centering
\vspace{0pt}
\begin{tikzpicture}[baseline=(clmosaicparity.north)]
\begin{axis}[
    name=clmosaicparity,
    width=\linewidth*0.95,
    height=\linewidth*0.95,
    axis on top,
    xmin=0, xmax=1500,
    ymin=0, ymax=1500,
    axis equal image,
    grid=none,
    tick align=outside,
    major tick length=3pt,
    tick label style={font=\scriptsize},
    label style={font=\scriptsize},
    xlabel={True nominal diameter},
    ylabel={Predicted nominal diameter},
    enlargelimits=false,
    colorbar,
    colormap name=viridisCLMosaic,
    point meta min=0,
    point meta max=300,
    colorbar style={ylabel={}, ytick={0,50,100,150,200,250,300}},
]
\draw[gray!50, densely dashed] (axis cs:0,0) rectangle (axis cs:550,550);
\node[anchor=west, black, fill=white, fill opacity=0.85, text opacity=1, inner sep=2pt, font=\scriptsize]
  at (axis cs:205,40) {Size S};
\draw[gray!50, densely dashed] (axis cs:600,600) rectangle (axis cs:850,850);
\node[anchor=west, black, fill=white, fill opacity=0.85, text opacity=1, inner sep=2pt, font=\scriptsize]
  at (axis cs:625,550) {Size M};
\draw[gray!50, densely dashed] (axis cs:900,900) rectangle (axis cs:1500,1500);
\node[anchor=west, black, fill=white, fill opacity=0.85, text opacity=1, inner sep=2pt, font=\scriptsize]
  at (axis cs:1100,850) {Size L};
\addplot[
    scatter,
    only marks,
    scatter src=explicit,
    mark=*,
    mark size=1.75pt,
    draw=none,
    fill opacity=1,
] table[x=true_diameter, y=predicted_diameter, meta=local_point_density] {\datatableCLMosaic};
\addplot[black, densely dashed, domain=0:1500, samples=2] {x};
\node[
    anchor=north west,
    fill=white,
    draw=none,
    rounded corners=1pt,
    fill opacity=0.9,
    text opacity=1,
    inner sep=4pt,
    font=\scriptsize,
] at (axis cs:10,1470)
{$
\begin{array}{@{}l@{\hspace{2pt}}c@{\hspace{2pt}}l@{}}
\mathrm{MAE}        &=& \makebox[3em][r]{\pgfmathprintnumber[fixed,precision=2]{\MAECLMosaic}}\,\pm\,\pgfmathprintnumber[fixed,precision=2]{\MAECLMosaicStd}\,\mathrm{mm}\\
\mathrm{MAPE}       &=& \makebox[3em][r]{\pgfmathprintnumber[fixed,precision=2]{\MAPECLMosaic}}\,\pm\,\pgfmathprintnumber[fixed,precision=2]{\MAPECLMosaicStd}\,\mathrm{\%}\\
\text{R\textsuperscript{2}} &=& \makebox[3em][r]{\pgfmathprintnumber[fixed,precision=2]{\RsqCLMosaic}}\,\pm\,\pgfmathprintnumber[fixed,precision=2]{\RsqCLMosaicStd}\\
\mathrm{Accuracy}   &=& \makebox[3em][r]{\pgfmathprintnumber[fixed,precision=2]{\AccCLMosaic}}\,\pm\,\pgfmathprintnumber[fixed,precision=2]{\AccCLMosaicStd}\,\mathrm{\%}\\
\end{array}
$};
\end{axis}
\end{tikzpicture}
\end{minipage}\hfill
\begin{minipage}[t]{0.52\textwidth}
\centering
\vspace{0pt}
\begin{tikzpicture}[baseline=(group c1r1.north)]
\begin{groupplot}[
  group style={group size=2 by 2, horizontal sep=1cm, vertical sep=0.8cm},
  cl mosaic box axis
]
\nextgroupplot[title={MAE (\qty{}{mm})}, title style={at={(0.5,0.87)}, anchor=south, inner sep=0pt}, ylabel={}, ymin=0, ymax=100, ytick={0,20,40,60,80,100}]
\addplot+[box s cl mosaic,   boxplot={draw position=1}, mark=x, mark options={draw=black,fill=white,scale=1.2}] coordinates {\MAESCLMosaic};
\addplot+[box m cl mosaic,   boxplot={draw position=2}, mark=x, mark options={draw=black,fill=white,scale=1.2}] coordinates {\MAEMCLMosaic};
\addplot+[box l cl mosaic,   boxplot={draw position=3}, mark=x, mark options={draw=black,fill=white,scale=1.2}] coordinates {\MAELCLMosaic};
\addplot+[box all cl mosaic, boxplot={draw position=4}, mark=x, mark options={draw=black,fill=white,scale=1.2}] coordinates {\MAEAllCLMosaic};
\nextgroupplot[title={MAPE (\qty{}{\percent})}, title style={at={(0.5,0.87)}, anchor=south, inner sep=0pt}, ylabel={}, ymin=0, ymax=25, ytick={0,5,10,15,20,25}]
\addplot+[box s cl mosaic,   boxplot={draw position=1}, mark=x, mark options={draw=black,fill=white,scale=1.2}] coordinates {\MAPESCLMosaic};
\addplot+[box m cl mosaic,   boxplot={draw position=2}, mark=x, mark options={draw=black,fill=white,scale=1.2}] coordinates {\MAPEMCLMosaic};
\addplot+[box l cl mosaic,   boxplot={draw position=3}, mark=x, mark options={draw=black,fill=white,scale=1.2}] coordinates {\MAPELCLMosaic};
\addplot+[box all cl mosaic, boxplot={draw position=4}, mark=x, mark options={draw=black,fill=white,scale=1.2}] coordinates {\MAPEAllCLMosaic};
\nextgroupplot[title={R\textsuperscript{2}}, title style={at={(0.5,0.87)}, anchor=south, inner sep=0pt}, ylabel={}, xlabel={}, ymin=0, ymax=1, ytick={0,0.2,0.4,0.6,0.8,1.0}]
\addplot+[box s cl mosaic, boxplot={draw position=1}, mark=x, mark options={draw=black,fill=white,scale=1.2}] coordinates {\RIISCLMosaic};
\addplot+[box m cl mosaic, boxplot={draw position=2}, mark=x, mark options={draw=black,fill=white,scale=1.2}] coordinates {\RIIMCLMosaic};
\addplot+[box l cl mosaic, boxplot={draw position=3}, mark=x, mark options={draw=black,fill=white,scale=1.2}] coordinates {\RIILCLMosaic};
\addplot+[box all cl mosaic, boxplot={draw position=4}, mark=x, mark options={draw=black,fill=white,scale=1.2}] coordinates {\RIIAllCLMosaic};
\nextgroupplot[title={Accuracy (\qty{}{\percent})}, title style={at={(0.5,0.87)}, anchor=south, inner sep=0pt}, ylabel={}, xlabel={}, ymin=50, ymax=100, ytick={50,60,70,80,90,100}]
\addplot+[box s cl mosaic,   boxplot={draw position=1}, mark=x, mark options={draw=black,fill=white,scale=1.2}] coordinates {\ACCSCLMosaic};
\addplot+[box m cl mosaic,   boxplot={draw position=2}, mark=x, mark options={draw=black,fill=white,scale=1.2}] coordinates {\ACCMCLMosaic};
\addplot+[box l cl mosaic,   boxplot={draw position=3}, mark=x, mark options={draw=black,fill=white,scale=1.2}] coordinates {\ACCLCLMosaic};
\addplot+[box all cl mosaic, boxplot={draw position=4}, mark=x, mark options={draw=black,fill=white,scale=1.2}] coordinates {\ACCAllCLMosaic};
\end{groupplot}
\end{tikzpicture}
\end{minipage}
\ifdefined\clmosaicstandalone
\end{minipage}
\else
\caption{Cross-validation results of the ExtraTrees classifier with feature engineering over ten folds: agreement of true and predicted nominal diameters (left) and performance by pipeline size category (right).}
\label{fig:cl_mosaic}
\end{figure}
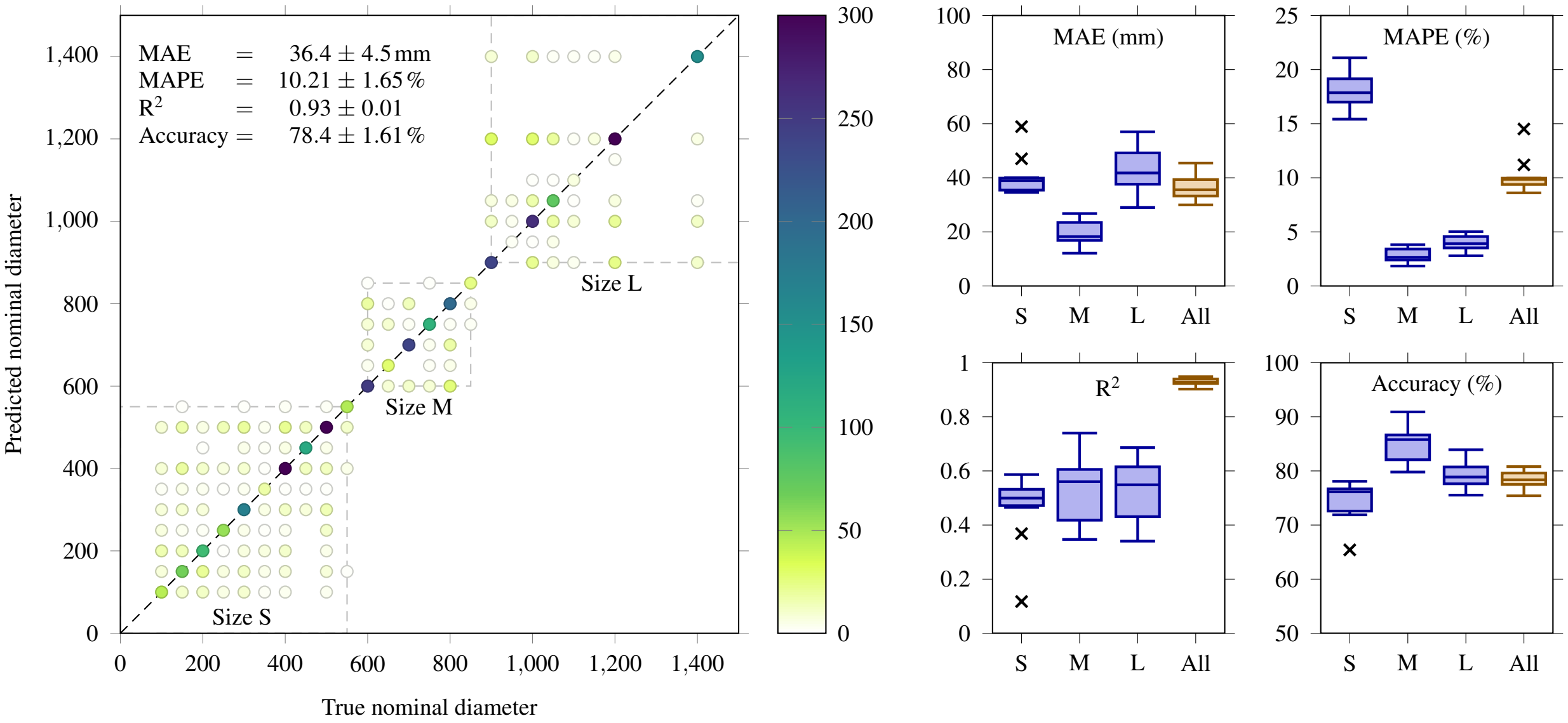
\fi
\endgroup
\newcommand{\DiamInfoRow}{%
  \InformationLevel\ -- \InfoDescription
  & $\num[round-mode=places,round-precision=2]{\MAEMean} \pm \num[round-mode=places,round-precision=2]{\MAEStd}$
  & $\num[round-mode=places,round-precision=2]{\MAPEMean} \pm \num[round-mode=places,round-precision=2]{\MAPEStd}$
  & $\num[round-mode=places,round-precision=2]{\RTwoMean} \pm \num[round-mode=places,round-precision=2]{\RTwoStd}$
  & $\num[round-mode=places,round-precision=2]{\AccuracyMean} \pm \num[round-mode=places,round-precision=2]{\AccuracyStd}$%
}
\newcommand{\DiamInfoLevelFilter}[2]{%
  \ifcsvnotstrcmp{\InformationLevel}{weighted}{#1}{#2}%
}
\begin{table}[ht]
\centering
\footnotesize
\renewcommand{\arraystretch}{1.15}
\caption{Cross-validation results for diameter approximation for the ExtraTrees classifier with feature engineering by information level (mean $\pm$ standard deviation over ten folds).}
\label{tab:information_levels}
\begin{tabular}{>{\raggedright\arraybackslash}p{5cm}cccc}
\hline
\textbf{Information level} & \textbf{MAE (mm)} & \textbf{MAPE (\%)} & \textbf{R\textsuperscript{2}} & \textbf{Accuracy (\%)} \\
\hline
\begin{filecontents*}{data/cl_information_levels.csv}
Information_Level,Description,Approximated_Elements,Approximated_Share_percent,MAE_mm_mean,MAE_mm_std,MAPE_percent_mean,MAPE_percent_std,R2_mean,R2_std,Accuracy_percent_mean,Accuracy_percent_std
(1),Directly connected arc,2282,33.633,36.396,4.501,10.214,1.65,0.93,0.013,78.404,1.611
(2),One intermediate connecting arc,1412,20.811,38.968,4.368,10.859,1.468,0.925,0.012,76.999,1.784
(3),Pipeline route or parallel group arc,11,0.162,39.12,4.887,10.917,1.488,0.925,0.014,76.861,1.958
(4),None of the above,3080,45.394,43.719,5.287,11.347,1.551,0.915,0.014,74.708,2.271
\end{filecontents*}
\csvreader[
  head to column names,
  filter test=\DiamInfoLevelFilter,
  late after line=\\
]{data/cl_information_levels.csv}{%
  Information_Level=\InformationLevel,
  Description=\InfoDescription,
  MAE_mm_mean=\MAEMean,
  MAE_mm_std=\MAEStd,
  MAPE_percent_mean=\MAPEMean,
  MAPE_percent_std=\MAPEStd,
  R2_mean=\RTwoMean,
  R2_std=\RTwoStd,
  Accuracy_percent_mean=\AccuracyMean,
  Accuracy_percent_std=\AccuracyStd
}{\DiamInfoRow}
\hline
\end{tabular}
\end{table}

In the cross-validation results in Table~\ref{tab:perf_metrics}, \num{4215} of the \num{4274} test arcs (\qty{98.6}{\percent}) are directly connected to an arc with known diameter, compared to only \num{2282} of the \num{6785} arcs with missing diameters (\qty{33.6}{\percent}). To assess the impact of missing neighboring diameter information on prediction quality, a sensitivity analysis is performed. Each arc is assigned an information level (1) to (4) based on its proximity to an arc with known diameter. Information levels are defined as: (1) a directly connected arc, (2) an arc connected via one intermediate arc, (3) an arc in the same pipeline route or a parallel route, and (4) none of the above. The test arcs are then predicted again as if they were at levels (2) to (4), by removing the diameter information of all lower-numbered levels, using the same folds as in Table~\ref{tab:perf_metrics}.

The sensitivity analysis (Table~\ref{tab:information_levels}) shows that prediction quality decreases only moderately with less neighboring diameter information: the MAE increases from \qty[parse-numbers = false]{36.40\pm4.50}{\milli\metre} at level (1) to \qty[parse-numbers = false]{43.72\pm5.29}{\milli\metre} at level (4), and the accuracy decreases from \qty[parse-numbers = false]{78.40\pm1.61}{\percent} to \qty[parse-numbers = false]{74.71\pm2.27}{\percent}.
Since the arcs with missing diameters are distributed across all levels, with \num{2282} (\qty{33.6}{\percent}) at level (1), \num{1412} (\qty{20.8}{\percent}) at level (2), \num{11} (\qty{0.2}{\percent}) at level (3), and \num{3080} (\qty{45.4}{\percent}) at level (4), their approximation error is expected to lie between these values.

For the final dataset, the ExtraTrees classifier with feature engineering is trained on all \num{4274} arcs with known diameters and predicts the missing \num{6785} diameters using the complete network topology and all known diameters. Its expected performance is indicated by the cross-validation results in Tables~\ref{tab:perf_metrics} and~\ref{tab:information_levels}.

\subsubsection*{Operating pressure limits}
Missing pipeline-level upper and lower operating pressure limits are approximated through rule-based assignment using country-specific pressure limits (Table~\ref{tab:pressure_limits}) compiled through an internet survey. 
Together with the known limits from data assignment, the resulting limits are subsequently transferred to the nodal level, as required for detailed gas flow modeling (e.g., steady-state models).

Let $\mathcal{C}$ denote the set of countries, indexed by $c$, and let $\chi:\mathcal{V}\rightarrow\mathcal{C}$ assign each node to its country. For each arc $a\in\mathcal{A}$, $\mathcal{C}_a:=\{\chi(v)\mid v\in\psi(a)\}$ denotes the countries of its endpoints, and $\overline{P}_a$ and $\underline{P}_a$ its upper and lower operating pressure limits. $P_c^{\mathrm{up}}$, $P_c^{\mathrm{in}}$, and $P_c^{\mathrm{lo}}$ denote the upper, intermediate, and lower pressure limits of country $c$.

For surveyed countries, $P_c^{\mathrm{up}}$, $P_c^{\mathrm{in}}$, and $P_c^{\mathrm{lo}}$ are taken from Table~\ref{tab:pressure_limits}. Countries without survey data receive the mean limits of the nearest surveyed countries. Where a country's band exceeds \qty{30}{\bar} without a reported intermediate limit, $P_c^{\mathrm{in}}$ is set to its midpoint. Missing upper limits are then assigned as $\overline{P}_a = \min_{c\in\mathcal{C}_a}P_c^{\mathrm{up}}$ for categories M and L and $\overline{P}_a = \min_{c\in\mathcal{C}_a}P_c^{\mathrm{in}}$ for category S, using $P_c^{\mathrm{up}}$ where no intermediate limit exists. Arcs without a country take the mean of the nearest arcs with known limits. 
Missing lower limits are assigned as $\underline{P}_a=\min_{c\in\mathcal{C}_a}P_c^{\mathrm{in}}$ for categories M and L and $\underline{P}_a=\min_{c\in\mathcal{C}_a}P_c^{\mathrm{lo}}$ for category S. Where this value is unavailable or inconsistent with $\overline{P}_a$, $P_c^{\mathrm{lo}}$ and $P_c^{\mathrm{in}}$ are used instead, respectively.

At each node, incident arcs are grouped by identical pressure interval $[\underline{P}_a, \overline{P}_a]$. Each group is represented by a separate node at the original location with the corresponding nodal limits $\underline{P}_v$ and $\overline{P}_v$, and the arc endpoints are redirected accordingly. Groups at a standard node are connected in sequence by control valves. At compressor nodes, each group is connected to the station via a compressor line. Groups whose upper limit does not exceed the lower limit of any other group at the station are connected via a control valve instead, since they receive gas at a reduced pressure level.

\section*{Data Records}
\label{sec:DataRecords}
The OpenGasGrid dataset compiled in this paper is publicly available in a Zenodo repository~\cite{OpenGasGrid2026} (v0.1). It represents the European gas infrastructure as well as parts of Northern Africa, Russia, the Caucasus, and the Middle East within the bounding box defined by latitude limits of \qty{27}{\degree}--\qty{72}{\degree} North and longitude limits of \qty{11}{\degree} West -- \qty{59}{\degree} East. The dataset comprises the gas transmission network, including nodes connected by pipelines, compressor stations, compressor lines, short pipes, and control valves, as well as gas production sites, gas storage sites, gas-fired power plants, and LNG terminals. The infrastructure data comprise ten layers, each provided as a GeoJSON file and as a CSV file (semicolon-separated with WKT geometries) with identical attributes. Missing attribute values are given as null (GeoJSON) or empty fields (CSV). The attributes of each layer are described below. Moreover, a configuration file (XLSX) for dataset visualization in QGas~\cite{Quantschnig2026QGas} is provided.\\

\noindent \textbf{Nodes (\textit{nodes})} Nodes are the connection points of the gas transmission network. Nodes represent pipeline endpoints, junctions, and intersections, as well as the ports of compressor stations. All other infrastructure elements, i.e., pipelines, compressor lines, compressor stations, control valves, short pipes, gas production sites, gas storage sites, gas-fired power plants, and LNG terminals, are connected to the network topology through nodes.
\begin{itemize}[noitemsep]
    \item \textbf{id} (string): Unique node ID, prefixed with \texttt{N\_} for standard nodes, followed by an ascending number, and \texttt{C\_} for compressor nodes, i.e., nodes that are connected to a compressor station via a compressor line, followed by the number of the associated compressor station and an alphabetic suffix, e.g., \texttt{C\_1\_A}.
    \item \textbf{pressure\_upper} (float): Upper operating pressure limit (\qty{}{\bar}) of the node, inherited from its connected pipelines. By default, this is the maximum operating pressure at which the system can operate continuously under normal conditions~\cite{EN1594:2024}.
    \item \textbf{pressure\_lower} (float): Lower operating pressure limit (\qty{}{\bar}) of the node, inherited from its connected pipelines.
    \item \textbf{country} (string): ISO 3166-1 alpha-2 country code. Areas not covered by this coding system are assigned a region name, e.g., North Sea.
    \item \textbf{nuts3} (string): NUTS 3 code. Areas outside the NUTS classification area are assigned the corresponding country code or region name.
    \item \textbf{pressure\_upper\_provenance} and \textbf{pressure\_lower\_provenance} (string): Provenance of the upper and lower operating pressure limit, respectively, taken from the connected pipelines that supply the value. If several pipelines supply the same value, the label with the highest priority is used (Pipeline Research > OSM > INET > Compressor Research > Country-Specific > Approximated).
    \item \textbf{geometry} (point): Node location represented by longitude--latitude coordinates (EPSG:4326).
\end{itemize}

\noindent \textbf{Pipelines (\textit{pipelines})} Pipelines transport gas between nodes.
\begin{itemize}[noitemsep]
    \item \textbf{id} (string): Unique pipeline ID, prefixed with \texttt{PL\_} and followed by an ascending number.
    \item \textbf{node\_start} and \textbf{node\_end} (string): ID of the pipeline start and end node, respectively.
    \item \textbf{name} (string): Pipeline name, if available. 
    \item \textbf{size} (string): Pipeline size category, i.e., S, M, or L, derived from the 2024 ENTSOG/GIE System Capacity Map~\cite{SystemCapacityMap2024}.
    \item \textbf{diameter} (integer): Nominal pipeline diameter (DN).
    \item \textbf{length} (float): Geodesic pipeline length (\qty{}{\kilo\meter}) computed on the WGS 84 reference ellipsoid (EPSG:7030).
    \item \textbf{pressure\_upper} (float): Upper pipeline operating pressure limit (\qty{}{\bar}). By default, this is the maximum operating pressure at which the pipeline can operate continuously under normal conditions~\cite{EN1594:2024}.
    \item \textbf{pressure\_lower} (float): Lower pipeline operating pressure limit (\qty{}{\bar}).
    \item \textbf{country\_start} and \textbf{country\_end} (string): ISO 3166-1 alpha-2 country codes or region names, e.g., North Sea, corresponding to the start and end nodes, respectively.
    \item \textbf{nuts3\_start} and \textbf{nuts3\_end} (string): NUTS 3 codes corresponding to the start and end nodes, respectively. Areas outside the NUTS classification area are assigned the corresponding country code or region name.
    \item \textbf{year\_start} and \textbf{year\_end} (integer): Pipeline commissioning and decommissioning years, respectively. Unknown commissioning years are represented by 0 and unknown decommissioning years by 9999.
    \item \textbf{element\_provenance} (string): Pipeline provenance, i.e., ENTSOG by default, Pipeline Research if obtained through the internet survey, or GEM, OSM, or INET if matched from the respective source.
    \item \textbf{diameter\_provenance} (string): Pipeline Research if obtained through the internet survey, GEM, OSM, or INET if matched from the respective source, ODRÉ if reconstructed from ODRÉ statistics, or Approximated if predicted by the ExtraTrees classifier with feature engineering.
    \item \textbf{pressure\_upper\_provenance} and \textbf{pressure\_lower\_provenance} (string): Upper and lower operating pressure limit provenance, respectively, i.e., Pipeline Research if obtained through the internet survey, OSM, or INET if matched from the respective source, Compressor Research if taken from a directly connected compressor station (upper limit only), Country-Specific if derived from country-specific pressure limits, or Approximated if derived from fallback rules.
    \item \textbf{source\_urls} (string): URLs of sources for the pipeline and its attributes, if available.
    \item \textbf{geometry} (linestring): Pipeline route represented by an ordered sequence of longitude--latitude coordinates (EPSG:4326).
\end{itemize}

\noindent \textbf{Compressor stations (\textit{compressorstations})} Compressor stations are facilities where gas is pressurized to compensate for friction-induced pressure losses along transmission pipelines. In the network topology, compressor stations act as nodes that are connected to compressor nodes through compressor lines, i.e., zero-length pipes that do not induce any pressure loss~\cite{GasLib2017}.
\begin{itemize}[noitemsep]
    \item \textbf{id} (string): Unique compressor station ID, prefixed with \texttt{CS\_} and followed by an ascending number.
    \item \textbf{name} (string): Compressor station name, if available.
    \item \textbf{station\_type} (string): Indicates the compressor station type, i.e., node, line, loop.
    \item \textbf{pressure\_upper} (float): Maximum compressor station operating pressure (\qty{}{\bar}), if available.
    \item \textbf{rated\_power} (float): Rated power (\qty{}{\mega\watt}) of the compressor station, if available.
    \item \textbf{fueltype} (string): Fuel type associated with the compressor station, i.e., gas, electricity, or both, if available.
    \item \textbf{country} (string): ISO 3166-1 alpha-2 country code. Areas not covered by this coding system are assigned a region name, e.g., North Sea.
    \item \textbf{nuts3} (string): NUTS 3 code. Areas outside the NUTS classification area are assigned the corresponding country code or region name.
    \item \textbf{year\_start} and \textbf{year\_end} (integer): Compressor station commissioning and decommissioning years, respectively. Unknown commissioning years are represented by 0 and unknown decommissioning years by 9999.
    \item \textbf{element\_provenance} (string): Compressor station provenance, i.e., Compressor Research, as all compressor stations are obtained through the internet survey.
    \item \textbf{pressure\_upper\_provenance} (string): Upper operating pressure limit provenance, i.e., Compressor Research if obtained through the internet survey, or empty if no pressure is available.
    \item \textbf{source\_urls} (string): URLs of sources associated with a compressor station and its attributes.
    \item \textbf{geometry} (point): Compressor station location represented by longitude--latitude coordinates (EPSG:4326). 
\end{itemize}

\noindent \textbf{Compressor lines (\textit{compressorlines})} Compressor lines connect compressor stations to their respective compressor nodes. They represent zero-length pipes that do not induce any pressure loss~\cite{GasLib2017}; their geometry serves visualization only. 
\begin{itemize}[noitemsep]
    \item \textbf{id} (string): Unique compressor line ID, prefixed with \texttt{CL\_} and followed by an ascending number.
    \item \textbf{node\_start} and \textbf{node\_end} (string): ID of the compressor line compressor node and compressor station, respectively.
    \item \textbf{country\_start} and \textbf{country\_end} (string): ISO 3166-1 alpha-2 country codes or region names, e.g., North Sea, corresponding to the start and end nodes, respectively.
    \item \textbf{nuts3\_start} and \textbf{nuts3\_end} (string): NUTS 3 codes corresponding to the start and end nodes, respectively. Areas outside the NUTS classification area are assigned the corresponding country code or region name.
    \item \textbf{year\_start} and \textbf{year\_end} (integer): Compressor line commissioning and decommissioning years, respectively, derived from the corresponding compressor station. Unknown commissioning years are indicated by 0 and unknown decommissioning years by 9999.
    \item \textbf{geometry} (linestring): Compressor line route represented by an ordered sequence of longitude--latitude coordinates (EPSG:4326). 
\end{itemize}

\noindent \textbf{Short pipes (\textit{shortpipes})} Short pipes represent zero-length pipes that do not induce any pressure loss~\cite{GasLib2017} and are used as connections between looped pipelines. They are converted from manually selected pipelines of the ENTSOG/GIE topology; their geometry serves visualization only.
\begin{itemize}[noitemsep]
    \item \textbf{id} (string): Unique short-pipe ID, prefixed with \texttt{SP\_} and followed by an ascending number.
    \item \textbf{node\_start} and \textbf{node\_end} (string): ID of the short pipe start and end node, respectively.
    \item \textbf{country\_start} and \textbf{country\_end} (string): ISO 3166-1 alpha-2 country codes or region names, e.g., North Sea, corresponding to the start and end nodes, respectively.
    \item \textbf{nuts3\_start} and \textbf{nuts3\_end} (string): NUTS 3 codes corresponding to the start and end nodes, respectively. Areas outside the NUTS classification area are assigned the corresponding country code or region name.
    \item \textbf{year\_start} and \textbf{year\_end} (integer): Short pipe commissioning and decommissioning years, respectively, taken from the pipeline they were converted from. Unknown commissioning years are represented by 0 and unknown decommissioning years by 9999.
    \item \textbf{geometry} (linestring): Short-pipe route represented by an ordered sequence of longitude--latitude coordinates (EPSG:4326). 
\end{itemize}

\noindent \textbf{Control valves (\textit{controlvalves})} Control valves are zero-length active elements for pressure reduction. They are created during the pressure assignment wherever a node connects elements with different pressure limits, i.e., pipelines or compressor stations, and that node is split into one node per pressure level. Their geometry serves visualization only.
\begin{itemize}[noitemsep]
    \item \textbf{id} (string): Unique control valve ID, prefixed with \texttt{CV\_}, followed by an ascending number.
    \item \textbf{node\_start} and \textbf{node\_end} (string): ID of the control valve start and end node, respectively.
    \item \textbf{country\_start} and \textbf{country\_end} (string): ISO 3166-1 alpha-2 country codes or region names, e.g., North Sea, corresponding to the start and end nodes, respectively.
    \item \textbf{nuts3\_start} and \textbf{nuts3\_end} (string): NUTS 3 codes corresponding to the start and end nodes, respectively. Areas outside the NUTS classification area are assigned the corresponding country code or region name.
    \item \textbf{year\_start} and \textbf{year\_end} (integer): Control valve commissioning and decommissioning years, respectively, set to the highest commissioning year and the highest decommissioning year of the pipelines connected to their two nodes. Unknown commissioning years are represented by 0 and unknown decommissioning years by 9999.
    \item \textbf{geometry} (linestring): Control valve route represented by an ordered sequence of longitude--latitude coordinates (EPSG:4326). 
\end{itemize}

\noindent \textbf{Gas production sites (\textit{productions})} Gas production sites are gas fields from which natural gas is extracted and fed into the transmission network. Gas production sites are represented as points that are connected to the nearest network node based on great-circle distance.
\begin{itemize}[noitemsep]
    \item \textbf{id} (string): Unique gas production site ID, prefixed with \texttt{PR\_} and followed by an ascending number.
    \item \textbf{node} (string): Node ID to which the gas production site is connected.
    \item \textbf{name} (string): Gas production site name, if available.
    \item \textbf{environment} (string): Indicates the gas production site environment, i.e., onshore, offshore, unknown.
    \item \textbf{status} (string): Gas production site operational status, i.e., operating or mothballed.
    \item \textbf{capacity} (float): Gas production site capacity (\qty{}{10^6\meter\cubed/\day}).
    \item \textbf{country} (string): ISO 3166-1 alpha-2 country code. Areas not covered by this coding system are assigned a region name, e.g., North Sea.
    \item \textbf{nuts3} (string): NUTS 3 code. Areas outside the NUTS classification area are assigned the corresponding country code or region name.
    \item \textbf{year\_start} and \textbf{year\_end} (integer): Gas production site commissioning and decommissioning years, respectively. Unknown commissioning years are represented by 0 and unknown decommissioning years by 9999.
    \item \textbf{element\_provenance} (string): Provenance of the gas production site.
    \item \textbf{geometry} (point): Gas production site location represented by longitude--latitude coordinates (EPSG:4326).
\end{itemize}

\noindent \textbf{Gas storage sites (\textit{storages})} Gas storage sites store gas to balance seasonal and short-term differences between supply and demand. Units are converted from \qty{}{\tera\watt\hour} (working gas) and \qty{}{\giga\watt\hour/\day} (injection, withdrawal) assuming \qty{11.5}{\kilo\watt\hour/\meter\cubed}. Gas storage sites are represented as points that are connected to the nearest network node based on great-circle distance. 
\begin{itemize}[noitemsep]
    \item \textbf{id} (string): Unique gas storage site ID, prefixed with \texttt{ST\_} and followed by an ascending number.
    \item \textbf{node} (string): Node ID to which the gas storage site is connected.
    \item \textbf{name} (string): Gas storage site name, if available.
    \item \textbf{technology} (string): Storage technology, i.e., depleted field, aquifer, rock cavern, or salt cavern.
    \item \textbf{working\_gas} (float): Working gas volume (\qty{}{10^6\meter\cubed}).
    \item \textbf{injection} (float): Maximum storage injection rate (\qty{}{10^6\meter\cubed/\day}).
    \item \textbf{withdrawal} (float): Maximum storage withdrawal rate (\qty{}{10^6\meter\cubed/\day}).
    \item \textbf{country} (string): ISO 3166-1 alpha-2 country code. Areas not covered by this coding system are assigned a region name, e.g., North Sea.
    \item \textbf{nuts3} (string): NUTS 3 code. Areas outside the NUTS classification area are assigned the corresponding country code or region name.
    \item \textbf{year\_start} and \textbf{year\_end} (integer): Gas storage site commissioning and decommissioning years, respectively. Unknown commissioning years are represented by 0 and unknown decommissioning years by 9999.
    \item \textbf{element\_provenance} (string): Provenance of the gas storage site.
    \item \textbf{geometry} (point): Gas storage site location represented by longitude--latitude coordinates (EPSG:4326).
\end{itemize}

\noindent \textbf{Gas-fired power plants (\textit{powerplants})} Gas-fired power plants convert gas into electricity and thus link the gas and electricity sectors. Gas-fired power plants are represented as points that are connected to the nearest network node based on great-circle distance.
\begin{itemize}[noitemsep]
    \item \textbf{id} (string): Unique gas-fired power plant ID, prefixed with \texttt{PP\_} and followed by an ascending number.
    \item \textbf{node} (string): Node ID to which the gas-fired power plant is connected.
    \item \textbf{name} (string): Gas-fired power plant name, if available.
    \item \textbf{technology} (string): Gas-fired power plant technology, if available.
    \item \textbf{capacity} (float): Nameplate capacity (\qty{}{\mega\watt}).
    \item \textbf{efficiency} (float): Gas-to-electricity conversion efficiency, expressed as a dimensionless fraction, if available.
    \item \textbf{country} (string): ISO 3166-1 alpha-2 country code. Areas not covered by this coding system are assigned a region name, e.g., North Sea.
    \item \textbf{nuts3} (string): NUTS 3 code. Areas outside the NUTS classification area are assigned the corresponding country code or region name.
    \item \textbf{year\_start} and \textbf{year\_end} (integer): Gas-fired power plant commissioning and decommissioning years, respectively. Unknown commissioning years are represented by 0 and unknown decommissioning years by 9999.
    \item \textbf{element\_provenance} (string): Provenance of the gas-fired power plant.
    \item \textbf{geometry} (point): Gas-fired power plant location represented by longitude--latitude coordinates (EPSG:4326).
\end{itemize}

\noindent \textbf{LNG terminals (\textit{lngs})} LNG terminals import or export liquefied natural gas and connect the transmission network to global gas markets. Units are converted from \unit{\bcm/\year}. LNG terminals are represented as points that are connected to the nearest network node based on great-circle distance.
\begin{itemize}[noitemsep]
    \item \textbf{id} (string): Unique LNG terminal ID, prefixed with \texttt{LN\_} and followed by an ascending number.
    \item \textbf{node} (string): Node ID to which the LNG terminal is connected.
    \item \textbf{name} (string): LNG terminal name, if available.
    \item \textbf{purpose} (string): LNG terminal purpose, i.e., import or export.
    \item \textbf{status} (string): LNG terminal status, i.e., operating.
    \item \textbf{capacity} (float): LNG terminal capacity (\qty{}{10^6\meter\cubed/\day}).
    \item \textbf{country} (string): ISO 3166-1 alpha-2 country code. Areas not covered by this coding system are assigned a region name, e.g., North Sea.
    \item \textbf{nuts3} (string): NUTS 3 code. Areas outside the NUTS classification area are assigned the corresponding country code or region name.
    \item \textbf{year\_start} and \textbf{year\_end} (integer): LNG terminal commissioning and decommissioning years, respectively. Unknown commissioning years are represented by 0 and unknown decommissioning years by 9999.
    \item \textbf{element\_provenance} (string): Provenance of the LNG terminal.
    \item \textbf{geometry} (point): LNG terminal location represented by longitude--latitude coordinates (EPSG:4326).
\end{itemize}

\newpage
\section*{Technical Validation}
\label{sec:Validation}
This section assesses the quality of the OpenGasGrid dataset. As detailed data on the European gas transmission network are not publicly available, a comprehensive validation against ground truth is not possible. The technical validation therefore combines three approaches: (i) a comparison of country-level pipeline lengths with ENTSOG statistics, (ii) a cross-validation of the diameter approximation on arcs with known diameters (see~\hyperref[sec:Methods]{Methods}), and (iii) a comparison with IGGIELGN (v1.1.2)~\cite{IGGIELGN}, the final output of the SciGRID\_gas project~\cite{Pluta2022,SciGRID-gas-project}. Similar to OpenGasGrid, IGGIELGN is based on an ENTSOG map, in its case the 2019 Transmission Capacity Map~\cite{TransmissionCapacityMap2019}, and records the origin of each attribute, i.e., whether it was obtained from an open source or approximated using a specified heuristic. As IGGIELGN itself relies largely on approximated attributes, this comparison reveals differences between the two datasets rather than absolute accuracy. The comparisons cover network topology, country-level pipeline lengths, pipeline diameters, operating pressure limits, and transmission capacity, as well as the implications for the applicability of the datasets in ESOMs.

\subsubsection*{Network topology comparison}
Figure~\ref{fig:topology_comparison} shows an overlay of the network topologies of the IGGIELGN and OpenGasGrid datasets. IGGIELGN comprises \num{6323} pipeline arcs with a total length of \qty{248892}{\kilo\meter}, represented by coarse route connections between nodes. Of these, 128 are self-looped arcs, i.e., arcs with identical start and end nodes, of which 105 have zero length and 23 form closed loops with a total length of \qty{755}{\kilo\meter}. Moreover, compressor stations in IGGIELGN are not integrated into the network topology but rather mapped to the position of network nodes. In contrast, OpenGasGrid comprises \num{11059} arcs with a total length of \qty{282079}{\kilo\metre}, provides pipeline geometries from the heads-up digitization of the 2024 ENTSOG/GIE System Capacity Map, is free of self-loops, and integrates compressor stations into its network topology. A visual comparison of the two independently constructed topologies shows good agreement for Central, Western, and Southern Europe, as well as the Iberian Peninsula, but larger differences in Eastern Europe and Russia.

\begingroup

\definecolor{osmcreditlink}{HTML}{83CBEB}

\newlength{\topologycomparisonwidth}
\newlength{\topologycomparisonborderwidth}
\newlength{\topologycomparisontitleyshift}

\setlength{\topologycomparisonwidth}{0.95\textwidth}
\setlength{\topologycomparisonborderwidth}{0.2pt}
\setlength{\topologycomparisontitleyshift}{4pt}

\newcommand{\topologycomparisontitle}{}
\newcommand{\topologycomparisontitlefontsize}{\normalsize}
\newcommand{\topologycomparisontitleweight}{\mdseries}

\newcommand{\topologycomparisonlegendfirstcolor}{FF00FF}
\newcommand{\topologycomparisonlegendsecondcolor}{0070F3}
\newcommand{\topologycomparisonlegendfirstwidth}{1pt}
\newcommand{\topologycomparisonlegendsecondwidth}{1pt}
\newcommand{\topologycomparisonlegendfirstlength}{12pt}
\newcommand{\topologycomparisonlegendsecondlength}{12pt}
\newcommand{\topologycomparisonlegendfirsttext}{IGGIELGN dataset}
\newcommand{\topologycomparisonlegendsecondtext}{OpenGasGrid dataset}
\newcommand{\topologycomparisonlegendfontsize}{\scriptsize}

\newcommand{\topologycomparisonlegendline}[3]{%
    \tikz[baseline=-0.5ex]{%
        \definecolor{topologycomparisonlinecolor}{HTML}{#1}%
        \draw[color=topologycomparisonlinecolor, line width=#2] (0,0) -- (#3,0);%
    }%
}

\newcommand{\topologycomparisonpaneltitle}{%
    \ifx\topologycomparisontitle\empty
    \else
        \raisebox{\topologycomparisontitleyshift}{%
            {\topologycomparisontitlefontsize
             \topologycomparisontitleweight
             \topologycomparisontitle}%
        }\par\smallskip
    \fi
}

\ifdefined\topologycomparisonstandalone
\else
\begin{figure}[!t]
    \centering
    \topologycomparisonpaneltitle
\fi
    \begin{tikzpicture}
        \node[inner sep=0pt, outer sep=0pt] (comparisonimage) {%
        \setlength{\fboxsep}{0pt}%
        \setlength{\fboxrule}{\topologycomparisonborderwidth}%
        \fbox{%
            \includegraphics[
                width=\dimexpr
                    \topologycomparisonwidth-2\fboxrule
                \relax
            ]{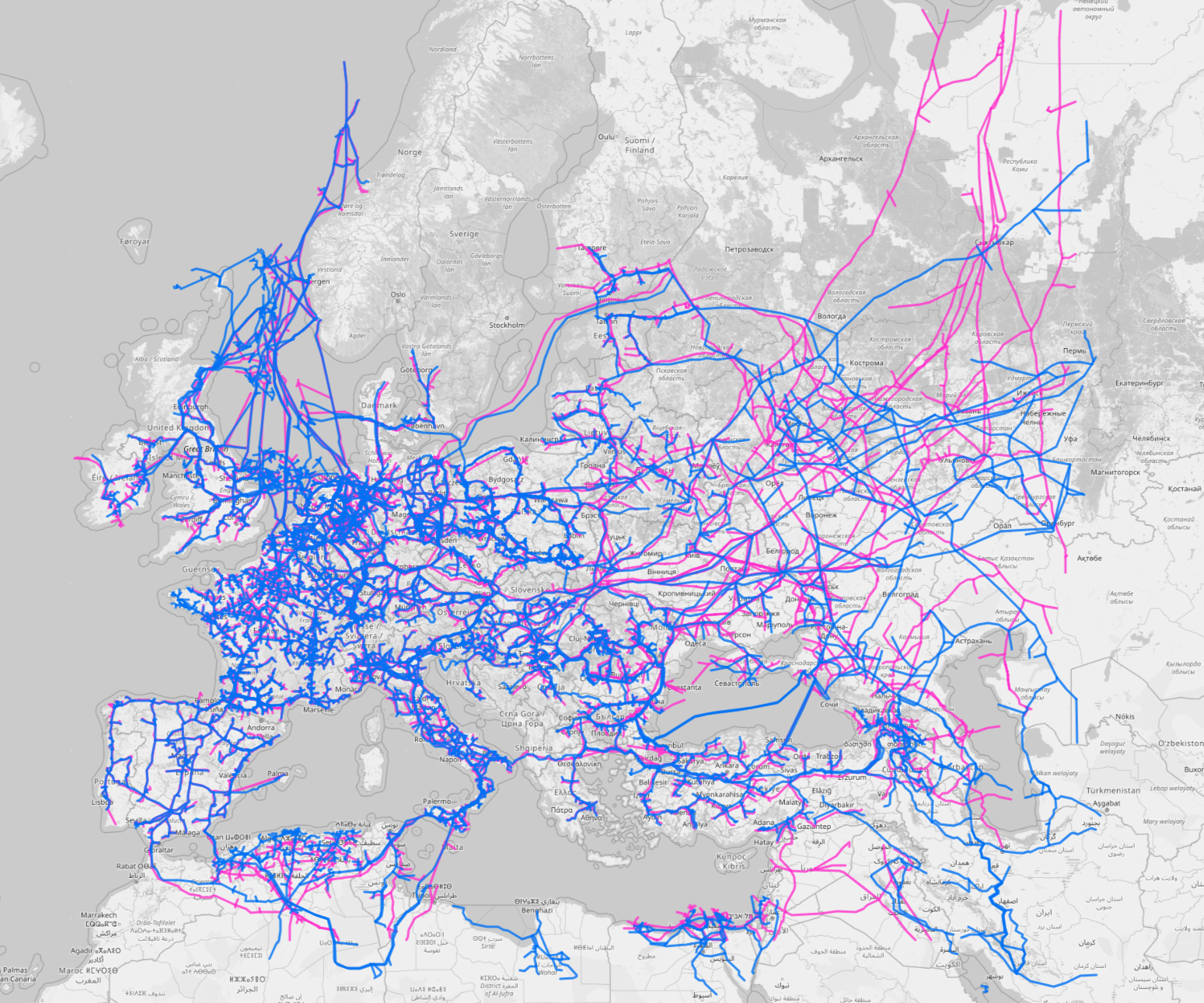}%
        }%
        };
        \node[
            anchor=north west,
            fill=white,
            draw=none,
            rounded corners=1pt,
            inner sep=3pt,
            font=\topologycomparisonlegendfontsize,
            xshift=+4pt,
            yshift=-4pt
        ] at (comparisonimage.north west) {%
            \begin{tabular}{@{}l@{\hspace{5pt}}l@{}}
                \topologycomparisonlegendline
                    {\topologycomparisonlegendfirstcolor}
                    {\topologycomparisonlegendfirstwidth}
                    {\topologycomparisonlegendfirstlength}
                & \topologycomparisonlegendfirsttext \\
                \topologycomparisonlegendline
                    {\topologycomparisonlegendsecondcolor}
                    {\topologycomparisonlegendsecondwidth}
                    {\topologycomparisonlegendsecondlength}
                & \topologycomparisonlegendsecondtext
            \end{tabular}%
        };
        \node[
            anchor=south east,
            fill=white,
            fill opacity=1.0,
            draw=none,
            rounded corners=1pt,
            inner sep=1pt,
            font=\tiny,
            xshift=-1pt,
            yshift=+1pt
        ] at (comparisonimage.south east) {%
            \hypersetup{colorlinks=true,urlcolor=osmcreditlink}%
            \textcopyright\ \href{https://www.openstreetmap.org/copyright}{OpenStreetMap Contributors}%
        };
    \end{tikzpicture}
\ifdefined\topologycomparisonstandalone
\else
    \caption{Overlay of the IGGIELGN and OpenGasGrid network topologies.}
    \label{fig:topology_comparison}
\end{figure}
\fi

\endgroup

Since agreement between the two datasets does not by itself indicate correctness, selected pipelines for which the datasets differ substantially are verified against publicly available technical information (Figure~\ref{fig:topology_comparison_detail}). These include topological inconsistencies of major pipeline routes in IGGIELGN as well as pipelines that entered operation after the data underlying IGGIELGN were published.

The Trans Austria Gas Pipeline (TAG) is a major bidirectional natural gas transmission route connecting Baumgarten an der March at the Austrian--Slovakian border with Arnoldstein at the Austrian--Italian border. The TAG comprises three parallel pipeline loops with nominal diameters of DN900/950, DN1000, and DN1050, five compressor stations, and a length of approximately \qty{380}{\kilo\metre}~\cite{FVMI2007,TAG2026}. One of the loops is intended to be repurposed for hydrogen transmission as part of a planned south--north hydrogen corridor as a project of common interest~\cite{H2ReadinessTAG2026}. In OpenGasGrid, the three loops and their diameters are represented explicitly, with a digitized length of approximately \qty{350}{\kilo\metre}. In contrast, IGGIELGN represents the TAG as a single pipeline comprising a \qty{196}{\kilo\metre} DN900 segment followed by a \qty{187}{\kilo\metre} DN1000 segment, totaling \qty{383}{\kilo\metre}. Moreover, in IGGIELGN the TAG extends approximately \qty{35}{\kilo\metre} into Italy rather than terminating at the Austrian--Italian border, from where a DN1050 pipeline fragment re-enters Austria, and terminates abruptly at an Austrian compressor station.

In Sicily, the Trans-Mediterranean and Greenstream pipelines enter the Sicilian network. Onshore, the Trans-Mediterranean pipeline continues as two parallel DN1200 pipelines from Mazara del Vallo to Messina. The Greenstream pipeline lands at Gela, from where a DN900 pipeline leads to Enna and further DN1200 pipelines lead to Messina~\cite{MASE2023}. These pipelines are represented accordingly in OpenGasGrid. In contrast, IGGIELGN represents the Sicilian section of the Trans-Mediterranean pipeline as a single DN1200 pipeline, to which the pipeline from Gela is connected rather than running in parallel, creating artificial bottlenecks in the network.

In the Black Sea, the Blue Stream and TurkStream pipelines connect Russia and Turkey. The offshore Blue Stream pipeline comprises two parallel DN600 loops~\cite{SaipemBlueStream}, whereas IGGIELGN represents it as a single DN900 pipeline. The TurkStream pipeline comprises two parallel DN800 loops~\cite{TurkStreamFactsheet2019} that entered operation in 2020~\cite{TurkStreamBOTAS}, and is therefore not included in IGGIELGN, which is based on the 2019 ENTSOG Transmission Capacity Map~\cite{TransmissionCapacityMap2019}.

In all examples, OpenGasGrid is consistent with publicly available technical information on the respective pipelines, representing parallel pipeline loops explicitly and including recently commissioned pipelines.

\begingroup

\providecommand{\topologycomparisondetailpicturefolder}{pictures}
\providecommand{\topologycomparisondetailstandalonerow}{all}

\definecolor{osmcreditlink}{HTML}{83CBEB}

\newif\iftopologycomparisondetailequalsize
\topologycomparisondetailequalsizetrue
\newlength{\topologycomparisondetailimageheight}
\setlength{\topologycomparisondetailimageheight}{4cm}

\newlength{\topologycomparisondetailpanelwidth}
\newlength{\topologycomparisondetailborderwidth}
\newlength{\topologycomparisondetaillegendgap}
\newlength{\topologycomparisondetailrowgap}
\newlength{\topologycomparisondetailplaceholderheight}

\setlength{\topologycomparisondetailpanelwidth}{0.49\textwidth}
\setlength{\topologycomparisondetailborderwidth}{0.2pt}
\setlength{\topologycomparisondetaillegendgap}{1pt}
\setlength{\topologycomparisondetailrowgap}{0.25cm}
\setlength{\topologycomparisondetailplaceholderheight}{2.5cm}

\newcommand{\topologycomparisondetaillefttitle}{\scriptsize IGGIELGN dataset}
\newcommand{\topologycomparisondetailrighttitle}{\scriptsize OpenGasGrid dataset}
\newcommand{\topologycomparisondetailfirstrowtitle}{Austria -- Trans Austria Gas Pipeline}
\newcommand{\topologycomparisondetailsecondrowtitle}{Sicily -- Trans-Mediterranean and Greenstream}
\newcommand{\topologycomparisondetailthirdrowtitle}{Black Sea -- Blue Stream and TurkStream}
\newcommand{\topologycomparisondetailtitlefontsize}{\normalsize}
\newcommand{\topologycomparisondetailtitleweight}{\mdseries}

\newcommand{\topologycomparisondetaillegendpipelinetext}{Pipelines}
\newcommand{\topologycomparisondetaillegendfirstcolor}{FF00FF}
\newcommand{\topologycomparisondetaillegendsecondcolor}{0070F3}
\newcommand{\topologycomparisondetaillegendfirstwidth}{1pt}
\newcommand{\topologycomparisondetaillegendsecondwidth}{1pt}
\newcommand{\topologycomparisondetaillegendfirstlength}{12pt}
\newcommand{\topologycomparisondetaillegendsecondlength}{12pt}
\newcommand{\topologycomparisondetaillegendfontsize}{\scriptsize}
\newcommand{\topologycomparisondetaillegendcompressorcolor}{F9F871}
\newcommand{\topologycomparisondetaillegendcompressorwidth}{1pt}
\newcommand{\topologycomparisondetaillegendcompressorlength}{12pt}
\newcommand{\topologycomparisondetaillegendcompressortext}{Compressor lines}
\newcommand{\topologycomparisondetaillegendnodecolor}{FF6B6B}
\newcommand{\topologycomparisondetaillegendcompressornodecolor}{F9F871}
\newcommand{\topologycomparisondetaillegendnodetext}{Nodes}
\newcommand{\topologycomparisondetaillegendcompressornodetext}{Compressor stations}
\newcommand{\topologycomparisondetaillegendcircleradius}{2pt}
\newcommand{\topologycomparisondetaillegendentrygap}{4pt}

\newcommand{\topologycomparisondetaillegendcircle}[1]{%
    \tikz[baseline=-0.5ex]{%
        \definecolor{topologycomparisondetailcirclecolor}{HTML}{#1}%
        \filldraw[fill=topologycomparisondetailcirclecolor, draw=black, line width=0.2pt]
            (0,0) circle[radius=\topologycomparisondetaillegendcircleradius];%
    }%
}

\newcommand{\topologycomparisondetaillegendline}[3]{%
    \tikz[baseline=-0.5ex]{%
        \definecolor{topologycomparisondetaillinecolor}{HTML}{#1}%
        \draw[black, line cap=butt, line width=\dimexpr#2+0.4pt\relax]
            (-0.2pt,0) -- (\dimexpr#3+0.2pt\relax,0);%
        \draw[color=topologycomparisondetaillinecolor, line cap=butt, line width=#2]
            (0,0) -- (#3,0);%
    }%
}

\newcommand{\topologycomparisondetaillegend}[5][]{%
    \begin{tikzpicture}
        \node[fill=white, draw=none, rounded corners=1pt,
            inner sep=3pt, font=\topologycomparisondetaillegendfontsize] {%
            \begin{tabular}{@{}l@{\hspace{5pt}}l@{}}
                \topologycomparisondetaillegendline{#2}{#3}{#4}
                & #5\ifstrempty{#1}{}{\hspace{\topologycomparisondetaillegendentrygap}#1}%
                \hspace{\topologycomparisondetaillegendentrygap}%
                \topologycomparisondetaillegendcircle{\topologycomparisondetaillegendnodecolor}%
                \hspace{4pt}\topologycomparisondetaillegendnodetext
                \hspace{\topologycomparisondetaillegendentrygap}%
                \topologycomparisondetaillegendcircle{\topologycomparisondetaillegendcompressornodecolor}%
                \hspace{4pt}\topologycomparisondetaillegendcompressornodetext
            \end{tabular}%
        };
    \end{tikzpicture}%
}

\newcommand{\topologycomparisondetailpaneltitle}[1]{%
    {\topologycomparisondetailtitlefontsize
     \topologycomparisondetailtitleweight
     #1}\par\nointerlineskip
    \vspace{\topologycomparisondetaillegendgap}%
}

\newcommand{\topologycomparisondetailpanel}[3]{%
    \begin{minipage}[t]{\topologycomparisondetailpanelwidth}
        \centering
        \ifstrempty{#1}{}{%
            \topologycomparisondetailpaneltitle{#1}%
        }%
        {%
            \setlength{\fboxsep}{0pt}%
            \setlength{\fboxrule}{\topologycomparisondetailborderwidth}%
            \fbox{%
                \begin{tikzpicture}
                    \node[
                        inner sep=0pt,
                        outer sep=0pt,
                        anchor=south west,
                    ] (topologycomparisondetailimage) at (0,0) {%
                        \includegraphics[
                            width=\dimexpr
                                \linewidth-2\fboxrule
                            \relax
                        ]{\topologycomparisondetailpicturefolder/#2}%
                    };
                    \node[
                        anchor=north west,
                        font=\scriptsize,
                        fill=white,
                        fill opacity=0.85,
                        text opacity=1,
                        inner sep=2pt,
                    ] at ([xshift=2pt,yshift=-2pt]
                        topologycomparisondetailimage.north west) {#3};
                    \node[
                        anchor=south east,
                        fill=white,
                        fill opacity=1.0,
                        draw=none,
                        rounded corners=1pt,
                        inner sep=1pt,
                        font=\tiny,
                    ] at ([xshift=-1pt,yshift=1pt]
                        topologycomparisondetailimage.south east)
                        {%
                            \hypersetup{colorlinks=true,urlcolor=osmcreditlink}%
                            \textcopyright\ \href{https://www.openstreetmap.org/copyright}{OpenStreetMap Contributors}%
                        };
                \end{tikzpicture}%
            }%
        }
    \end{minipage}%
}

\newcommand{\topologycomparisondetailplaceholderpanel}[2]{%
    \begin{minipage}[t]{\topologycomparisondetailpanelwidth}
        \centering
        \topologycomparisondetailpaneltitle{#1}
        {%
            \setlength{\fboxsep}{0pt}%
            \setlength{\fboxrule}{\topologycomparisondetailborderwidth}%
            \fbox{%
                \begin{minipage}[c][
                    \topologycomparisondetailplaceholderheight
                ][c]{\dimexpr\linewidth-2\fboxrule\relax}
                    \centering
                    \scriptsize #2
                \end{minipage}%
            }%
        }
    \end{minipage}%
}

\newcommand{\topologycomparisondetailshowrow}[2]{%
    \ifdefined\topologycomparisondetailstandalone
        \ifdefstring{\topologycomparisondetailstandalonerow}{all}{#2}{%
            \ifdefstring{\topologycomparisondetailstandalonerow}{#1}{#2}{}%
        }%
    \else
        #2%
    \fi
}

\newcommand{\topologycomparisondetailselectedrowgap}{%
    \ifdefined\topologycomparisondetailstandalone
        \ifdefstring{\topologycomparisondetailstandalonerow}{all}{%
            \par\vspace{\topologycomparisondetailrowgap}%
        }{}%
    \else
        \par\vspace{\topologycomparisondetailrowgap}%
    \fi
}

\ifdefined\topologycomparisondetailstandalone
\noindent\begin{minipage}{\textwidth}
\else
\begin{figure}[!t]
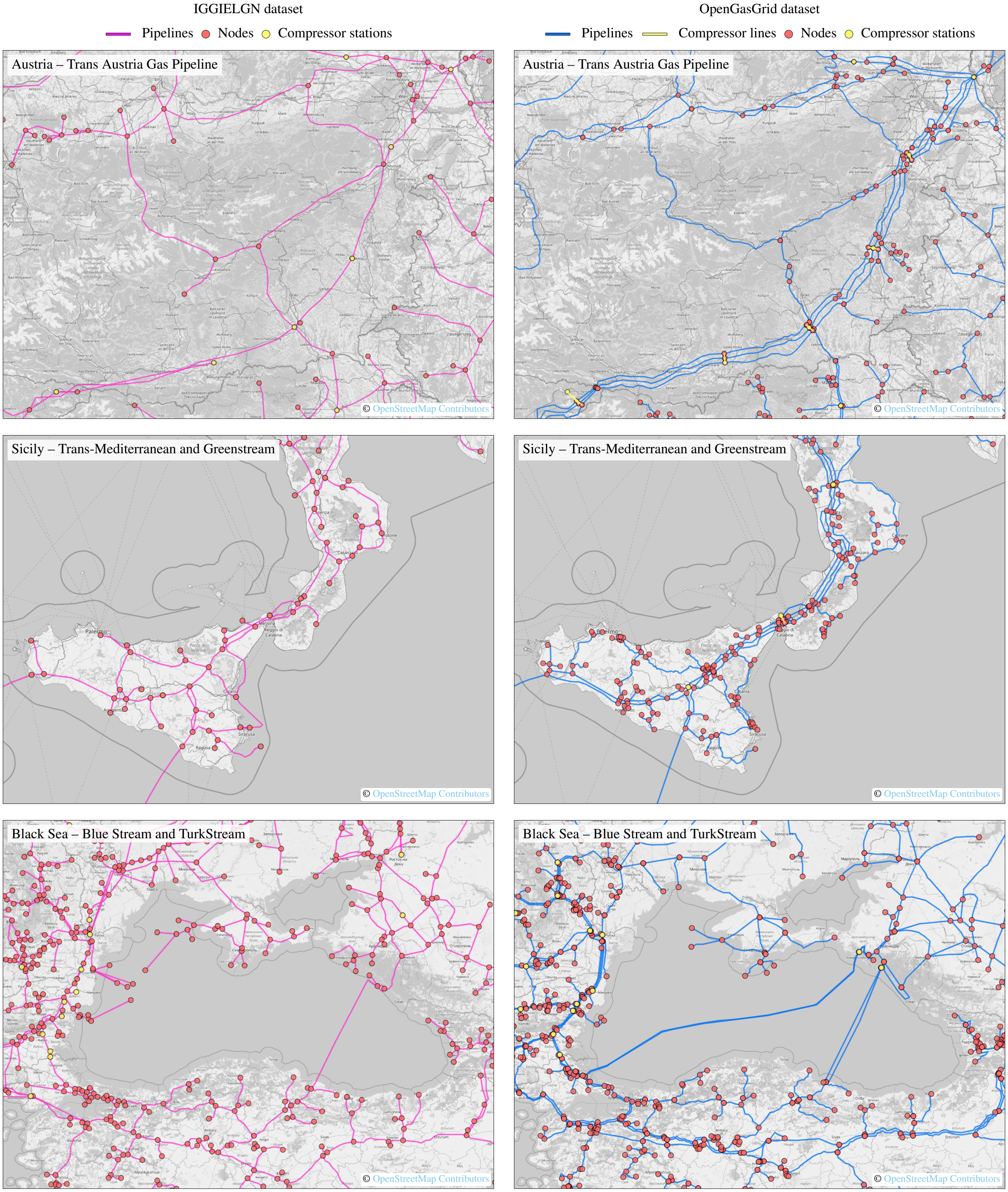

\fi
    \centering
    \begin{minipage}[t]{\topologycomparisondetailpanelwidth}
        \centering
        {\topologycomparisondetailtitlefontsize\topologycomparisondetailtitleweight
         \topologycomparisondetaillefttitle}\par
    \end{minipage}%
    \hfill
    \begin{minipage}[t]{\topologycomparisondetailpanelwidth}
        \centering
        {\topologycomparisondetailtitlefontsize\topologycomparisondetailtitleweight
         \topologycomparisondetailrighttitle}\par
    \end{minipage}
    \par\nointerlineskip\vspace{2pt}
    \topologycomparisondetailshowrow{1}{%
        \topologycomparisondetailpanel
            {\topologycomparisondetaillegend
                {\topologycomparisondetaillegendfirstcolor}
                {\topologycomparisondetaillegendfirstwidth}
                {\topologycomparisondetaillegendfirstlength}
                {\topologycomparisondetaillegendpipelinetext}}
            {IGGIELGN_TAG.png}
            {\topologycomparisondetailfirstrowtitle}
        \hfill
        \topologycomparisondetailpanel
            {\topologycomparisondetaillegend[\topologycomparisondetaillegendline
                {\topologycomparisondetaillegendcompressorcolor}
                {\topologycomparisondetaillegendcompressorwidth}
                {\topologycomparisondetaillegendcompressorlength}%
                \hspace{5pt}\topologycomparisondetaillegendcompressortext]
                {\topologycomparisondetaillegendsecondcolor}
                {\topologycomparisondetaillegendsecondwidth}
                {\topologycomparisondetaillegendsecondlength}
                {\topologycomparisondetaillegendpipelinetext}}
            {thisDataset_TAG.png}
            {\topologycomparisondetailfirstrowtitle}%
    }
    \topologycomparisondetailshowrow{2}{%
        \topologycomparisondetailselectedrowgap
        \topologycomparisondetailpanel
            {}
            {IGGIELGN_Sicily.png}
            {\topologycomparisondetailsecondrowtitle}
        \hfill
        \topologycomparisondetailpanel
            {}
            {thisDataset_Sicily.png}
            {\topologycomparisondetailsecondrowtitle}%
    }
    \topologycomparisondetailshowrow{3}{%
        \topologycomparisondetailselectedrowgap
        \topologycomparisondetailpanel
            {}
            {IGGIELGN_BlackSea.png}
            {\topologycomparisondetailthirdrowtitle}
        \hfill
        \topologycomparisondetailpanel
            {}
            {thisDataset_BlackSea.png}
            {\topologycomparisondetailthirdrowtitle}%
    }
\ifdefined\topologycomparisondetailstandalone
\end{minipage}
\else
    \caption{Comparison of selected regions and pipeline routes in IGGIELGN (left) and OpenGasGrid (right): Austria (Trans Austria Gas Pipeline), Sicily (Trans-Mediterranean and Greenstream pipelines), and Black Sea (Blue Stream and TurkStream pipelines).}
    \label{fig:topology_comparison_detail}
\end{figure}
\fi

\endgroup

\subsubsection*{Pipeline length comparison}
To evaluate the pipeline lengths represented in the IGGIELGN and OpenGasGrid datasets, we aggregate the pipeline lengths by country and compare the resulting values with those reported by ENTSOG in the 2024 Ten-Year Network Development Plan~\cite{ENTSOGTYNDP2024}. The ENTSOG figures are based on data submitted by its member organizations, comprising 46 gas transmission system operators across 27 countries in 2024. However, the comparison is subject to differences in both the definition and reporting of transmission pipelines. ENTSOG explicitly notes that the definition of transmission pipelines may vary between countries and that the reported lengths do not necessarily correspond to the infrastructure represented in the ENTSOG/GIE System Capacity Map~\cite{SystemCapacityMap2024}. For example, ENTSOG reports \qty{1702}{\kilo\meter} of transmission pipelines in Austria, operated by Gas Connect Austria and Trans Austria Gas Pipeline, whereas the Austrian regulatory authority E-Control reports \qty{3591}{\kilo\meter} of transmission and grid level~1 pipelines for 2024~\cite{EControl-Statistics2025}.

Figure~\ref{fig:inventory_parity} shows the resulting country-level comparison of pipeline lengths. IGGIELGN accounts for \qty{59.56}{\percent} of the total pipeline length reported by ENTSOG, with a weighted MAE (WMAE) of \qty{9668}{\kilo\meter}, a weighted MAPE (WMAPE) of \qty{42.31}{\percent}, and a weighted coefficient of determination (WR\(^2\)) of \num{0.26}. OpenGasGrid achieves a higher coverage of \qty{68.27}{\percent}, with a WMAE of \qty{8213}{\kilo\meter}, a WMAPE of \qty{35.12}{\percent}, and a WR\(^2\) of \num{0.47}.
The largest relative deviations of IGGIELGN and OpenGasGrid from the reported ENTSOG lengths are observed for Switzerland (\qty{311.64}{\percent}/\qty{470.55}{\percent}), the Netherlands (\qty{-79.54}{\percent}/\qty{-68.96}{\percent}), Slovakia (\qty{-68.43}{\percent}/\qty{-73.44}{\percent}), Italy (\qty{-60.34}{\percent}/\qty{-51.55}{\percent}), and Austria (\qty{22.86}{\percent}/\qty{88.19}{\percent}), respectively.
The largest absolute deviations of IGGIELGN and OpenGasGrid from ENTSOG occur in Italy (\qty{-20939}{\kilo\meter}/\qty{-17887}{\kilo\meter}), France (\qty{-16218}{\kilo\meter}/\qty{-10129}{\kilo\meter}), Germany (\qty{-7600}{\kilo\meter}/\qty{-11777}{\kilo\meter}), the Netherlands (\qty{-10148}{\kilo\meter}/\qty{-8798}{\kilo\meter}), and Romania \newline(\qty{-7508}{\kilo\meter}/\qty{-5745}{\kilo\meter}), respectively.

\begingroup

\pgfplotstableread[col sep=comma]{data/validation/inventory_parity_IGGIELGN.csv}\inventoryparityiggielgn
\pgfplotstableread[col sep=comma]{data/validation/inventory_parity_thisDataset.csv}\inventoryparitythis

\newcommand{\inventoryget}[3]{%
  \pgfplotstablegetelem{0}{#3}\of{#2}%
  \expandafter\xdef\csname inventory@#1@#3\endcsname{\pgfplotsretval}%
}
\newcommand{\inventorystat}[2]{\csname inventory@#1@#2\endcsname}
\newcommand{\inventoryreadstats}[2]{%
  \inventoryget{#1}{#2}{entsog_total_km}%
  \inventoryget{#1}{#2}{#1_total_km}%
  \inventoryget{#1}{#2}{#1_coverage_deviation_percent}%
  \inventoryget{#1}{#2}{#1_WMAE_km}%
  \inventoryget{#1}{#2}{#1_WMAPE_percent}%
  \inventoryget{#1}{#2}{#1_WR2}%
}
\inventoryreadstats{IGGIELGN}{\inventoryparityiggielgn}
\inventoryreadstats{thisDataset}{\inventoryparitythis}

\newcommand{\inventorystatsbox}[1]{%
  $\begin{array}{lcl}
    \mathrm{L_{reported}} &=&
      \pgfmathprintnumber[fixed,precision=0,1000 sep={\mathord{,}}]{\inventorystat{#1}{entsog_total_km}}\,\mathrm{km}\\
    \mathrm{L_{compiled}} &=&
      \pgfmathprintnumber[fixed,precision=0,1000 sep={\mathord{,}}]{\inventorystat{#1}{#1_total_km}}\,\mathrm{km}\\
    \mathrm{Coverage} &=&
      \pgfmathprintnumber[fixed,fixed zerofill,precision=2]{\inventorystat{#1}{#1_coverage_deviation_percent}}\,\%\\
    \mathrm{WMAE} &=&
      \pgfmathprintnumber[fixed,precision=0,1000 sep={\mathord{,}}]{\inventorystat{#1}{#1_WMAE_km}}\,\mathrm{km}\\
    \mathrm{WMAPE} &=&
      \pgfmathprintnumber[fixed,fixed zerofill,precision=2]{\inventorystat{#1}{#1_WMAPE_percent}}\,\%\\
    \mathrm{WR^2} &=&
      \pgfmathprintnumber[fixed,fixed zerofill,precision=2]{\inventorystat{#1}{#1_WR2}}
  \end{array}$%
}

\pgfplotsset{
    colormap={inventoryparitycolors}{
        rgb255=(31,119,180)
        rgb255=(174,199,232)
        rgb255=(255,127,14)
        rgb255=(255,187,120)
        rgb255=(44,160,44)
        rgb255=(152,223,138)
        rgb255=(214,39,40)
        rgb255=(255,152,150)
        rgb255=(148,103,189)
        rgb255=(197,176,213)
        rgb255=(140,86,75)
        rgb255=(196,156,148)
        rgb255=(227,119,194)
        rgb255=(247,182,210)
        rgb255=(127,127,127)
        rgb255=(199,199,199)
        rgb255=(188,189,34)
        rgb255=(219,219,141)
        rgb255=(23,190,207)
        rgb255=(158,218,229)
    }
}
\pgfkeys{
    /inventory/label/PL/.style={/tikz/anchor=south east, /tikz/xshift=5pt},
}
\tikzset{
    inventory box/.style={
        anchor=north west,
        fill=none,
        inner sep=3pt,
        font=\scriptsize,
    },
}
\pgfplotsset{
    inventory points/.style={
        scatter,
        only marks,
        scatter src=explicit,
        mark=*,
        mark size=1.5pt,
        draw=none,
        fill opacity=1,
    },
    inventory labels/.style={
        forget plot,
        only marks,
        mark=none,
        point meta=explicit symbolic,
        nodes near coords,
        restrict expr to domain={\thisrow{entsog_km}}{5000:40000},
        every node near coord/.append style={
            anchor=south west,
            xshift=-3pt,
            yshift=-1pt,
            font=\tiny,
            text=black,
        },
        every node near coord/.append code={%
            \pgfkeysifdefined{/inventory/label/\pgfplotspointmeta/.@cmd}%
                {\pgfkeysalso{/inventory/label/\pgfplotspointmeta}}{}%
        },
    },
    inventory diagonal/.style={
        black,
        densely dashed,
        domain=0:40000,
        samples=2,
    },
}

\begin{figure}[!t]
    \centering
    \begin{tikzpicture}
        \begin{groupplot}[
            group style={
                group size=2 by 1,
                horizontal sep=2.0cm
            },
            width=0.43\textwidth,
            height=0.43\textwidth,
            xmin=0,
            xmax=40000,
            ymin=0,
            ymax=40000,
            axis equal image,
            xtick={0,10000,20000,30000,40000},
            ytick={0,10000,20000,30000,40000},
            scaled x ticks=base 10:-3,
            scaled y ticks=base 10:-3,
            every x tick scale label/.style={
                at={(axis description cs:1.1,0.08)},
                anchor=north east,
                font=\scriptsize,
            },
            grid=none,
            tick align=outside,
            tick style={black},
            major tick length=3pt,
            axis line style={black},
            tick label style={font=\scriptsize},
            label style={font=\scriptsize},
            title style={font=\scriptsize},
            xlabel={Reported ENTSOG-member pipeline length (km)},
            colormap name=inventoryparitycolors,
            point meta min=0,
            point meta max=26,
            enlargelimits=false,
        ]
            \nextgroupplot[
                title={IGGIELGN dataset},
                ylabel={Compiled ENTSOG-member pipeline length (km)},
            ]
                \addplot[inventory diagonal] {x};
                \addplot[inventory points] table[
                    x=entsog_km, y=IGGIELGN_km, meta expr=\coordindex,
                ] {\inventoryparityiggielgn};
                \addplot[inventory labels] table[
                    x=entsog_km, y=IGGIELGN_km, meta=country,
                ] {\inventoryparityiggielgn};
                \node[inventory box] at (axis description cs:0.03,0.97)
                    {\inventorystatsbox{IGGIELGN}};

            \nextgroupplot[
                title={OpenGasGrid dataset},
            ]
                \addplot[inventory diagonal] {x};
                \addplot[inventory points] table[
                    x=entsog_km, y=thisDataset_km, meta expr=\coordindex,
                ] {\inventoryparitythis};
                \addplot[inventory labels] table[
                    x=entsog_km, y=thisDataset_km, meta=country,
                ] {\inventoryparitythis};
                \node[inventory box] at (axis description cs:0.03,0.97)
                    {\inventorystatsbox{thisDataset}};
        \end{groupplot}
    \end{tikzpicture}
    \caption{Country-level pipeline length in IGGIELGN (left) and OpenGasGrid (right) compared with ENTSOG reference values.}
    \label{fig:inventory_parity}
\end{figure}
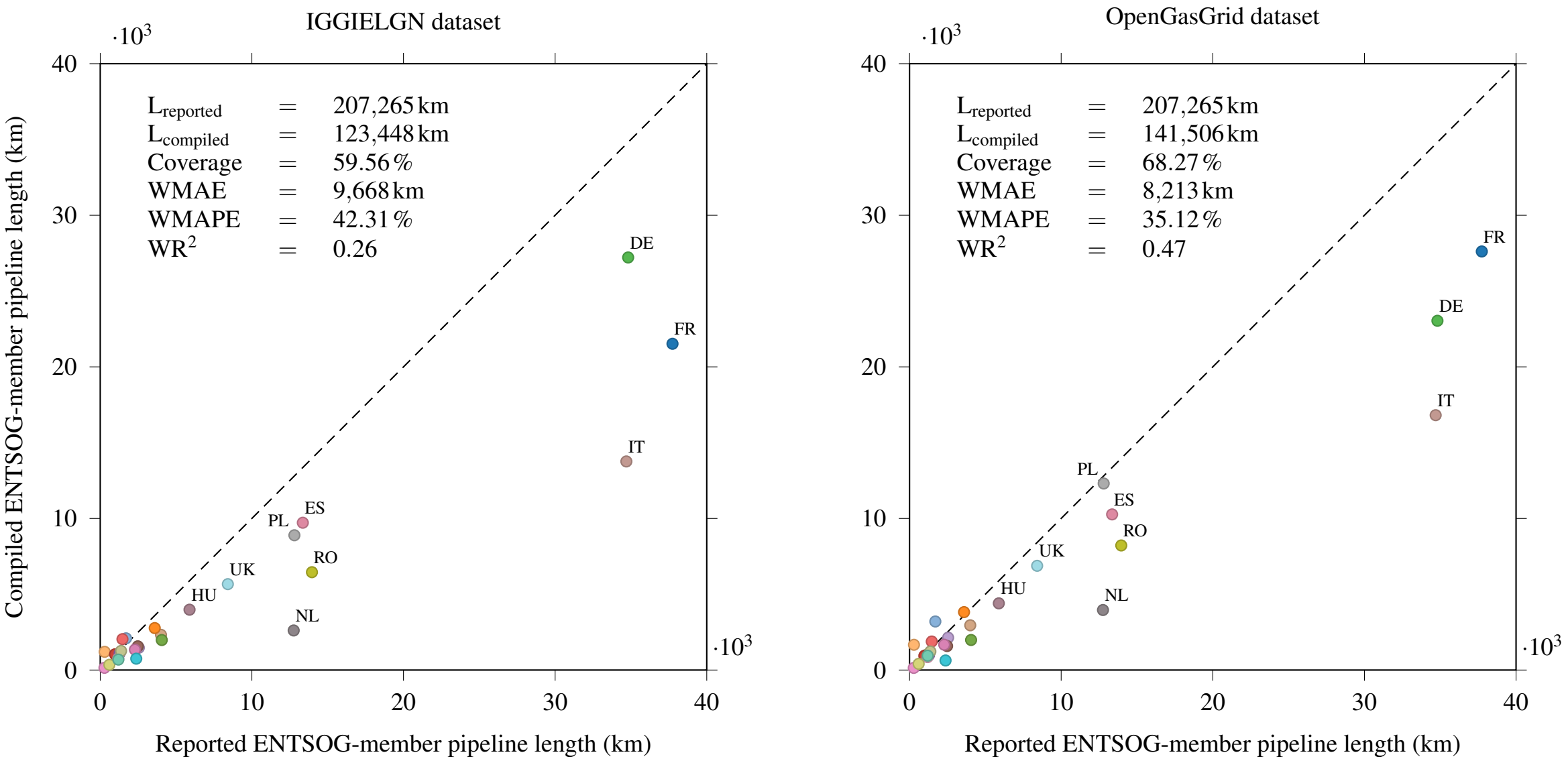

\endgroup

\subsubsection*{Diameter comparison}
Figure~\ref{fig:diam_dist_comparison} compares the diameter distributions of the IGGIELGN and OpenGasGrid datasets by count and total pipeline length. For IGGIELGN, raw diameter values are available for \num{1582} (\qty{25.0}{\percent}) of pipeline arcs, covering \qty{68873}{\kilo\meter} (\qty{27.7}{\percent}) of the total pipeline length. The remaining \num{4741} (\qty{75.0}{\percent}) arcs, covering \qty{180019}{\kilo\meter} (\qty{72.3}{\percent}), have approximated diameters. Of these, \num{4732} (\qty{99.8}{\percent}) are approximated using the global median, corresponding to a nominal diameter of \qty{900}{\milli\meter}. Notably, IGGIELGN does not include pipeline size categories, which could otherwise constrain the possible nominal diameters. 
For OpenGasGrid, raw diameter values are available for \num{4274} (\qty{38.6}{\percent}) pipeline arcs, covering \qty{128231}{\kilo\meter} (\qty{45.5}{\percent}) of the total pipeline length. The remaining \num{6785} (\qty{61.4}{\percent}) arcs, covering \qty{153848}{\kilo\meter} (\qty{54.5}{\percent}), have approximated diameters, which yields a more differentiated distribution of nominal diameters than in IGGIELGN.

As no reference diameters are available for the approximated arcs, the approximation quality is assessed by cross-validation on arcs with known diameters (Table~\ref{tab:perf_metrics}). The global median, the predominant estimator in IGGIELGN, yields an MAE of \qty[parse-numbers = false]{296.08\pm0.82}{\milli\metre}, of the same order as the \qty{249.9}{\milli\metre} reported in IGGIELGN~\cite{IGGIELGN}. Pipeline size categories, which constrain the possible nominal diameters, reduce the MAE to \qty[parse-numbers = false]{104.89\pm0.48}{\milli\metre} for the median per size category, and engineered features further reduce it to \qty[parse-numbers = false]{36.40\pm4.50}{\milli\metre} for the ExtraTrees classifier with feature engineering. This highlights the added value of pipeline size categories and feature engineering in OpenGasGrid.

\providecommand{\diamdistcomparisondatafolder}{data/validation}

\providecommand{\diststats}[4]{%
  \pgfplotstableread[col sep=comma]{#2}\diststattable
  \gdef\diststatavail{0}\gdef\diststatapprox{0}%
  \pgfplotstableforeachcolumnelement{#3}\of\diststattable\as\diststatcell
    {\xdef\diststatavail{\fpeval{\diststatavail+\diststatcell}}}%
  \pgfplotstableforeachcolumnelement{#4}\of\diststattable\as\diststatcell
    {\xdef\diststatapprox{\fpeval{\diststatapprox+\diststatcell}}}%
  \expandafter\xdef\csname dstat@#1@total\endcsname
    {\fpeval{round(\diststatavail+\diststatapprox,0)}}%
  \expandafter\xdef\csname dstat@#1@avail\endcsname
    {\fpeval{round(100*\diststatavail/(\diststatavail+\diststatapprox),1)}}%
  \expandafter\xdef\csname dstat@#1@approx\endcsname
    {\fpeval{100-\csname dstat@#1@avail\endcsname}}%
}
\providecommand{\dstat}[2]{\csname dstat@#1@#2\endcsname}
\providecommand{\dstatshares}[1]{%
  \pgfmathprintnumber[fixed,fixed zerofill,precision=1]{\dstat{#1}{avail}}\% availab. \\
  \pgfmathprintnumber[fixed,fixed zerofill,precision=1]{\dstat{#1}{approx}}\% approx.%
}
\providecommand{\dstatunits}[1]{%
  $n=\pgfmathprintnumber[fixed,precision=0,1000 sep={\mathord{,}}]{\dstat{#1}{total}}$ \\
  \dstatshares{#1}%
}
\providecommand{\dstatlength}[1]{%
  $\pgfmathprintnumber[fixed,precision=0,1000 sep={\mathord{,}}]{\dstat{#1}{total}}$~km \\
  \dstatshares{#1}%
}

\ifdefined\diamdistcomparisonstandalone
\else
\begin{figure}[!t]
    \centering
\fi
    \diststats{igUnits}{\diamdistcomparisondatafolder/diam_dist_comparison_IGGIELGN.csv}{avail_units}{approx_units}%
    \diststats{ogUnits}{\diamdistcomparisondatafolder/diam_dist_comparison_thisDataset.csv}{avail_units}{approx_units}%
    \diststats{igLength}{\diamdistcomparisondatafolder/diam_dist_comparison_IGGIELGN.csv}{avail_length}{approx_length}%
    \diststats{ogLength}{\diamdistcomparisondatafolder/diam_dist_comparison_thisDataset.csv}{avail_length}{approx_length}%
    \tikzset{
        avail bar/.style={fill=blue!55, draw=blue!80!black, mark=none, /pgf/bar shift=0pt},
        approx bar/.style={fill=teal!60, draw=teal!80!black, mark=none, /pgf/bar shift=0pt},
        stats label/.style={anchor=north east, align=left, font=\scriptsize,
                            inner sep=1pt, fill=none},
    }%
    \begin{tikzpicture}
        \begin{groupplot}[
            group style={group size=2 by 2, horizontal sep=1cm, vertical sep=1cm},
            width=7.5cm,
            height=4cm,
            ybar,
            ymin=0,
            ymax=80000,
            ytick={0,10000,20000,30000,40000,50000,60000,70000,80000},
            xmin=0,
            xmax=1425,
            xtick={0,200,400,600,800,1000,1200,1400},
            xticklabels={0,200,400,600,800,1000,1200,1400},
            xlabel={Nominal diameter (DN)},
            ylabel={},
            xticklabel style={rotate=0, anchor=north, font=\scriptsize},
            tick label style={font=\scriptsize},
            label style={font=\scriptsize},
            title style={font=\scriptsize, align=center},
            axis line style={black},
            tick style={black},
            tick align=outside,
            ymajorgrids,
            grid = none,
            grid style={gray!20},
            enlargelimits=false,
            /pgf/bar width=4pt,
            table/col sep=comma,
            table/x=bin_left_mm,
        ]
        \nextgroupplot[
            title={IGGIELGN dataset},
            xlabel={},
            ylabel={Pipeline arcs},
            ybar stacked,
            ymax=5000,
            ytick={0,1000,2000,3000,4000,5000},
            scaled y ticks=base 10:-3
        ]
            \addplot+[avail bar] table[y=avail_units]
                {\diamdistcomparisondatafolder/diam_dist_comparison_IGGIELGN.csv};
            \addplot+[approx bar] table[y=approx_units]
                {\diamdistcomparisondatafolder/diam_dist_comparison_IGGIELGN.csv};
            \node[stats label] at (axis description cs:0.98,0.98) {\dstatunits{igUnits}};
        \nextgroupplot[
            title={OpenGasGrid dataset},
            xlabel={},
            ylabel={},
            ybar stacked,
            ymax=5000,
            ytick={0,1000,2000,3000,4000,5000},
            scaled y ticks=base 10:-3,
            legend to name=diametercomparisonlegend,
            legend columns=2,
            legend style={
                draw=none,
                font=\scriptsize,
                /tikz/every even column/.append style={column sep=0.6cm}
            },
            legend cell align=left
        ]
            \addplot+[avail bar] table[y=avail_units]
                {\diamdistcomparisondatafolder/diam_dist_comparison_thisDataset.csv};
            \addlegendentry{Available}
            \addplot+[approx bar] table[y=approx_units]
                {\diamdistcomparisondatafolder/diam_dist_comparison_thisDataset.csv};
            \addlegendentry{Approximated}
            \node[stats label] at (axis description cs:0.98,0.98) {\dstatunits{ogUnits}};
        \nextgroupplot[title={}, ylabel={Total length (km)}, ybar stacked,
            ymax=200000,
            ytick={0,25000,50000,75000,100000,125000,150000,175000,200000},
            yticklabels={0,,5,,10,,15,,20},
            scaled y ticks=base 10:-4]
            \addplot+[avail bar] table[y=avail_length]
                {\diamdistcomparisondatafolder/diam_dist_comparison_IGGIELGN.csv};
            \addplot+[approx bar] table[y=approx_length]
                {\diamdistcomparisondatafolder/diam_dist_comparison_IGGIELGN.csv};
            \node[stats label] at (axis description cs:0.98,0.98) {\dstatlength{igLength}};

        \nextgroupplot[title={}, ylabel={}, ybar stacked]
            \addplot+[avail bar] table[y=avail_length]
                {\diamdistcomparisondatafolder/diam_dist_comparison_thisDataset.csv};
            \addplot+[approx bar] table[y=approx_length]
                {\diamdistcomparisondatafolder/diam_dist_comparison_thisDataset.csv};
            \node[stats label] at (axis description cs:0.98,0.98) {\dstatlength{ogLength}};
        \end{groupplot}
        \node[anchor=south] at
            ($(group c1r1.north)!0.5!(group c2r1.north)+(0,0.5cm)$)
            {\pgfplotslegendfromname{diametercomparisonlegend}};
    \end{tikzpicture}
\ifdefined\diamdistcomparisonstandalone
\else
    \caption{Diameter distributions by pipeline arc count and total pipeline length for arcs with available and approximated values in IGGIELGN (left) and OpenGasGrid (right).}
    \label{fig:diam_dist_comparison}
\end{figure}
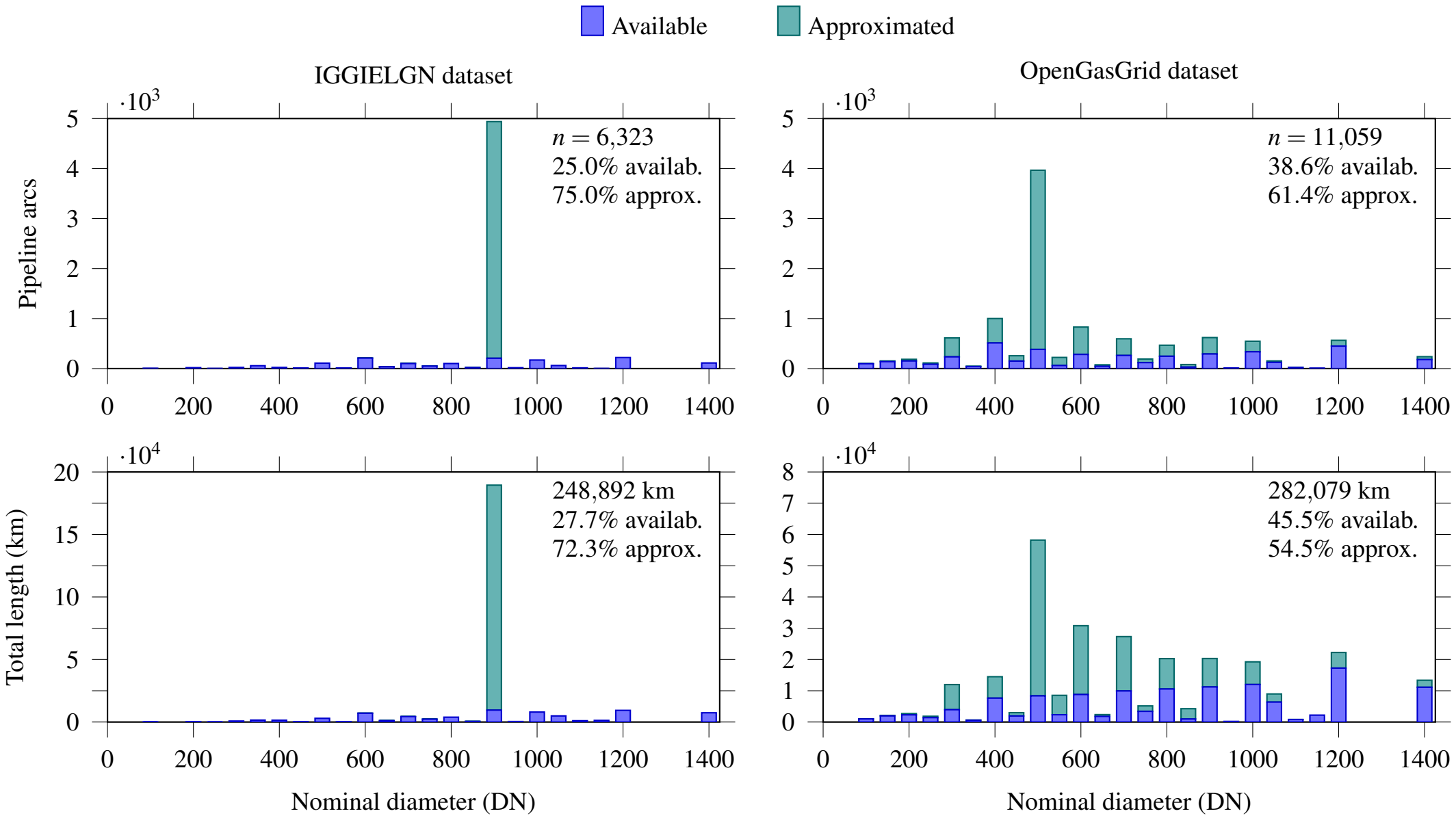
\fi

\subsubsection*{Operating pressure comparison}
For operating pressure, both datasets provide information at the pipeline level. However, IGGIELGN provides only upper operating pressure limits, whereas OpenGasGrid provides both upper and lower limits. Of the \num{6323} pipeline arcs in IGGIELGN, \num{936} (\qty{14.8}{\percent}) are assigned raw pressure data, \num{5291} (\qty{83.7}{\percent}) are approximated using the median, and \num{96} (\qty{1.5}{\percent}) using other heuristics.
In OpenGasGrid, upper operating pressure limits are available for \num{1636} (\qty{14.8}{\percent}) of the \num{11059} pipeline arcs, including \num{334} assigned from directly connected compressor stations. One implausible OSM value below the country-specific pressure range is discarded, and the remaining \num{9424} (\qty{85.2}{\percent}) arcs are approximated through rule-based assignment using country-specific pressure limits. Raw lower operating pressure limits are available for only \num{53} (\qty{0.5}{\percent}) arcs, while all remaining lower limits are approximated based on country-specific pressure limits (see~\hyperref[sec:Methods]{Methods}).


\providecommand{\pressurestats}[2]{%
  \pgfplotstableread[col sep=comma]{#2}\pstattable
  \gdef\pstatavail{0}\gdef\pstatapprox{0}%
  \pgfplotstableforeachcolumnelement{avail_units}\of\pstattable\as\pstatcell
    {\xdef\pstatavail{\fpeval{\pstatavail+\pstatcell}}}%
  \pgfplotstableforeachcolumnelement{approx_units}\of\pstattable\as\pstatcell
    {\xdef\pstatapprox{\fpeval{\pstatapprox+\pstatcell}}}%
  \expandafter\xdef\csname pstat@#1@n\endcsname
    {\fpeval{\pstatavail+\pstatapprox}}%
  \expandafter\xdef\csname pstat@#1@avail\endcsname
    {\fpeval{round(100*\pstatavail/(\pstatavail+\pstatapprox),1)}}%
  \expandafter\xdef\csname pstat@#1@approx\endcsname
    {\fpeval{100-\csname pstat@#1@avail\endcsname}}%
}
\providecommand{\pstat}[2]{\csname pstat@#1@#2\endcsname}
\providecommand{\pstatlabel}[2]{%
  Size #2 \\
  $n=\pgfmathprintnumber[fixed,precision=0,1000 sep={\mathord{,}}]{\pstat{#1}{n}}$ \\
  \pgfmathprintnumber[fixed,fixed zerofill,precision=1]{\pstat{#1}{avail}}\% availab. \\
  \pgfmathprintnumber[fixed,fixed zerofill,precision=1]{\pstat{#1}{approx}}\% approx.%
}

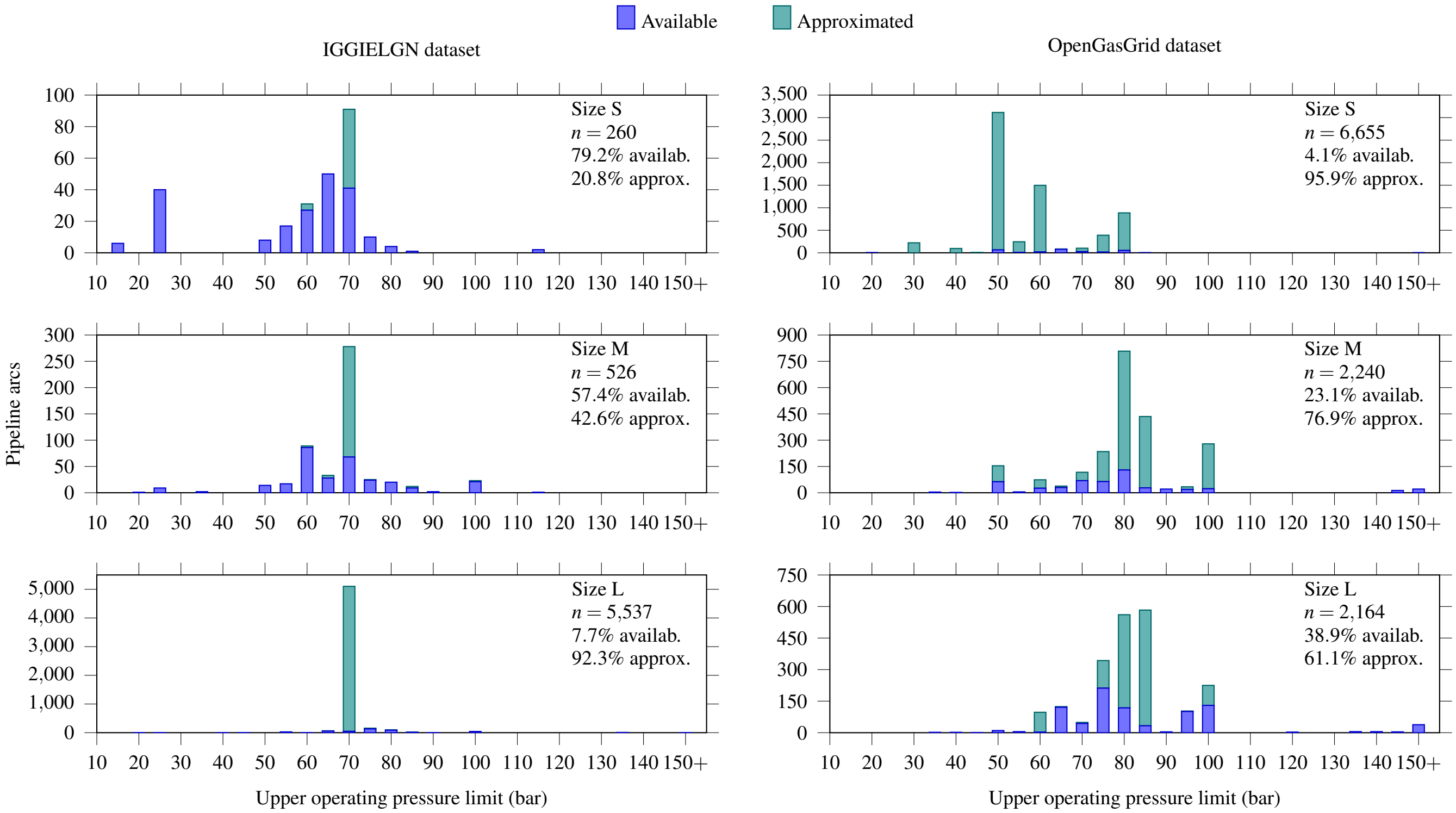
\begin{figure}[!t]
    \centering
    \pressurestats{igS}{data/validation/pressure_dist_IGGIELGN_S.csv}%
    \pressurestats{igM}{data/validation/pressure_dist_IGGIELGN_M.csv}%
    \pressurestats{igL}{data/validation/pressure_dist_IGGIELGN_L.csv}%
    \pressurestats{ogS}{data/validation/pressure_dist_thisDataset_S.csv}%
    \pressurestats{ogM}{data/validation/pressure_dist_thisDataset_M.csv}%
    \pressurestats{ogL}{data/validation/pressure_dist_thisDataset_L.csv}%
    \tikzset{
        avail bar/.style={fill=blue!55, draw=blue!80!black, mark=none},
        approx bar/.style={fill=teal!60, draw=teal!80!black, mark=none, /pgf/bar shift=0pt},
        stats label/.style={anchor=north east, align=left, font=\scriptsize,
                            inner sep=1pt, fill=none},
    }%
    \begin{tikzpicture}
        \begin{groupplot}[
            group style={group size=2 by 3, horizontal sep=1.5cm, vertical sep=1cm},
            width=9cm,
            height=3.5cm,
            ybar stacked,
            /pgf/bar width=4pt,
            xmin=10,
            xmax=155,
            xtick={10,20,30,40,50,60,70,80,90,100,110,120,130,140,150},
            xticklabels={10,20,30,40,50,60,70,80,90,100,110,120,130,140,$150+$},
            ymin=0,
            xlabel={Upper operating pressure limit (bar)},
            xticklabel style={font=\scriptsize},
            tick label style={font=\scriptsize},
            label style={font=\scriptsize},
            axis line style={black},
            tick style={black},
            tick align=outside,
            grid=none,
            enlargelimits=false,
            table/col sep=comma,
            table/x=bin_mid_bar,
        ]
            \nextgroupplot[
                xlabel={},
                ymax=100,
                ytick={0,20,40,60,80,100},
                legend to name=pressurecomparisonlegend,
                legend columns=2,
                legend style={
                    draw=none,
                    font=\scriptsize,
                    /tikz/every even column/.append style={column sep=0.6cm}
                },
                legend cell align=left,
            ]
                \addplot+[avail bar] table[y=avail_units]
                    {data/validation/pressure_dist_IGGIELGN_S.csv};
                \addlegendentry{Available}
                \addplot+[approx bar] table[y=approx_units]
                    {data/validation/pressure_dist_IGGIELGN_S.csv};
                \addlegendentry{Approximated}
                \node[stats label] at (axis description cs:0.98,0.98) {\pstatlabel{igS}{S}};

            \nextgroupplot[
                xlabel={},
                ylabel={},
                ymax=3500,
                ytick={0,500,1000,1500,2000,2500,3000,3500},
            ]
                \addplot+[avail bar] table[y=avail_units]
                    {data/validation/pressure_dist_thisDataset_S.csv};
                \addplot+[approx bar] table[y=approx_units]
                    {data/validation/pressure_dist_thisDataset_S.csv};
                \node[stats label] at (axis description cs:0.98,0.98) {\pstatlabel{ogS}{S}};

            \nextgroupplot[
                xlabel={},
                ylabel={Pipeline arcs},
                ymax=300,
                ytick={0,50,100,150,200,250,300},
            ]
                \addplot+[avail bar] table[y=avail_units]
                    {data/validation/pressure_dist_IGGIELGN_M.csv};
                \addplot+[approx bar] table[y=approx_units]
                    {data/validation/pressure_dist_IGGIELGN_M.csv};
                \node[stats label] at (axis description cs:0.98,0.98) {\pstatlabel{igM}{M}};

            \nextgroupplot[
                xlabel={},
                ylabel={},
                ymax=900,
                ytick={0,150,300,450,600,750,900},
            ]
                \addplot+[avail bar] table[y=avail_units]
                    {data/validation/pressure_dist_thisDataset_M.csv};
                \addplot+[approx bar] table[y=approx_units]
                    {data/validation/pressure_dist_thisDataset_M.csv};
                \node[stats label] at (axis description cs:0.98,0.98) {\pstatlabel{ogM}{M}};

            \nextgroupplot[
                ymax=5500,
                ytick={0,1000,2000,3000,4000,5000},
            ]
                \addplot+[avail bar] table[y=avail_units]
                    {data/validation/pressure_dist_IGGIELGN_L.csv};
                \addplot+[approx bar] table[y=approx_units]
                    {data/validation/pressure_dist_IGGIELGN_L.csv};
                \node[stats label] at (axis description cs:0.98,0.98) {\pstatlabel{igL}{L}};

            \nextgroupplot[
                ylabel={},
                ymax=750,
                ytick={0,150,300,450,600,750},
            ]
                \addplot+[avail bar] table[y=avail_units]
                    {data/validation/pressure_dist_thisDataset_L.csv};
                \addplot+[approx bar] table[y=approx_units]
                    {data/validation/pressure_dist_thisDataset_L.csv};
                \node[stats label] at (axis description cs:0.98,0.98) {\pstatlabel{ogL}{L}};
        \end{groupplot}

        \node[anchor=south, font=\scriptsize]
            at ([yshift=0.35cm]group c1r1.north) {IGGIELGN dataset};
        \node[anchor=south, font=\scriptsize]
            at ([yshift=0.35cm]group c2r1.north) {OpenGasGrid dataset};
        \node[anchor=south] at
            ($(group c1r1.north)!0.5!(group c2r1.north)+(0,0.5cm)$)
            {\pgfplotslegendfromname{pressurecomparisonlegend}};
    \end{tikzpicture}
    \caption{Upper operating pressure limit distributions by pipeline arc count and size category for arcs with available and approximated values in IGGIELGN (left) and OpenGasGrid (right).}
    \label{fig:pressure_dist_comparison}
\end{figure}

Figure~\ref{fig:pressure_dist_comparison} shows the distributions of upper operating pressure limits in IGGIELGN and OpenGasGrid, grouped by pipeline size category. For IGGIELGN, the size categories are inferred from the reported diameters, as they are not provided in the dataset. Pressure limits of \qty{150}{\bar} and above are grouped together. Similar to the diameter approximation, the median assigns an upper operating pressure limit of \qty{70}{\bar} to \num{5291} (\qty{83.7}{\percent}) arcs in IGGIELGN. In contrast, the rule-based assignment using country-specific pressure limits, complemented by compressor station data, yields a more differentiated distribution of upper operating pressure limits in OpenGasGrid, which reflects the country-level pressure limits compiled through an internet survey (Table~\ref{tab:pressure_limits}). Unlike for diameters, the accuracy of the approximated pressure limits cannot be quantified, as the few available raw values are insufficient for a meaningful evaluation. Nevertheless, by providing both upper and lower operating pressure limits for all arcs and transferring them to the nodal level, OpenGasGrid supports more detailed gas flow models, including steady-state models, rather than being limited to simplified transport models.

\subsubsection*{Capacity comparison}
Beyond the pipeline attributes length, diameter, and upper operating pressure limit, the IGGIELGN dataset provides maximum flow capacity values (\unit{\mega\meter\cubed/\day}), which can be used to bound the maximum gas flow in simplified gas flow models, i.e., transport models. Of the \num{6323} pipeline arcs, \num{118} (\qty{1.9}{\percent}) have capacity values available from raw data, \num{5066} (\qty{80.1}{\percent}) use the global median as an estimator, and \num{1139} (\qty{18.0}{\percent}) use other heuristics.

However, following standard assumptions in the gas flow modeling literature~\cite{Koch2015,Lenz2021,Klatzer2026ISGT}, the maximum gas flow (\unit{\kilogram/\second}) can be derived from the pipeline's technical characteristics: length, diameter, roughness, upper and lower operating pressure limits, and the speed of sound in the gas (see~\hyperref[sec:Usage]{Usage Notes}). Thus, maximum gas flow can be calculated directly from these parameters rather than approximated independently.

Figure~\ref{fig:capacity} compares the maximum gas flow implied by the approximated capacity values provided by IGGIELGN with the physics-based maximum gas flow calculated as a function of pipeline length. Both quantities are expressed in \unit{\mega\meter\cubed/\hour}. The figure considers DN900 pipelines up to \qty{150}{\kilo\meter} long, with an upper pressure limit of \qty{70}{\bar}, the most frequent diameter--pressure combination in IGGIELGN, assigned to \qty{4705}{} (\qty{74.41}{\percent}) of all pipeline arcs. The physics-based maximum gas flow curve assumes a speed of sound in gas of \(c=\qty{400}{\meter/\second}\), a pipeline roughness of \(k=\qty{0.00001}{\meter}\), and inlet and outlet gas pressures of \qty{70}{\bar} and \qty{40}{\bar}, respectively. The mass flow rates are converted to volumetric flow rates using representative natural gas properties.
The comparison shows that the maximum gas flow implied by the majority of the approximated IGGIELGN capacity values substantially exceeds the physics-based maximum and does not reflect its dependence on pipeline length. Using these capacity values can therefore substantially overestimate maximum gas flow in ESOMs.

\begingroup

\providecommand{\capacitydatapath}{data/validation/max_cap.csv}

\newcount\capacitymarkercount
\capacitymarkercount=0

\newcommand{\capacitysoundspeed}{400}
\newcommand{\capacitydiametermm}{900}
\newcommand{\capacityroughnessm}{0.00001}
\newcommand{\capacitypressuremaxbar}{70}
\newcommand{\capacitypressureminbar}{40}
\newcommand{\capacitylengthminkm}{0}
\newcommand{\capacitylengthmaxkm}{150}
\newcommand{\capacityflowmax}{3000000}
\newcommand{\capacitysampleminkm}{0.1}
\newcommand{\capacitymethanemolpercent}{97.231}
\newcommand{\capacitynitrogenmolpercent}{0.430}
\newcommand{\capacityethanemolpercent}{1.309}
\newcommand{\capacitypropanemolpercent}{1.031}
\newcommand{\capacityreferencetemperatureK}{273.15}
\newcommand{\capacityreferencepressurebar}{1.01325}
\newcommand{\capacitytemperatureK}{283.15}
\newcommand{\capacityreferenceZ}{1}
\newcommand{\capacityoperatingZ}{1}
\newcommand{\capacitydensitypressurebar}[2]{((#1+#2)/2)}

\pgfmathsetmacro{\capacitymolarmass}{
    (\capacitymethanemolpercent*16.0425
    +\capacitynitrogenmolpercent*28.0134
    +\capacityethanemolpercent*30.0690
    +\capacitypropanemolpercent*44.0956)
    /(\capacitymethanemolpercent+\capacitynitrogenmolpercent
    +\capacityethanemolpercent+\capacitypropanemolpercent)
}
\pgfmathsetmacro{\capacityreferencedensity}{
    100*\capacityreferencepressurebar*\capacitymolarmass
    /(\capacityreferenceZ*8.314462618*\capacityreferencetemperatureK)
}

\newcommand{\capacitycurve}[5][]{%
    \pgfmathsetmacro{\capacitymeanpressure}{\capacitydensitypressurebar{#4}{#5}}%
    \pgfmathsetmacro{\capacitydensity}{
        \capacityreferencedensity
        *(\capacitymeanpressure/\capacityreferencepressurebar)
        *(\capacityreferencetemperatureK/\capacitytemperatureK)
        *(\capacityreferenceZ/\capacityoperatingZ)
    }%
    \addplot+[#1, solid, mark=none, forget plot] {
        (3600/\capacitydensity)*sqrt(
            ((#4*100000)^2-(#5*100000)^2)
            / (
                \capacitysoundspeed^2
                * (2*ln((#2/1000)/#3)/ln(10)+1.138)^(-2)
                * (x*1000)
                / (4*(#2/1000)*(pi*(#2/1000)^2/4)^2)
            )
        )
    };
    \ifcsname capacityscatter#2-#4\endcsname
    \else
        \expandafter\def\csname capacityscatter#2-#4\endcsname{}%
        \addplot[
            #1,
            only marks,
            mark=x,
            mark size=1.2pt,
            mark options={line width=0.5pt,solid,fill=none,draw opacity=0.5},
            forget plot,
            restrict expr to domain={
                (\thisrow{diam}==#2) && (\thisrow{max_press}==#4)
            }{1:1},
            restrict x to domain=\capacitylengthminkm:\capacitylengthmaxkm,
            x filter/.append code={
                \begingroup
                \pgfkeys{/pgf/fpu=false}%
                \pgfmathparse{
                    (\thisrow{diam}==#2) && (\thisrow{max_press}==#4)
                    && (\thisrow{length}>=\capacitylengthminkm)
                    && (\thisrow{length}<=\capacitylengthmaxkm)
                }%
                \ifdim\pgfmathresult pt>0pt
                    \global\advance\capacitymarkercount by1
                \fi
                \endgroup
            },
            unbounded coords=discard,
            filter discard warning=false,
        ] table[
            col sep=semicolon,
            x=length,
            y expr=\thisrow{max_cap}*1000000,
        ] {\capacitydatapath};
    \fi
}

\ifdefined\capacitystandalone
\else
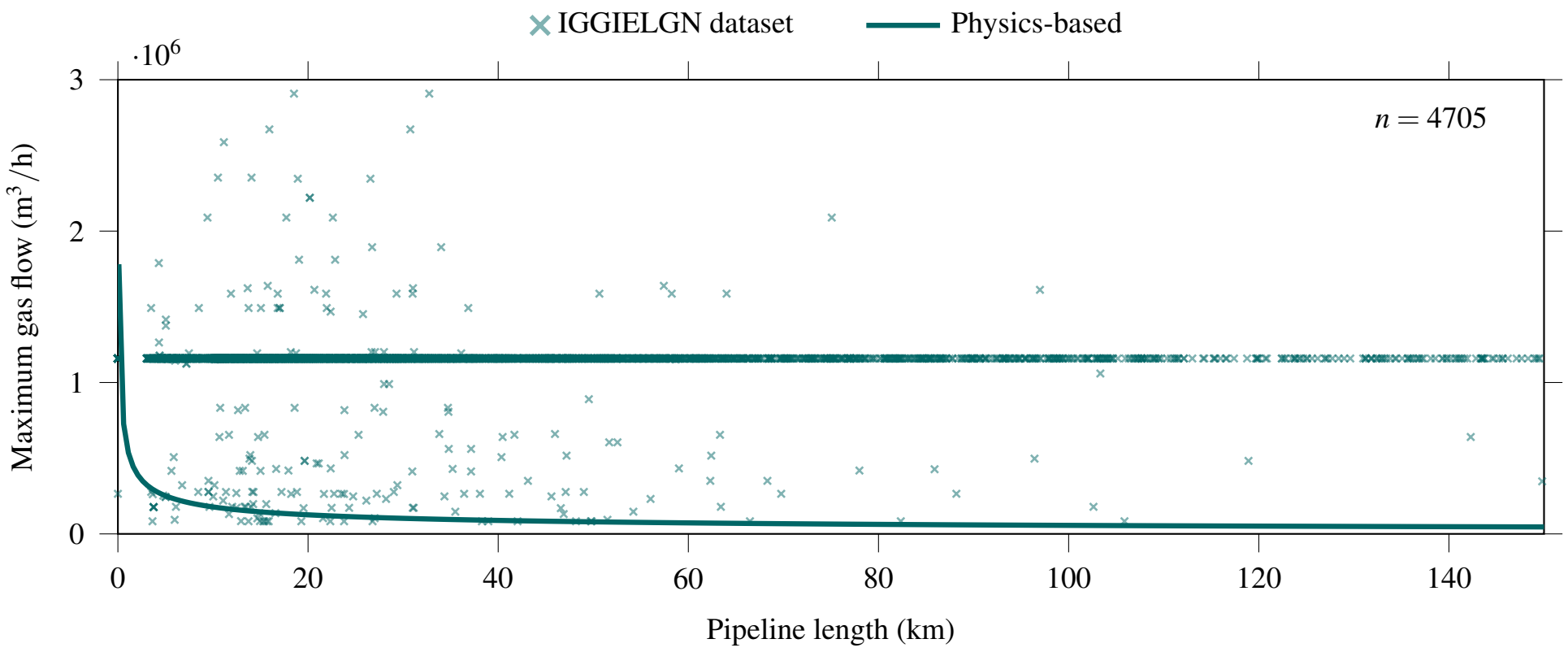
\begin{figure}[!t]
    \centering
\fi
    \begin{tikzpicture}
        \begin{axis}[
            width=0.75\textwidth,
            height=0.3\textwidth,
            xmin=\capacitylengthminkm,
            xmax=\capacitylengthmaxkm,
            ymin=0,
            ymax=\capacityflowmax,
            domain=\capacitysampleminkm:\capacitylengthmaxkm,
            samples=300,
            xlabel={Pipeline length (km)},
            ylabel={Maximum gas flow ($\mathrm{m^3/h}$)},
            scaled x ticks=false,
            scaled y ticks=base 10:-6,
            tick align=outside,
            tick style={black},
            axis line style={black},
            tick label style={font=\scriptsize},
            label style={font=\scriptsize},
            grid=none,
            every axis plot/.append style={line width=1.2pt},
            legend columns=2,
            legend style={
                at={(0.5,1.05)},
                anchor=south,
                font=\scriptsize,
                draw=none,
                fill=none,
                cells={anchor=west},
                /tikz/every even column/.append style={column sep=0.5cm},
            },
        ]
            \addlegendimage{teal!80!black, only marks, mark=x, mark size=3pt, mark options={line width=1pt, solid, fill=none, draw opacity=0.5}}
            \addlegendentry{IGGIELGN dataset}
            \capacitycurve[teal!80!black]        {900}{0.00001}{70}{40}
            \addlegendimage{teal!80!black, solid, mark=none, line width=1.2pt}
            \addlegendentry{Physics-based}
            \node[
                anchor=north east,
                font=\scriptsize,
                inner sep=3pt,
                fill=white,
            ] at (axis description cs:0.97,0.97)
                {$n=\number\capacitymarkercount$};
        \end{axis}
    \end{tikzpicture}
\ifdefined\capacitystandalone
\else
    \caption{Maximum gas flow capacities reported in IGGIELGN compared with physics-based maximum gas flow as a function of pipeline length, calculated according to the Usage Notes.}
    \label{fig:capacity}
\end{figure}
\fi

\endgroup

\subsubsection*{Limitations}
The validation of gas infrastructure datasets is challenging due to the lack of comprehensive ground-truth data. Centrally compiled pipeline lengths are only available at the country level, and definitions of transmission pipelines differ across countries. Moreover, as detailed topological information is rarely published, assumptions are necessary for route intersections, which may overestimate physical interconnections, as well as for the internal routing of compressor stations and the connections between parallel loops (see~\hyperref[sec:Methods]{Methods}). For diameters, cross-validation and the sensitivity analysis (Table~\ref{tab:information_levels}) provide a strong indication of the approximation quality, especially in comparison to the global median predominantly used in IGGIELGN, yet this indication is limited to the arcs with known diameters. For operating pressure limits, raw data are too scarce to quantify the accuracy of approximated values, which is why the provenance attributes indicate the origin of each value. To overcome these limitations, the open and automated workflow allows newly published data to be readily incorporated. The dataset and its validation can thus be continuously improved, supporting the planning of an integrated energy system towards decarbonization.

\clearpage
\phantomsection
\section*{Usage Notes}
\label{sec:Usage}
In energy system modeling, pipeline gas flow can be represented at different levels of technical detail and temporal dynamics. This section provides users of the OpenGasGrid dataset with a starting point for gas flow modeling in ESOMs by introducing three formulations commonly found in the literature: dynamic, steady-state, and transport models.

Following standard assumptions in the literature~\cite{Koch2015,Lenz2021,Raheli2025,Klatzer2026ISGT}, pipeline gas flow in ESOMs is commonly modeled assuming horizontal pipes and isothermal conditions using a system of nonlinear partial differential equations (PDEs) describing conservation of momentum~\eqref{eqn:Momentum} and mass~\eqref{eqn:Mass},
\begin{subequations}
\label{eqn:PDEs}
\begin{align}
    \frac{\partial p}{\partial x} + \frac{c^2 \lambda }{2DA^2} \frac{f |f|}{p} = 0,
    \label{eqn:Momentum} \\
     \frac{\partial p}{\partial t} \frac{A}{c^2} + \frac{\partial f}{\partial x} = 0,
    \label{eqn:Mass}
\end{align} 
\end{subequations}
where~$x$ and~$t$ denote space and time, and the unknowns are the gas flow~$f$ (\unit{\kg/\second}) and gas pressure~$p$ (\unit{\Pa}). The parameters~$D$ (\unit{\meter}) and~$A$ (\unit{\meter\squared}) represent the pipeline diameter and cylindrical cross section, while~$c$ denotes the speed of sound in the gas. The friction factor~$\lambda$ accounts for friction-induced pressure losses and is commonly approximated using the Nikuradse formula~\cite{Nikuradse1950}. Finally, $|\cdot|$ denotes the absolute value.

For use in ESOMs, the PDEs are discretized in space and time using spatial and temporal step sizes of $\Delta x=x_1 - x_0$ (\unit{\meter}) and $\Delta t=t_1 - t_0$ (\unit{\second}), respectively. The discretized momentum~\eqref{eqn:MomentumDisc} and mass balance~\eqref{eqn:MassDisc} equations are given by
\begin{subequations}
\label{eqn:DiscPDEs}
\begin{align}
p^2_{t_1,x_1} - p^2_{t_1,x_0} + \frac{c^2 \lambda \Delta x}{DA^2}\ \Big(\frac{ f_{t_1,x_0} + f_{t_1,x_1}}{2} \Big) \Big|\frac{f_{t_1,x_0} + f_{t_1,x_1}}{2}\Big| = 0,
\label{eqn:MomentumDisc} \\
 p_{t_1,x_0} + p_{t_1,x_1} - p_{t_0,x_0} - p_{t_0,x_1} + \frac{2c^2\Delta t}{A \Delta x} \Big( f_{t_1,x_1} - f_{t_1,x_0} \Big) = 0.
\label{eqn:MassDisc}
\end{align} 
\end{subequations}

The discretized PDEs~\eqref{eqn:DiscPDEs} yield the \textit{dynamic model}, which captures the pressure--flow relation~\eqref{eqn:MomentumDisc} and the pipeline's capacity for short-term gas storage, referred to as linepack, through the mass balance equation~\eqref{eqn:MassDisc}.
The dynamic model can be simplified to the \textit{steady-state model} by assuming stationary gas flow, i.e., inflow $f_{t_1,x_0}$ equals outflow $f_{t_1,x_1}$, and omitting the mass balance equation~\eqref{eqn:MassDisc}. The resulting steady-state model is given by
\begin{align}
p^2_{t,x_1} - p^2_{t,x_0} + \frac{c^2 \lambda \Delta x}{DA^2}\ f_{t} \Big|f_{t}\Big| = 0.
\label{eqn:MomentumDiscSteady}
\end{align}

A further simplification yields the \textit{transport model}, in which the explicit pressure--flow relationship~\eqref{eqn:MomentumDiscSteady} is omitted and gas flow is instead bounded by its maximum capacity $\overline{F}$. This capacity is derived from the maximum allowable pressure difference across the pipeline and is given by 
\begin{align}
\overline{F}=\sqrt{\frac{\overline{P}^2 - \underline{P}^2}{R}}, \quad R:=\frac{c^2 \lambda \Delta x}{DA^2},
\label{eqn:MomentumDiscTransport}
\end{align} 
where $\overline{P}, \underline{P}$ denote predefined upper and lower pipeline pressure limits, respectively, and $R$ condenses the pipeline parameters. The resulting flow bounds are $-\overline{F}\leq f_{t} \leq \overline{F}$.

\section*{Data Availability}
\label{sec:DataAvail}
The OpenGasGrid dataset (v0.1) presented in this paper and the input data bundle to reconstruct it are publicly available on Zenodo
(\href{https://doi.org/10.5281/zenodo.24751862}{doi.org/10.5281/zenodo.24751862}) under the ODbL 1.0 license.

\section*{Code Availability}
\label{sec:CodeAvail}
The code to generate the dataset is available on the OpenGasGrid GitHub (\href{https://github.com/IEE-TUGraz/OpenGasGrid/tree/v0.1}{github.com/IEE-TUGraz/OpenGasGrid/tree/v0.1}) under the MIT license.

\section*{Funding}
\label{sec:Funding}
This work is part of the project iKlimEt (FO999910627), which has received funding in the framework of ”Energieforschung”, a research and technology program of the Klima- und Energiefonds.

\section*{Use of AI tools}
\label{sec:AI}
During the development of the OpenGasGrid workflow, GitHub Copilot, supported by Claude Sonnet 4.5, Claude Sonnet 4.6, and GPT-5.1 Codex, and Claude Code (Anthropic), supported by Claude Opus 5.5, were used to assist with writing and refactoring code, drafting the software documentation, and language editing of the manuscript. All AI-assisted output was reviewed, tested, and validated by the authors. All methodological choices, data processing decisions, analyses, and conclusions were made by the authors, who remain accountable for them.

\section*{Figures \& Tables}

\begin{table}[h]
\centering
\footnotesize
\renewcommand{\arraystretch}{1.0}
\caption{List of relevant PDF-Layers and corresponding information.}
\begin{tabular}{ll}
\hline
\textbf{Layer} & \textbf{Information} \\
\hline
Pipelines\_Small    & Pipeline segments with a nominal diameter $\mathrm{DN} < 600$             \\
Pipelines\_Medium   & Pipeline segments with a nominal diameter $600 \leq \mathrm{DN} < 900$    \\
Pipelines\_Large    & Pipeline segments with a nominal diameter $\mathrm{DN} \geq 900$          \\
Points              & Contains border points and other important geographical points            \\
Storages            & Geographical locations of storage units                                   \\
AT\_New             & Pipeline-Layer which contains Austrian pipelines                          \\
HU\_222             & Contains some Hungarian pipelines                                         \\
HU-RO               & Contains some pipelines in Hungary and Romania                            \\
Slovenia2024        & Added detailed pipelines in Slovenia                                      \\
Terranets\_PL       & Addition of some pipelines in Poland                                      \\
TTAGG               & Trans Austria Gas pipeline (TAG)                                          \\
BORDERS             & National borders of European countries                                    \\
SHORES              & Contains coastal borders of European countries                           \\
LANDMASS            & Contains coastlines of countries                                          \\
\hline
\end{tabular}
\label{tab:PDF_Layers}
\end{table}

\begin{figure}[htbp]
\centering
\scriptsize
\begin{minipage}{0.67\linewidth}
\begin{Verbatim}[frame=single,framesep=2mm]
[out:json][timeout:300];
(
  way["man_made"="pipeline"]["substance"="gas"](27,-11,72,59);
  relation["man_made"="pipeline"]["substance"="gas"](27,-11,72,59);
);
out body;
>;
out skel qt;
\end{Verbatim}
\end{minipage}
\caption{Overpass Turbo query for OSM gas pipelines.}
\label{fig:OSMQuery}
\end{figure}
\begin{table}[h]
\centering
\footnotesize
\renewcommand{\arraystretch}{1.25}
\caption{Description and definition of similarity score components. Distances and lengths are in \qty{}{\kilo\meter}.}
\begin{tabular}{p{11.2cm} l}
\hline
\textbf{Description} & \textbf{Definition}\\
\hline
\textit{Shape similarity}. Measures the geometric similarity of a candidate route $r$ and the evaluated pipeline geometry based on the bidirectional mean nearest-neighbor distance between their equidistantly sampled points, $D_{r}^{\mathrm{shape}} := \frac{1}{2}\big(D_{r}^{a\rightarrow b} + D_{r}^{b\rightarrow a}\big)$, normalized by the reference length $L_{r}^{\mathrm{ref}} := \max\big(\min\big(L^{\mathrm{geometry}}, \sum_{a\in\mathcal{A}_{r}} L_a\big), 0.5\big)$, i.e., the length of the shorter of the evaluated pipeline geometry and the candidate route, but at least \qty{0.5}{\kilo\meter}.
& $S_{r}^{\mathrm{shape}} := \exp\Big(-\frac{1}{0.2} \cdot \frac{D_{r}^{\mathrm{shape}}}{L_{r}^{\mathrm{ref}}}\Big) \quad\forall r\in\mathcal{R}$ \\
\textit{Bearing similarity}. Measures the agreement in the overall direction of a candidate route $r$ and the evaluated pipeline geometry, based on the angular difference between their global bearings, $\Delta\theta_{r} :=|\theta^{\mathrm{geometry}} - \theta_{r}|$.
& $S_{r}^{\mathrm{bearing}} := \frac{1 + \cos{(\Delta\theta_{r})}}{2} \quad\forall r\in\mathcal{R}$ \\
\textit{Length similarity}. Compares the total length $\sum_{a\in\mathcal{A}_{r}} L_a$ of a candidate route $r$ with the length of the evaluated pipeline geometry, $L^{\mathrm{geometry}}$.
& $S_{r}^{\mathrm{length}} := \exp\Big(-\Big|\ln{\Big(\frac{\sum_{a\in\mathcal{A}_{r}} L_a}{L^{\mathrm{geometry}}}}\Big)\Big|\Big) \quad\forall r\in\mathcal{R}$ \\
\textit{Snap similarity}. Measures the mean distance $D_{r}^{\mathrm{snap}}$ required to snap the two endpoints of the evaluated pipeline geometry onto a candidate route $r$, normalized by the reference length $L_{r}^{\mathrm{ref}}$.
& $S_{r}^{\mathrm{snap}} := \exp\Big(-\frac{1}{0.15} \cdot \frac{D_{r}^{\mathrm{snap}}}{L_{r}^{\mathrm{ref}}}\Big) \quad\forall r\in\mathcal{R}$ \\
\hline
\end{tabular}
\label{tab:similarity_metrics}
\end{table}
\footnotesize
\renewcommand{\arraystretch}{1.0}
\newcommand{\EngineeredFeatureFilter}[2]{%
  \ifnum\value{csvinputline}>6\relax
    \ifdim\csvcoliii pt<0.01pt #2\else #1\fi
  \else
    #2%
  \fi
}
\newcommand{\EngineeredFeatureRows}{}
\begingroup
\catcode`\%=12
\gdef\EngineeredStripWeight#1
\endgroup
\def\EngineeredStripLeadingQuote"#1\EngineeredStop{#1}
\def\EngineeredStripTrailingQuote#1"#2\EngineeredStop{#1}
\newcommand{\EngineeredJoinDescription}[3]{%
  \ifnum#3>5\relax
    \EngineeredStripLeadingQuote#1\EngineeredStop; %
    \EngineeredStripTrailingQuote#2\EngineeredStop
  \else
    #1%
  \fi
}
\begin{filecontents*}{data/tab_engineered_features.csv}
Full-network diameter approximation;ExtraTrees Classifier + FE;;;
Training;"All known-diameter segments; no cross-validation averages";;;
Weight definition;ExtraTrees impurity-based feature importance (MDI);;;
Scope;All encoded model features, including zero importance;;;
Status;Fitted;;;
Rank;Feature;Importance;Weight (%);Description
1;nuts3_end_diameter_median;0.048289;4.83%;"Median of diameters in the end NUTS-3 region in mm; training data only."
2;nuts3_start_diameter_median;0.046807;4.68%;"Median of diameters in the start NUTS-3 region in mm; training data only."
3;nuts3_combined_diameter_mean;0.032273;3.23%;"Average of the start- and end-region mean diameters in mm; training data only."
4;nuts3_end_diameter_mean;0.031146;3.11%;"Mean of diameters in the end NUTS-3 region in mm; training data only."
5;nuts3_start_diameter_mean;0.029385;2.94%;"Mean of diameters in the start NUTS-3 region in mm; training data only."
6;center_longitude;0.028829;2.88%;Mean longitude of all geometry points.
7;start_longitude;0.028783;2.88%;Longitude at the segment start in degrees.
8;end_longitude;0.028495;2.85%;Longitude at the segment end in degrees.
9;size_diameter_mean;0.027967;2.80%;"Mean of diameters in the same size class in mm; training data only."
10;center_latitude;0.027914;2.79%;Mean latitude of all geometry points.
11;start_latitude;0.027645;2.76%;Latitude at the segment start in degrees.
12;end_latitude;0.027349;2.73%;Latitude at the segment end in degrees.
13;size_diameter_median;0.026003;2.60%;"Median of diameters in the same size class in mm; training data only."
14;nuts3_start_encoded;0.023545;2.35%;"Numeric category code for the NUTS-3 region at the start; no ordinal meaning."
15;nuts3_end_encoded;0.022042;2.20%;"Numeric category code for the NUTS-3 region at the end; no ordinal meaning."
16;size_S;0.020776;2.08%;"1 if the pipeline belongs to size class S; otherwise 0."
17;size_M;0.020545;2.05%;"1 if the pipeline belongs to size class M; otherwise 0."
18;size_L;0.019701;1.97%;"1 if the pipeline belongs to size class L; otherwise 0."
19;chain_diameter_median_weighted;0.018148;1.81%;Median of known diameters in the pipeline corridor (mm), multiplied by corridor weight.
20;chain_diameter_mean_weighted;0.017427;1.74%;Mean of known diameters in the pipeline corridor (mm), multiplied by corridor weight.
21;country_start_diameter_median;0.017347;1.73%;"Median of diameters in the start country in mm; training data only."
22;country_end_diameter_median;0.016535;1.65%;"Median of diameters in the end country in mm; training data only."
23;neighbor_max_diameter;0.013962;1.40%;Maximum of known diameters in mm among directly neighboring segments.
24;country_start_diameter_mean;0.013480;1.35%;"Mean of diameters in the start country in mm; training data only."
25;country_end_diameter_mean;0.012649;1.26%;"Mean of diameters in the end country in mm; training data only."
26;country_start_encoded;0.011320;1.13%;"Numeric category code for the country at the start; no ordinal meaning."
27;country_end_encoded;0.011093;1.11%;"Numeric category code for the country at the end; no ordinal meaning."
28;max_pagerank;0.010824;1.08%;Larger PageRank centrality of the two endpoint nodes in the network.
29;direction_lon;0.010798;1.08%;End longitude minus start longitude.
30;neighbor_min_diameter;0.010397;1.04%;Minimum of known diameters in mm among directly neighboring segments.
31;direction_lat;0.010309;1.03%;End latitude minus start latitude.
32;avg_pagerank;0.010308;1.03%;Mean PageRank centrality of the two endpoint nodes in the network.
33;neighbor_median_diameter;0.009964;1.00%;Median of known diameters in mm among directly neighboring segments.
34;chain_straightness_weighted;0.009865;0.99%;Corridor straight-line distance / corridor length (capped at 5), multiplied by corridor weight.
35;chain_n_segments_weighted;0.009808;0.98%;Number of segments in the detected pipeline corridor multiplied by corridor weight.
36;longitude_range;0.009777;0.98%;Difference between the maximum and minimum longitude along the pipeline.
37;latitude_range;0.009701;0.97%;Difference between the maximum and minimum latitude along the pipeline.
38;start_pagerank;0.009379;0.94%;PageRank centrality of the start node in the network.
39;end_pagerank;0.009209;0.92%;PageRank centrality of the end node in the network.
40;chain_total_len_km_weighted;0.008995;0.90%;Total corridor length in km multiplied by corridor weight.
41;length_km;0.008900;0.89%;Stored pipeline segment length in km.
42;length_size_zscore;0.008850;0.89%;Length deviation from the size-class mean / standard deviation (at least 1 km).
43;haversine_km;0.008817;0.88%;Great-circle distance between endpoints in km.
44;calculated_length_km;0.008811;0.88%;Length calculated from coordinates as the sum of great-circle (haversine) distances between consecutive vertices.
45;chain_size_weight;0.008762;0.88%;"Corridor weight: L = 1, M = 0.5; no corridor assignment = 0."
46;length_country_zscore;0.008721;0.87%;Length deviation from the start-country mean / standard deviation (at least 1 km).
47;avg_bearing_change;0.008638;0.86%;Mean direction change between geometry sections in radians.
48;length_country_median_ratio;0.008632;0.86%;Segment length divided by the median length in the start country.
49;max_bearing_change;0.008615;0.86%;Maximum direction change between geometry sections in radians.
50;avg_degree;0.008290;0.83%;Mean number of connected segments at the two endpoint nodes.
51;route_complexity;0.008221;0.82%;Approximate pipeline length divided by the direct distance between endpoints.
52;coordinate_count;0.008063;0.81%;Number of coordinate points in the pipeline geometry.
53;neighbor_mean_diameter;0.007986;0.80%;Mean of known diameters in mm among directly neighboring segments.
54;max_degree;0.007840;0.78%;Larger number of connected segments at the two endpoint nodes.
55;min_degree;0.007786;0.78%;Smaller number of connected segments at the two endpoint nodes.
56;avg_clustering;0.007688;0.77%;Mean clustering coefficient of the endpoints: connectivity among their neighbors.
57;degree_ratio;0.007400;0.74%;Larger connection count divided by (smaller connection count + 1).
58;degree_asymmetry;0.007234;0.72%;Absolute difference between the connection counts of the endpoint nodes.
59;start_degree;0.006738;0.67%;Number of connected segments at the start node.
60;end_degree;0.006728;0.67%;Number of connected segments at the end node.
61;start_clustering;0.006608;0.66%;Clustering coefficient of the start node: connectivity among its neighbors.
62;same_nuts3;0.006320;0.63%;"1 if the NUTS-3 entries at both endpoints match; otherwise 0."
63;end_clustering;0.005970;0.60%;Clustering coefficient of the end node: connectivity among its neighbors.
64;hop2_median_diameter;0.004596;0.46%;Median of known diameters in mm among second-hop neighbors, excluding direct neighbors.
65;chain_is_endpoint_weighted;0.003906;0.39%;Indicator for an end segment of the corridor multiplied by corridor weight.
66;hop2_mean_diameter;0.003687;0.37%;Mean of known diameters in mm among second-hop neighbors, excluding direct neighbors.
67;neighbor_std_diameter;0.003569;0.36%;Standard deviation of known diameters in mm among directly neighboring segments.
68;hop2_std_diameter;0.003258;0.33%;Standard deviation of known diameters in mm among second-hop neighbors, excluding direct neighbors.
69;chain_pos_frac_weighted;0.003252;0.33%;Relative segment position in the corridor (0 to 1) multiplied by corridor weight.
70;chain_diameter_std_weighted;0.003251;0.33%;Standard deviation of known diameters in the pipeline corridor (mm), multiplied by corridor weight.
71;hop2_count_known;0.002504;0.25%;"Number of second-hop neighbors with a known training diameter; excluding direct neighbors."
72;neighbor_count_known;0.002249;0.22%;Number of directly neighboring segments with a known training diameter.
73;cross_border;0.001851;0.19%;"1 if the start and end countries differ; otherwise 0."
74;parallel_size_weight;0.001583;0.16%;"Parallel weight: L = 1, M = 0.5; no group assignment = 0."
75;parallel_count_weighted;0.001516;0.15%;Number of segments in the detected parallel group multiplied by parallel weight.
76;parallel_diameter_median_weighted;0.001481;0.15%;Median of known diameters in the parallel group (mm), multiplied by parallel weight.
77;parallel_diameter_mean_weighted;0.001402;0.14%;Mean of known diameters in the parallel group (mm), multiplied by parallel weight.
78;component_size;0.000815;0.08%;Number of junction nodes in the connected network component.
79;parallel_diameter_std_weighted;0.000670;0.07%;Standard deviation of known diameters in the parallel group (mm), multiplied by parallel weight.
80;nuts3_end_present;0.000000;0.00%;"1 if a NUTS-3 region entry is present at the end; otherwise 0."
81;nuts3_start_present;0.000000;0.00%;"1 if a NUTS-3 region entry is present at the start; otherwise 0."
\end{filecontents*}
\csvreader[
  no head,
  separator=semicolon,
  respect percent,
  respect underscore,
  filter test=\EngineeredFeatureFilter
]{data/tab_engineered_features.csv}{}{%
  \xappto\EngineeredFeatureRows{%
    \noexpand{\noexpand\detokenize{\csvcolii}}%
    & \noexpand\EngineeredStripWeight\csvcoliv\noexpand\EngineeredStop
    & \noexpand\EngineeredJoinDescription{\csvcolv}{\csvcolvi}{\number\value{csvcol}}\\
  }%
}
\begin{longtable}{@{}p{0.20\linewidth}r p{0.65\linewidth}@{}}
\caption{Features of the ExtraTrees classifier with feature engineering with a mean impurity-based importance of at least \qty{1}{\percent}, averaged over the ten cross-validation folds.}
\label{tab:engineered_features}\\
\toprule
\textbf{Features} & \textbf{Importance (\%)} & \textbf{Description} \\
\midrule
\endfirsthead
\toprule
\textbf{Features} & \textbf{Importance (\%)} & \textbf{Description} \\
\midrule
\endhead
\bottomrule
\endfoot
\EngineeredFeatureRows
\end{longtable}

\begin{table}[H]
\centering
\footnotesize
\renewcommand{\arraystretch}{1.15}
\caption{Selected country-level operating pressure limits used to approximate pipeline-level pressure limits.}
\label{tab:pressure_limits}
\begin{minipage}[t]{0.48\textwidth}
\raggedleft
\vspace{0pt}
\scriptsize
\setlength{\tabcolsep}{4pt}
\begin{tabular}{@{}cccc@{}}
\hline
\textbf{Country code} & \textbf{Upper limit} & \textbf{Intermediate limit} & \textbf{Lower limit} \\
& (\unit{\bar}) & (\unit{\bar}) & (\unit{\bar}) \\
\hline
AL  &  $\times$     &   $\times$    &  $\times$     \\
AT  &  68           &   43          &  30           \\
BA  &  $\times$     &   $\times$    &  $\times$     \\
BE  &  80           &   52          &  27           \\
BG  &  54           &   --          &  30           \\
CH  &  $\times$     &   $\times$    &  $\times$     \\
CZ  &  85           &   60          &  40           \\
DE  &  86           &   60          &  39           \\
DK  &  80           &   60          &  44           \\
EE  &  54           &   --          &  28           \\
ES  &  80           &   50          &  30           \\
FI  &  54           &   --          &  35           \\
FR  &  85           &   50          &  16           \\
GR  &  96           &   65          &  38           \\
HR  & 100           &   70          &  45           \\
HU  &  63           &   --          &  40           \\
IE  &  70           &   40          &  19           \\
IT  &  75           &   --          &  50           \\
\hline
\end{tabular}
\end{minipage}\hfill
\begin{minipage}[t]{0.48\textwidth}
\raggedright
\vspace{0pt}
\scriptsize
\setlength{\tabcolsep}{4pt}
\begin{tabular}{@{}cccc@{}}
\hline
\textbf{Country code} & \textbf{Upper limit} & \textbf{Intermediate limit} & \textbf{Lower limit} \\
& (\unit{\bar}) & (\unit{\bar}) & (\unit{\bar}) \\
\hline
LT  &  54           &   --          &  28           \\
LU  &  66           &   --          &  27           \\
LV  &  50           &   --          &  28           \\
MD  &  $\times$     &   $\times$    &  $\times$     \\
MK  &  $\times$     &   $\times$    &  $\times$     \\
NL  &  80           &   60          &  40           \\
NO  &  $\times$     &   $\times$    &  $\times$     \\
PL  &  84           &   --          &  60           \\
PT  &  85           &   50          &  20           \\
RO  &  63           &   --          &  6            \\
RS  &  $\times$     &   $\times$    &  $\times$     \\
RU  & 100           &   60          &  25           \\
SE  &  80           &   --          &  45           \\
SI  &  70           &   --          &  35           \\
SK  &  74           &   --          &  49           \\
TR  &  $\times$     &   $\times$    &  $\times$     \\
UA  &  $\times$     &   $\times$    &  $\times$     \\
UK  &  85           &   60          &  38           \\
\hline
\end{tabular}
\end{minipage}
\end{table}

\end{document}